\documentclass[aps,prd,reprint,superscriptaddress,nofootinbib,longbibliography,floatfix]{revtex4-2}

\usepackage{amsmath,amssymb,bm}
\usepackage{graphicx}
\usepackage{float}
\usepackage{booktabs}
\usepackage[dvipsnames]{xcolor}
\usepackage[colorlinks=true,allcolors=blue]{hyperref}

\newcommand{\LCDM}{\texorpdfstring{$\Lambda$CDM}{LCDM}}
\newcommand{\opt}[1]{\texttt{#1}}
\newcommand{\dd}{\mathrm{d}}
\newcommand{\Mpc}{\mathrm{Mpc}}
\newcommand{\flagged}[1]{\textbf{\boldmath #1}}

\begin{document}

\title{A model-independent likelihood for the DES \texorpdfstring{3$\times$2pt}{3x2pt} analysis}

\author{Marco Raveri}
\affiliation{Department of Physics, INFN and INAF, University of Genova, Via Dodecaneso 33, 16146, Italy}
\author{Rojin Bayati}
\affiliation{Department of Physics, INFN and INAF, University of Genova, Via Dodecaneso 33, 16146, Italy}
\author{Giulia Campailla}
\affiliation{Department of Physics, INFN and INAF, University of Genova, Via Dodecaneso 33, 16146, Italy}
\author{Neel Shah}
\affiliation{Institute of Cosmology \& Gravitation, University of Portsmouth, Portsmouth, PO1 3FX, U.K.}
\affiliation{Department of Physics \& Astronomy, University College London, London, WC1E 6BT, U.K.}
\author{Kazuya Koyama}
\affiliation{Institute of Cosmology \& Gravitation, University of Portsmouth, Portsmouth, PO1 3FX, U.K.}
\author{Sujeong Lee}
\affiliation{Department of Physics \& Astronomy, Ohio University, 139 University Terrace, Athens, OH 45701, USA}
\author{João Rebouças}
\affiliation{Department of Astronomy, University of Arizona, Tucson, AZ 85721, USA}
\author{Otávio Alves}
\affiliation{Kavli Institute for the Physics and Mathematics of the Universe (Kavli IPMU, WPI), The University of Tokyo Institutes for Advanced Study (UTIAS), Kashiwa, Chiba 277-8583, Japan}
\author{Agnès Ferté}
\affiliation{LPNHE, CNRS/IN2P3, Université Pierre et Marie Curie Paris 6, 4 place Jussieu, 75252 Paris Cedex 05, France}
\author{Joann Jones}
\affiliation{Kavli Institute for Cosmological Physics, University of Chicago, Chicago, IL 60637, USA}
\author{Meng-Xiang Lin}
\affiliation{Department of Physics, Simon Fraser University, Burnaby, British Columbia, V5A 1S6, Canada}
\affiliation{Canadian Institute for Theoretical Astrophysics (CITA), University of Toronto, 60 St George Street, Toronto, Ontario M5S 3H8, Canada}
\author{Jessica Muir}
\affiliation{Department of Physics, University of Cincinnati, Cincinnati, Ohio 45221, USA}
\author{Judit Prat}
\affiliation{Departament de F\'{\i}sica (FIS), Grup d'Astronomia i Astrof\'{\i}sica (GAA), Escola d'Enginyeria de Barcelona Est (EEBE), Universitat Polit\`{e}cnica de Catalunya - BarcelonaTech (UPC), Campus Diagonal-Bes\`{o}s, Av.~d'Eduard Maristany, 16, 08019 Barcelona, Spain}
\author{Paul Rogozenski}
\affiliation{McWilliams Center for Cosmology and Astrophysics, Department of Physics, Carnegie Mellon University, Pittsburgh, PA 15213, USA}
\author{David Sanchez Cid}
\affiliation{Physik-Institut, University of Zürich, Winterthurerstrasse 190, CH-8057 Zürich, Switzerland}
\author{Jonathan Blazek}
\affiliation{Department of Physics, Northeastern University, Boston, MA, 02115, USA}
\author{Aurelio Carnero Rosell}
\affiliation{Instituto de Astrofisica de Canarias, Spain}
\affiliation{Universidad de la Laguna, Spain}
\author{Anna Porredon}
\affiliation{Centro de Investigaciones Energ\'eticas, Medioambientales y Tecnol\'ogicas (CIEMAT), Madrid, Spain}
\author{Eusebio Sanchez}
\affiliation{Centro de Investigaciones Energ\'eticas, Medioambientales y Tecnol\'ogicas (CIEMAT), Madrid, Spain}
\author{Noah Weaverdyck}
\affiliation{Lawrence Berkeley National Laboratory, 1 Cyclotron Road, Berkeley, CA 93720, USA}

\begin{abstract}
We present a model-independent likelihood for the Dark Energy Survey Year 6 3$\times$2pt analysis, implemented in Cobaya.
It queries the theory code only for distances and the spectra of the fields each observable responds to: the Weyl potential for lensing, density and velocity for clustering and the Newtonian potential for intrinsic alignments.
Its defaults reproduce the official pipeline and in \LCDM\ the model-independent options leave the posteriors unchanged, while being faster.
We show a worked example beyond \LCDM\ that uses the likelihood to constrain a dark energy fluid with clustering.
In this example we find, as expected, that the standard likelihood assumptions can significantly bias the constraints.
We then discuss the statistical properties of the posteriors we obtain: their goodness of fit as a whole and in their parts, the compatibility with the calibration priors, their best-measured parameter combinations and their agreement with the cosmic microwave background.
\end{abstract}

\maketitle

\section{Introduction}\label{sec:intro}

The Dark Energy Survey (DES) constrains cosmology with three two-point correlation functions of galaxy shapes and positions: cosmic shear, galaxy--galaxy lensing and galaxy clustering, together known as 3$\times$2pt.
This combination was analyzed with the first year of observations (Y1), the first three years (Y3) and all six years (Y6)~\cite{DES:2017myr,DES:2021wwk,DES:2026fyc,DES:2026mkc}.
Each analysis rests on a modeling framework that was developed and validated for it~\cite{DES:2017tss,DES:2021rex,DES:2026zjp}.
DES data have also been used beyond the standard cosmological model, \LCDM: to constrain extended models with Y1 and Y3~\cite{DES:2018ufa,DES:2022ccp}, to constrain evolving dark energy with the full survey~\cite{DES:2026jmi}.

The likelihoods of these analyses, however, are built for \LCDM.
Extension analyses patch individual pieces in modified versions of the official pipeline: the Y1 analysis rescaled the lensing kernel to test modified gravity~\cite{DES:2018ufa} and the Y3 analysis computed lensing, magnification and the lensing-alignment terms from the spectra of the Weyl potential~\cite{DES:2022ccp}.
Each patch is made for the models of one analysis, while other assumptions of General Relativity and \LCDM\ remain implicit throughout the modeling.
A model that breaks one of these assumptions is then compared with the data through a prediction that is still partly computed as in \LCDM.
The bottleneck is the likelihood, not the Boltzmann code.
Theory codes for modified gravity already compute the relevant fields: MGCAMB~\cite{Zhao:2008bn,Hojjati:2011ix,Zucca:2019xhg,Wang:2023tjj}, EFTCAMB~\cite{Hu:2013twa,Raveri:2014cka} and hi\_class~\cite{Zumalacarregui:2016pph}.
Recent approaches improve the modeling of angular power spectra and drop approximations such as Limber~\cite{Reymond:2025ixl,Chiarenza:2026fgt}.

We develop a model-independent likelihood, one that asks the theory code only for the geometry and for the spectra of the fields each observable responds to and needs no knowledge of the model.
Several ingredients of the DES Y6 model rely on relations that hold in General Relativity with the matter content of \LCDM\ and we replace them with the quantities that the theory code computes.
We make these replacements once, as options of the likelihood itself, so that extension analyses no longer need to modify the pipeline and every option is tested in \LCDM\ against the official analysis.
The main physics improvements of this work are:
\begin{itemize}
  \item lensing and magnification use the Weyl potential instead of the matter density through the Poisson equation, as in the modified pipeline of the Y3/Y6 extension analysis~\cite{DES:2022ccp};
  \item clustering and redshift-space distortions use the unequal-time density and velocity spectra, instead of separable growth and fully correlated velocity and density;
  \item intrinsic alignments use the tidal field of the time--time gravitational potential, instead of the matter density through the Poisson equation;
  \item angular projections follow the spatial curvature of the theory code;
  \item point-mass templates are computed with sampled distances and calibrated redshift distributions, instead of a fiducial \LCDM\ cosmology and nominal $n(z)$.
\end{itemize}
Our implementation also introduces several technical improvements.
It allows for fast/slow parameter splits: a slow step changes the cosmological parameters, while a fast step changes only the nuisance parameters and recomputes only the parts of the prediction that depend on them.
The likelihood is 1.3 times faster than the official DES Y6 CosmoSIS pipeline on a single core, when doing a full 3$\times$2pt slow step and approximately 15 times faster when doing a fast step.

The code is publicly available at \url{https://github.com/mraveri/des-y6-likelihood}.

We develop it for the DES Y6 3$\times$2pt analysis, but the approach is general and can be applied to any 3$\times$2pt analysis with minimal changes.
We implement it natively in Cobaya~\cite{Torrado:2020dgo}.
Our reference is the official DES Y6 CosmoSIS pipeline~\cite{Zuntz:2014csq,DES:2026zjp}.

Using this reference, we validate the results and show, as a worked example, a dark energy fluid that clusters.
We also study the analysis restricted to linear scales, which models beyond \LCDM\ often require, and test how well the resulting best fits and posteriors agree with the data, with the calibration priors and with observations of the cosmic microwave background.

Throughout this paper, the standard model and our default configuration refer to the official DES Y6 3$\times$2pt pipeline used for the published \LCDM~and wCDM analyses \cite{DES:2026fyc}, and the improvements listed above are stated relative to it. At the time of writing, the DES Y6 pipeline used for the beyond-$\Lambda$CDM analyses already computes cosmic shear, $\gamma_t$, magnification, and the lensing-alignment terms from the Weyl-potential spectra \cite{DES:y6-extensions}, so the Weyl lensing option of Sec.~\ref{sec:model-weyl}~matches its current treatment.

This paper is organized as follows: in Sec.~\ref{sec:model} we review the standard DES Y6 3$\times$2pt model and replace its \LCDM\ and General Relativity assumptions one at a time.
In Sec.~\ref{sec:implementation} we describe the implementation of the likelihood, its numerical accuracy and its performance and we introduce a combination of the data vector over redshift that we use to display data and predictions.
In Sec.~\ref{sec:validation} we validate the likelihood in \LCDM, at the level of predictions and posteriors.
In Sec.~\ref{sec:linear-chains} we restrict the analysis to linear scales and in Sec.~\ref{sec:wcs} we apply the likelihood to clustering dark energy.
In Sec.~\ref{sec:posterior-analysis} we analyze the posteriors: whether the best fits describe the data as a whole and in their parts, whether the data move the calibration parameters away from their priors, which parameter combinations the data measure and whether the results agree with observations of the cosmic microwave background.
We conclude in Sec.~\ref{sec:conclusions}.

\section{Modeling}\label{sec:model}

In this section, we review the modeling assumptions that are usually made and how we relax them in our implementation.
In Sec.~\ref{sec:model-baseline} we summarize the standard DES Y6 3$\times$2pt model and in Sec.~\ref{sec:model-inventory} we identify where it assumes \LCDM\ and General Relativity.
In the following sections we replace these assumptions one at a time: lensing in Sec.~\ref{sec:model-weyl}, galaxy clustering and redshift-space distortions in Sec.~\ref{sec:model-rsd}, intrinsic alignments in Sec.~\ref{sec:model-ia}, the geometry in Sec.~\ref{sec:model-curvature} and the point-mass marginalization in Sec.~\ref{sec:model-pm}.

\subsection{The DES Y6 \texorpdfstring{3$\times$2pt}{3x2pt} model}\label{sec:model-baseline}

We build our likelihood to follow closely the official DES Y6 CosmoSIS pipeline~\cite{Zuntz:2014csq,DES:2026zjp}, which implements the model of the published DES Y6 3$\times$2pt analysis~\cite{DES:2026fyc}.
That model is described in full in~\cite{DES:2026zjp} and builds on the frameworks of the Y1 and Y3 analyses~\cite{DES:2017tss,DES:2021rex}.
We summarize it here to fix the notation and to identify the ingredients that the following subsections generalize.

The DES analysis combines two galaxy samples from the six years of DES observations.
The lens sample is MagLim++~\cite{DES:2026aqv}, the magnitude-limited selection optimized for the Y3 analysis~\cite{DES:2020ajx} with additional cuts against stars and other contaminants, and has about 9~million galaxies in six tomographic redshift bins.
The source sample has about 140~million galaxies in four bins, with shapes measured by METADETECTION~\cite{Sheldon:2019uxq,Yamamoto:2025jsd}.

The main observables that are modeled are the three two-point correlation functions of these samples: the cosmic shear correlations $\xi_\pm(\theta)$ of the source shapes, the tangential shear $\gamma_t(\theta)$ of the sources around the lenses and the angular clustering $w(\theta)$ of the lenses, where $\theta$ is the angular separation.
They are measured in 26 logarithmic angular bins between 2.5$'$ and about 1000$'$, in arcminutes~\cite{DES:2026fyc}.
Scale cuts then remove the small scales where baryonic feedback and nonlinear galaxy bias are not modeled accurately enough~\cite{DES:2026zjp} and lens bin 2 is excluded, as a conservative choice following the internal consistency tests of~\cite{DES:2026fyc}.

All predictions start from the matter power spectrum.
The linear spectrum $P^{\rm lin}_{\delta\delta}(k,z)$, at wavenumber $k$ and redshift $z$, is computed with CAMB~\cite{Lewis:1999bs,Howlett:2012mh} and the nonlinear spectrum $P_{\delta\delta}(k,z)$ with HMCode 2020, which describes baryonic feedback with a single parameter $T_{\rm AGN}$~\cite{Mead:2020vgs}, the heating temperature of AGN feedback, that is fixed at $\log_{10}(T_{\rm AGN}/{\rm K})=7.7$, as in the published analysis, whose scale cuts limit the effect of feedback~\cite{DES:2026fyc}.

The lens galaxies trace the matter with a linear bias, one free parameter per lens bin, which is adequate on the scales that the cuts retain~\cite{Desjacques:2016bnm,DES:2026zjp}.
Gravitational lensing by the foreground matter also changes their observed number density, because it magnifies their fluxes and stretches the solid angle that they occupy~\cite{Joachimi:2009ez,DES:2022fqx}.
The counts of lens bin $i$ therefore trace
\begin{align} \label{eq:counts}
 \delta_{g,i}=b_i\,\delta+2(\alpha_i-1)\,\kappa_i,
\end{align}
where $\delta$ is the matter density contrast, $b_i$ the linear bias, $\kappa_i$ the lensing convergence weighted by the bin's own redshift distribution and $\alpha_i$ the magnification coefficient.
The magnification coefficients have Gaussian priors from~\cite{DES:2026lhi}, which measures the response of the number of selected lens galaxies to the convergence with synthetic galaxies injected into the DES images~\cite{DES:2025cup}.

The shapes of the source galaxies are correlated with the large-scale structure in which the galaxies form and these intrinsic alignments add to the lensing shear~\cite{Hirata:2004gc,Chisari:2025gsy}.
They are described by the tidal alignment and tidal torquing model (TATT)~\cite{Blazek:2017wbz}, which expands the intrinsic shape field in the tidal field and the density.
The expansion has three terms: tidal alignment, linear in the tidal field, with amplitude $C_1$; tidal torquing, quadratic in the tidal field, with amplitude $C_2$; and density weighting, the product of the density and the tidal field, with amplitude $C_\delta$, which arises because shapes are observed only at the positions of galaxies.
The amplitudes are
\begin{align} \label{eq:tatt-amplitudes}
 C_1&=-A_1\bar C_1\rho_{\rm crit}\,\frac{\Omega_{\rm m}}{D}\Big(\frac{1+z}{1+z_0}\Big)^{\eta_1}, \nonumber \\
 C_\delta&=b_{\rm TA}C_1,  \nonumber \\
 C_2&=5A_2\bar C_1\rho_{\rm crit}\,\frac{\Omega_{\rm m}}{D^2}\Big(\frac{1+z}{1+z_0}\Big)^{\eta_2},
\end{align}
with $A_{1,2}$ the alignment amplitudes, $\eta_{1,2}$ their redshift indices about the pivot $z_0=0.3$ and $b_{\rm TA}$ the bias of the density weighting, fixed to $b_{\rm TA}=1$~\cite{DES:2026zjp}.
Further, $\Omega_{\rm m}$ is the matter density parameter today, $\bar C_1=5\times10^{-14}\,h^{-2}M_\odot^{-1}\Mpc^3$ is the conventional normalization~\cite{Hirata:2004gc,Bridle:2007ft}, with $h$ the Hubble constant $H_0$ in units of $100\,{\rm km\,s^{-1}\,Mpc^{-1}}$ and $M_\odot$ the solar mass, and $\rho_{\rm crit}$ the critical density today, which gives $\bar C_1\rho_{\rm crit}\simeq0.0139$, and $D$ is the scale-independent linear growth factor normalized to $D=1$ today.
The spectra of the alignment field $I$ with the matter field and with itself are
\begin{align} \label{eq:tatt-spectra}
 P_{GI} ={}&C_1P_{\delta\delta}+C_\delta(P_{\delta E1}+P_{\delta E2}) \nonumber \\
 &+C_2(P_A+P_B), \nonumber \\
 P^{EE}_{II}={}&C_1^2P_{\delta\delta}+C_\delta^2P_{0E0E}+C_2^2P_{EE} \nonumber \\
 &+2C_1C_\delta(P_{\delta E1}+P_{\delta E2}) \nonumber \\
 &+2C_2\big[C_1(P_A+P_B)+C_\delta P_{D,EE}\big], \nonumber \\
 P^{BB}_{II}={}&C_\delta^2P_{0B0B}+C_2^2P_{BB}+2C_\delta C_2P_{D,BB},
\end{align}
where the label $G$ denotes the gravitational lensing shear, $EE$ and $BB$ denote the spectra of the E and B modes of the alignment field, the gradient-like and curl-like parts into which a shape field on the sky decomposes, and the other spectra are the one-loop terms of Ref.~\cite{Blazek:2017wbz}.
All are integrals of the linear power spectrum today, computed with FAST-PT~\cite{McEwen:2016fjn,Fang:2016wcf}.
The nonlinear alignment model (NLA)~\cite{Hirata:2004gc,Bridle:2007ft} is the limit $A_2=b_{\rm TA}=0$, in which only the first term of $P_{GI}$ and of $P^{EE}_{II}$ remains.

These spectra are projected along the line of sight into angular power spectra.
All of them use the Limber approximation~\cite{Limber:1953,LoVerde:2008re}, except the clustering auto-spectra at multipoles $\ell<200$.
The Limber spectra of fields $X$ and $Y$ in bins $i$ and $j$ are
\begin{align} \label{eq:limber}
 C^{ij,{\rm Limber}}_{XY}(\ell)=\int\dd\chi\,\frac{W^i_X(\chi)\,W^j_Y(\chi)}{\chi^2}\,
 P_{XY}\Big(\frac{\ell+\frac12}{\chi},z(\chi)\Big),
\end{align}
with $\chi$ the comoving distance and the windows
\begin{align} \label{eq:kernels}
 \begin{gathered}
 W^i_g=b_i\,n_i,\qquad W^i_I=n_i,\qquad W^i_\mu=2(\alpha_i-1)\,W^i_G,\\
 W^i_G(\chi)=\frac32\,\Omega_{\rm m}\Big(\frac{H_0}{c}\Big)^2\frac{\chi}{a}
 \int_\chi\dd\chi'\,n_i(\chi')\,\frac{\chi'-\chi}{\chi'}
 \end{gathered}
\end{align}
of the galaxy counts ($g$), intrinsic alignments ($I$), magnification ($\mu$) and gravitational lensing ($G$)~\cite{Bartelmann:1999yn}.
Here $\ell$ is the multipole, $n_i(\chi)$ the redshift distribution of bin $i$ as a kernel in $\chi$ with unit integral and $z(\chi)$ and $a=1/(1+z)$ the redshift and the scale factor at comoving distance $\chi$.
In the lensing window, $c$ is the speed of light and $\chi'$ the comoving distance of the galaxies of bin $i$, which are lensed by the matter at $\chi<\chi'$.
The spectrum $P_{XY}$ is $P_{\delta\delta}$ for $X,Y\in\{g,G,\mu\}$, $P_{GI}$ if one field is $I$ and $P_{II}$ if both are.

The Limber approximation is accurate for the broad lensing kernels~\cite{Kilbinger:2017lvu}, but not for the clustering of the narrower lens bins on large angular scales, where redshift-space distortions (RSD) also contribute~\cite{Fang:2019xat}.
The clustering auto-spectra below $\ell=200$ are therefore computed without Limber, with linear Kaiser redshift-space distortions~\cite{Kaiser:1987qv,SDSS:2006egz}:
\begin{align} \label{eq:cl-exact}
 \begin{split}
 C^{ii}_{gg}(\ell)={}&\frac2\pi\int\dd k\,k^2P^{\rm lin}_{\delta\delta}(k,0)\\
 &\times\Big[\int\dd\chi\,n_iD\big(b_ij_\ell(k\chi)-f\,j_\ell''(k\chi)\big)\Big]^2\\
 &+b_i^2\int\dd\chi\,\frac{n_i^2}{\chi^2}\big[P_{\delta\delta}-D^2P^{\rm lin}_{\delta\delta}(k,0)\big],
 \end{split}
\end{align}
with $j_\ell$ the spherical Bessel function, $j_\ell''$ its second derivative, and $f=\dd\ln D/\dd\ln a$ the linear growth rate.
The last term is the Limber integral of the nonlinear correction, with the spectra at $k=(\ell+\frac12)/\chi$ and $z(\chi)$ as in Eq.~(\ref{eq:limber})~\cite{Fang:2019xat}.
The observed spectra sum the contributions of all fields:
\begin{align} \label{eq:observed-spectra}
 \begin{aligned}
 C^{ij,\rm obs}_{gg}&=C^{ij}_{gg}+C^{ij}_{g\mu}+C^{ij}_{\mu g}+C^{ij}_{\mu\mu},\\
 C^{ij,\rm obs}_{gE}&=C^{ij}_{gG}+C^{ij}_{gI}+C^{ij}_{\mu G}+C^{ij}_{\mu I},\\
 C^{ij,\rm obs}_{EE}&=C^{ij}_{GG}+C^{ij}_{GI}+C^{ij}_{IG}+C^{ij,EE}_{II},\\
 C^{ij,\rm obs}_{BB}&=C^{ij,BB}_{II}.
 \end{aligned}
\end{align}
In cross-spectra involving $g$, $G$, or $\mu$, the label $I$ denotes the intrinsic-alignment E-mode.
The real-space statistics follow from applying
the full-sky transforms to the observed angular power spectra~\cite{Stebbins:1996wx,DES:2021rex}:
\begin{align} \label{eq:real-space}
 \begin{aligned}
 w^{ij}(\theta)&=\sum_\ell\frac{2\ell+1}{4\pi}\,\bar P_\ell\,C^{ij,{\rm obs}}_{gg},\\
 \gamma^{ij}_t(\theta)&=\sum_\ell\frac{2\ell+1}{4\pi\ell(\ell+1)}\,\bar P^2_\ell\,
 C^{ij,{\rm obs}}_{gE},\\
 \xi^{ij}_\pm(\theta)&=\sum_\ell\frac{2\ell+1}{2\pi\ell^2(\ell+1)^2}\,
 \overline{G^+_\ell\pm G^-_\ell}\\
 &\quad\times\big(C^{ij,\rm obs}_{EE}\pm C^{ij,\rm obs}_{BB}\big),
 \end{aligned}
\end{align}
with $\bar P_\ell$ and $\bar P^2_\ell$ the Legendre and associated Legendre polynomials and $\overline{G^+_\ell\pm G^-_\ell}$ the corresponding spin-2 functions, all averaged over $\cos\theta$ in each angular bin, with the expressions of Refs.~\cite{DES:2020ypx,DES:2021rex}.

The uncertainty of the redshift distributions is described by linear modes~\cite{DES:2025szw}.
Each distribution is perturbed by fixed modes and renormalized,
\begin{align} \label{eq:nz-modes}
 n_i(z)=\bar n_i(z)+\sum_q u_{iq}\,\varphi_{iq}(z),
\end{align}
with $\bar n_i$ the nominal distribution, $\varphi_{iq}$ the modes and $u_{iq}$ their coefficients: three per lens bin~\cite{DES:2025ucw} and seven common to the four source bins~\cite{DES:2025azr}.
The nominal distributions and the modes are built from realizations of the redshift distributions that combine photometric and clustering redshift information~\cite{DES:2025fgm} and the coefficients are defined to have priors of zero mean and unit variance.

Measured shear of source bin $i$ also has a multiplicative calibration $m_i$~\cite{Heymans:2005rv,Huterer:2005ez}, which enters as
\begin{align} \label{eq:shear-calibration}
 & \xi^{ij}_\pm\to(1+m_i)(1+m_j)\,\xi^{ij}_\pm,\nonumber \\
 & \gamma^{ij}_t\to(1+m_j)\,\gamma^{ij}_t.
\end{align}
where $j$ is the source bin of $\gamma^{ij}_t$.
The source coefficients and the shear calibrations have a joint Gaussian prior, whose correlations encode the effect of galaxy blending measured in image simulations~\cite{DES:2025azr,DES:2026fyc}.

Tangential shear is not local: at separation $\theta$ it responds to all the mass enclosed within that separation, including the mass on scales below the cuts, where the model is not reliable~\cite{MacCrann:2019ntb}.
That mass acts as a point mass, whose shear falls as $\theta^{-2}$ with an unknown amplitude for each lens bin.
In both the Y6 and Y3 analyses~\cite{DES:2021qnp,DES:2021rex, DES:2026zjp}, these amplitudes are marginalized with one template per lens bin $l$:
\begin{align} \label{eq:pm-templates}
 U_l(\theta,s)=\theta^{-2}\beta_{ls},\qquad
 \beta_{ls}=\int\dd z\,\frac{n_l\,\Sigma^{-1}_{{\rm crit},s}}{\chi^2}.
\end{align}
Here $U_l$ is the template column of lens bin $l$ on its $\gamma_t$ entry with angle $\theta$, in radians, and source bin $s$ and zero on all other entries; $\chi=\chi(z)$ and
\begin{align} \label{eq:sigma-crit}
 \begin{split}
 \Sigma^{-1}_{{\rm crit},s}(z)={}&\frac{4\pi G_N}{c^2}(1+z)\,\chi\\
 &\times\int\dd z'\,n_s(z')\,\frac{\max(\chi'-\chi,0)}{\chi'}
 \end{split}
\end{align}
is the inverse critical surface density of source bin $s$ for a lens at redshift $z$, with $G_N$ Newton's constant and $\chi'=\chi(z')$.
Column $U_l$ is the tangential shear of a point mass $\mathcal M_l$ enclosed below the fitted scales around the lenses of bin $l$, with amplitude $\zeta_l=\mathcal M_l/\pi$ in units of $10^{13}\,h^{-1}M_\odot$.
The standard analysis computes $\beta_{ls}$ once, in flat \LCDM\ ($\Omega_{\rm m}=0.3$, $H_0=69$) at the nominal $n(z)$.

The likelihood is Gaussian in the data, with the analytic covariance of Ref.~\cite{DES:2026zjp}, computed with CosmoCov~\cite{Krause:2016jvl,Fang:2020vhc}, and the point-mass amplitudes are marginalized analytically:
\begin{align} \label{eq:chi2}
 \chi^2=r^T\big(\Sigma+\sigma_\zeta^2UU^T\big)^{-1}r,\qquad r=t-d .
\end{align}
Here $d$ is the measured data vector, $t$ the model prediction for it, $r$ the residual between the two and $\Sigma$ the data covariance.
The columns of $U$ are the point-mass templates of Eq.~(\ref{eq:pm-templates}), one per lens bin, and $\sigma_\zeta=10^4$ is the width of the zero-mean Gaussian prior on their amplitudes $\zeta$, effectively flat.
The templates enter the prediction as $t+U\zeta$ and Eq.~(\ref{eq:chi2}) is the $\chi^2$ marginalized over $\zeta$, which amounts to adding $\sigma_\zeta^2UU^T$ to the covariance.

\subsection{\LCDM\ and General Relativity assumptions}\label{sec:model-inventory}\

The model of Sec.~\ref{sec:model-baseline} was built and validated for \LCDM\ and its simplest extensions~\cite{DES:2026zjp}.
Several of its ingredients use relations that hold in General Relativity with the matter content of \LCDM, but not in general.
In Table~\ref{tab:inventory} we list each assumption, where it enters and its model-independent generalization.

In the conformal Newtonian gauge the metric is
\begin{align} \label{eq:metric}
 \dd s^2=a^2\big[-(1+2\Psi_N)\dd\tau^2+(1-2\Phi_N)\delta_{ij}\dd x^i\dd x^j\big],
\end{align}
where $\Psi_N$ is the time--time potential that accelerates non-relativistic matter, $\Phi_N$ the spatial potential, $\tau$ conformal time, $x^i$ the comoving coordinates and $\delta_{ij}$ the Kronecker delta~\cite{Ma:1995ey}.
Light is deflected by the Weyl potential
\begin{align} \label{eq:weyl}
 \mathcal W=\frac12\big(\Phi_N+\Psi_N\big).
\end{align}

In General Relativity, when matter is the only source of the potentials and has no anisotropic stress, the two potentials are equal and the Poisson equation fixes them in terms of the matter density.
In Sec.~\ref{sec:model-baseline}, we used this to write every observable in terms of the matter power spectrum.
Beyond \LCDM\ both relations change.
Modified gravity alters the strength with which matter sources $\Psi_N$, and with it the growth of structure, and separately the strength with which it sources the Weyl potential.
The two potentials therefore differ~\cite{Amendola:2007rr,Bertschinger:2008zb,Pogosian:2010tj}.
Dark energy that clusters sources the potentials without being part of the matter density~\cite{Weller:2003hw}.
These are the effects that tests of gravity with lensing and clustering look for~\cite{Simpson:2012ra,Planck:2015bue,DES:2018ufa,DES:2022ccp}, so a likelihood that assumes the \LCDM\ relations cannot measure them consistently.
\begin{table*}[t]
\caption{\label{tab:inventory} \LCDM\ and General Relativity assumptions in the standard DES Y6 3$\times$2pt model and their model-independent replacements.
$\Psi_N$ and the Weyl potential $\mathcal W$ are defined in Eqs.~(\ref{eq:metric}) and~(\ref{eq:weyl}).
}
\begin{ruledtabular}
\begin{tabular}{p{0.2\textwidth}p{0.36\textwidth}p{0.36\textwidth}}
Ingredient & Standard assumption & Model-independent replacement\\
\hline
\raggedright Shear, $\gamma_t$, magnification & Poisson equation: $k^4P_{\mathcal W\mathcal W}\propto P_{\delta\delta}$ & Lensing from the Weyl potential\\
Clustering and RSD & Separable linear growth; $D$ at one wavenumber; $f=\dd\ln D/\dd\ln a$; velocity fully correlated with density; RSD only in clustering at $\ell<200$ & Unequal-time density and velocity spectra; RSD in every correlation of the lens counts at all $\ell$\\
Intrinsic alignments & Amplitude $\propto\Omega_{\rm m}/D(z)$; tidal field from $\delta$ through the Poisson equation & NLA sourced by $\Psi_N$, referred to today with its own growth\\
Geometry & Spatial flatness; for curved models the transverse distance substituted into the flat formulas & Curved geometry of the theory code's curvature density $\Omega_{\rm k}$\\
Point-mass templates & $\Sigma_{\rm crit}^{-1}$ in flat \LCDM\ ($\Omega_{\rm m}=0.3$, $H_0=69$) with the nominal $n(z)$ & Sampled distances and calibrated $n(z)$; Occam factor $\ln\det F$\\
\end{tabular}
\end{ruledtabular}
\end{table*}

We replace these assumptions for the following reasons, in order of importance:

\begin{itemize}
\item Lensing: light responds to the Weyl potential, while the lensing window of Eq.~(\ref{eq:kernels}) converts it to the matter density with the Poisson equation~\cite{Bartelmann:1999yn}.
  This relation between the Weyl potential and the matter density fails in modified gravity and whenever a component other than matter, such as clustering dark energy, sources the potentials.
  It enters cosmic shear, the tangential shear and the lens magnification, that is most of the data vector.
  We compute these instead from the spectra of the Weyl potential, as discussed in Sec.~\ref{sec:model-weyl}.
\item Clustering and redshift-space distortions: the exact clustering spectra of Eq.~(\ref{eq:cl-exact}) take the time dependence of the density from one growth factor, evaluated at one wavenumber, and the velocity from its logarithmic derivative, so they assume that growth is independent of scale and that velocity and density are fully correlated.
  Modified gravity makes growth scale-dependent and changes the relation between velocity and density, as massive neutrinos already do in \LCDM~\cite{Lesgourgues:2006nd}.
  The standard model also includes redshift-space distortions only in the clustering spectra at $\ell<200$.
  We use the density and velocity spectra that the theory code computes at each redshift, from which we build the spectra at unequal times~\cite{Kitching:2016xcl,delaBella:2020rpq}, in every correlation of the lens counts and at all multipoles, as discussed in Sec.~\ref{sec:model-rsd}.
\item Intrinsic alignments: galaxies align with the tidal field of $\Psi_N$~\cite{Catelan:2000vm,Schmidt:2015xka,Chisari:2025gsy} and the standard amplitude of Eq.~(\ref{eq:tatt-amplitudes}), proportional to $\Omega_{\rm m}/D$, fixes the relation of this potential to the matter density through the Poisson equation and one growth function~\cite{Hirata:2004gc}.
  We source the alignments directly with $\Psi_N$, as discussed in Sec.~\ref{sec:model-ia}.
\item Geometry: the projections of Sec.~\ref{sec:model-baseline} are written for a flat universe.
The theory code computes curved backgrounds exactly and we use that geometry in the projections with a small-curvature approximation for the radial modes, as discussed in Sec.~\ref{sec:model-curvature}.
\item Point-mass marginalization: the templates of Eq.~(\ref{eq:pm-templates}) depend on distances and on the redshift distributions, which the standard analysis fixes at a fiducial flat \LCDM\ cosmology and at the nominal $n(z)$~\cite{MacCrann:2019ntb,DES:2026zjp}.
  We compute them at the sampled distances and calibrated distributions, as discussed in Sec.~\ref{sec:model-pm}.
\end{itemize}

Two ingredients keep their standard form.
We source the nonlinear matter power spectrum from the theory code, which for HMCode is calibrated on \LCDM-like cosmologies~\cite{Mead:2020vgs}, and we compute the one-loop alignment terms from the linear matter power spectrum.
With CAMB, the nonlinear spectrum of every pair of fields, the potentials and the velocity included, is the linear one multiplied by the nonlinear boost of the matter power spectrum, which keeps the linear relations between the fields on nonlinear scales: an extended model needs a consistent nonlinear prediction for each field and, already in \LCDM, the boost is not a model of the nonlinear velocity, for which linear spectra can be used instead.
We take these spectra as inputs, so any improvement of their nonlinear modeling must be made in the theory code and lies outside the scope of this work.
For models whose nonlinear evolution does not match the standard model, the analysis has to be restricted to linear scales.

\subsection{Lensing from the Weyl potential}\label{sec:model-weyl}

The lensing window of Eq.~(\ref{eq:kernels}) multiplies the matter density, although light is deflected by the Weyl potential of Eq.~(\ref{eq:weyl}).
The two are related by the Poisson equation, which holds in General Relativity when the anisotropic stress vanishes and matter is the only source of the potentials~\cite{Ma:1995ey,Bartelmann:1999yn}:
\begin{align} \label{eq:poisson}
 k^2\,\mathcal W=A_{\rm P}(z)\,\delta,\qquad A_{\rm P}(z)=-\frac32\,\Omega_{\rm m}\Big(\frac{H_0}{c}\Big)^2(1+z),
\end{align}
where the fields are Fourier modes of comoving wavenumber $k$ and $\delta$ is the total-matter density contrast in the comoving (synchronous) gauge.
The prefactor of the lensing window is $-A_{\rm P}\chi$, so the standard model already describes lensing by the Weyl potential and uses Eq.~(\ref{eq:poisson}) to express it in terms of the matter density.

We reverse this substitution and instead construct the lensing fields directly from the Weyl potential.
In cosmic shear, the tangential shear, the lens magnification and the NLA part of the lensing--alignment terms, we replace the matter power spectrum in Eqs.~(\ref{eq:limber}) and~(\ref{eq:tatt-spectra}) as
\begin{align} \label{eq:weyl-replacement}
 P_{\delta\delta}\to\frac{k^4P_{\mathcal W\mathcal W}}{A_{\rm P}^2},\qquad
 P_{\delta\delta}\to\frac{k^2P_{\delta\mathcal W}}{A_{\rm P}}.
\end{align}
Here $P_{\mathcal W\mathcal W}$ is the power spectrum of the Weyl potential and $P_{\delta\mathcal W}$ its cross spectrum with the matter density.
The first replacement applies where both fields are lensing or magnification fields, as in cosmic shear, and the second where one of them is the galaxy density or the matter-sourced NLA alignment field, as in the tangential shear.
Both spectra are computed by the theory code together with the matter power spectrum~\cite{Lewis:1999bs,Howlett:2012mh} and include every component that sources the potentials and every change to the gravitational equations that the code implements.
The factors $k^2/A_{\rm P}$ only restore the normalization of the windows.
They cancel the prefactor of each lensing window, so neither $\Omega_{\rm m}$ nor $H_0$ sets the amplitude of lensing and no Poisson equation is used.
In \LCDM, where Eq.~(\ref{eq:poisson}) holds, the replacement leaves the prediction unchanged.
Beyond \LCDM, it gives the lensing of the model directly, without the phenomenological rescaling of the matter-based lensing of the Y1 extension analysis~\cite{DES:2018ufa}, and it is the quantity that lensing constrains~\cite{Tutusaus:2023aux}.
The Y3 extension analysis made the same replacement, with the spectra of MGCAMB, in a modified version of the official pipeline~\cite{DES:2022ccp}.

We leave the one-loop TATT terms of Eq.~(\ref{eq:tatt-spectra}) unchanged and they remain integrals of the linear matter power spectrum.
This is a minor limitation, because these terms are relevant on nonlinear scales, which analyses of extended models usually remove with linear scale cuts~\cite{DES:2018ufa,DES:2022ccp}.

\subsection{Galaxy clustering with density and velocity spectra}\label{sec:model-rsd}

The lens galaxies are observed in redshift space: their radial positions are inferred from their redshifts, which include the peculiar velocity along the line of sight, and this adds a velocity term to the observed counts~\cite{Kaiser:1987qv}.
In the angular clustering of a redshift bin, this term is relevant on large scales~\cite{SDSS:2006egz,Fang:2019xat}.
To linear order in the velocity, the harmonic transfer of the counts of lens bin $i$ is~\cite{Challinor:2011bk,Bonvin:2011bg}
\begin{align} \label{eq:transfer}
 \begin{split}
 \Delta_{i,\ell}(k)=\int\dd\chi\,n_i(\chi)\big[&b_i\,\delta(k,\chi)\,j_\ell(k\chi)\\
 &-v(k,\chi)\,j_\ell''(k\chi)\big],
 \end{split}
\end{align}
where $v=-kv_N/\mathcal H$ is the velocity in units of the conformal Hubble rate $\mathcal H=aH$, with $H$ the Hubble rate and $v_N$ the Newtonian-gauge velocity of the cold dark matter.
Its divergence is $\theta_v=kv_N$, hence matter falling into an overdensity has $\theta_v<0$ and $v>0$.
We assume that galaxies move with the cold dark matter: no velocity bias and the cold-dark-matter rather than the baryon velocity, which agree at the redshifts of the lens bins.
We take the fields $\delta$ and $v$ at the redshift of $\chi$.
We neglect the Doppler, potential and light-cone terms of the relativistic number counts~\cite{Yoo:2009au,Yoo:2010ni,Challinor:2011bk,Bonvin:2011bg,Jeong:2011as}.
For linear modes in General Relativity
\begin{align} \label{eq:kaiser}
 v=f\delta,\qquad f=\frac{\dd\ln D}{\dd\ln a},
\end{align}
with $D$ and $f$ the linear growth factor and growth rate as in Sec.~\ref{sec:model-baseline}.
The angular spectra of lens bins $i$ and $j$ are
\begin{align} \label{eq:cl-transfer}
 C^{ij}_\ell=\frac2\pi\int\dd k\,k^2\,
 \big\langle\Delta_{i,\ell}(k)\,\Delta_{j,\ell}(k)\big\rangle,
\end{align}
where the average replaces each product $X(k,\chi_1)Y(k,\chi_2)$, with $X,Y\in\{\delta,v\}$, by $P_{XY}(k;\chi_1,\chi_2)$, their unequal-time power spectrum between comoving distances $\chi_1$ and $\chi_2$; the transfers of the other tracers enter the cross-spectra in the same way.

The standard model takes these spectra to be separable,
\begin{align} \label{eq:separable}
 P_{XY}=f_Xf_Y\,D(\chi_1)\,D(\chi_2)\,P^{\rm lin}_{\delta\delta}(k,0),
\end{align}
with one growth factor for all wavenumbers.
Here $f_\delta=1$ and $f_v=f$, with $f_X$ and $f_Y$ evaluated at $\chi_1$ and $\chi_2$.
The velocity is then fully correlated with the density, as in Eq.~(\ref{eq:kaiser}), and Eq.~(\ref{eq:cl-transfer}) reduces to the first term of Eq.~(\ref{eq:cl-exact}).
The standard model includes RSD only there, in the clustering auto-spectra at $\ell<200$, and not in the tangential shear, in the magnification terms or in the Limber clustering.

We instead take the density, density--velocity and velocity spectra, $P_{\delta\delta}$, $P_{\delta v}$ and $P_{vv}$, from the theory code at each redshift.
The density--velocity relation can then depend on scale, as it does with massive neutrinos~\cite{Lesgourgues:2006nd} and in modified gravity~\cite{Hu:2007nk,Pogosian:2010tj}.
For a single adiabatic mode in linear theory the two fields remain fully correlated at each wavenumber; separate spectra also accommodate imperfect correlation when the theory code predicts it.
We also include RSD wherever the lens counts enter: in the clustering at all multipoles, in the tangential shear, where the velocity correlates with both the lensing signal and the source alignments, and in the correlation of the counts with the lens magnification.
With Weyl lensing these velocity terms follow the second replacement of Eq.~(\ref{eq:weyl-replacement}): the velocity--lensing spectrum is $P_{\delta v}\to k^2P_{v\mathcal W}/A_{\rm P}$, with $P_{v\mathcal W}$ the cross spectrum of the velocity with the Weyl potential.
We include the correlation of the velocity with the alignments for the NLA term only.

Above $\ell=200$ and in every correlation with a lensing or alignment field, we compute the velocity terms with the Limber approximation.
Equation~(\ref{eq:limber}) does not apply to them directly, because the velocity enters Eq.~(\ref{eq:transfer}) with $j_\ell''$ instead of $j_\ell$.
We use the decomposition:
\begin{align} \label{eq:jpp}
 -j_\ell''=\lambda_-j_{\ell-2}+\lambda_0j_\ell+\lambda_+j_{\ell+2},
\end{align}
which follows from applying twice the recurrence $(2\ell+1)j_\ell'=\ell j_{\ell-1}-(\ell+1)j_{\ell+1}$, with
\begin{align} \label{eq:jpp-coefficients}
 \begin{aligned}
 \lambda_0&=\frac{2\ell^2+2\ell-1}{(2\ell-1)(2\ell+3)},\\
 \lambda_-&=-\frac{\ell(\ell-1)}{(2\ell-1)(2\ell+1)},\\
 \lambda_+&=-\frac{(\ell+1)(\ell+2)}{(2\ell+1)(2\ell+3)}
 \end{aligned}
\end{align}
We then treat each Bessel order $L\in\{\ell-2,\ell,\ell+2\}$ with the Limber approximation~\cite{LoVerde:2008re}, which places it at its own distance $\chi_L=\nu_L/k$, with $\nu_L=L+\tfrac12$.
The spectrum of the velocity term of lens bin $i$ with a field $X$ of bin $j$ and with the velocity term of lens bin $j$, are then
\begin{align} \label{eq:limber-velocity}
 \begin{aligned}
 C^{vX}_\ell&=\sum_L\lambda_L\sqrt{\frac{\nu_L}{\nu}}\int\frac{\dd\chi}{\chi^2}\,n_i(\chi)\\
 &\quad\times W^j_X\Big(\frac{\nu\chi}{\nu_L}\Big)\,P_{vX}\Big(\frac{\nu_L}{\chi},z(\chi)\Big),\\
 C^{vv}_\ell&=\sum_{L,L'}\lambda_L\lambda_{L'}\sqrt{\frac{\nu_L}{\nu_{L'}}}\int\frac{\dd\chi}{\chi^2}\,n_i(\chi)\\
 &\quad\times n_j\Big(\frac{\nu_{L'}\chi}{\nu_L}\Big)\,P_{vv}\Big(\frac{\nu_L}{\chi},z(\chi)\Big),
 \end{aligned}
\end{align}
where $\lambda_L$ is the coefficient of $j_L$ in Eq.~(\ref{eq:jpp}), $\nu=\ell+\tfrac12$ and each spectrum is evaluated at the distance of the velocity order.
Below $\ell=2$ we drop these terms.
At large $\ell$, $\lambda_0\to\tfrac12$ and $\lambda_\pm\to-\tfrac14$, so the three orders cancel at leading order.
For a spectrum that varies slowly with $k$, the sums reduce to Limber integrals with $n_i$ replaced by $-n_i''/k^2$, which are suppressed relative to the density term by about $(\chi/\nu\sigma_\chi)^2$, with $\sigma_\chi$ the comoving width of the lens bin.

Below $\ell=200$ we compute the clustering with the exact transforms of Eq.~(\ref{eq:cl-transfer}), which involve the spectra at unequal times~\cite{Kitching:2016xcl,delaBella:2020rpq}.
These transforms need one time-independent spectrum per field pair.
Within each lens bin, we therefore factorize the full spectra about the kernel's mean distance $\chi_b$:
\begin{align} \label{eq:pb}
 P^b_{XY}(k;\chi_1,\chi_2)=P_{XY}(k,\chi_b)\,D^b_X(\chi_1)\,D^b_Y(\chi_2),
\end{align}
\begin{align} \label{eq:pb-growth}
 D^b_X(\chi)=\exp\Big\langle\frac12\ln\frac{P_{XX}(k,\chi)}{P_{XX}(k,\chi_b)}\Big\rangle_k,
\end{align}
where $P_{XY}(k,\chi)$ is the equal-time spectrum at distance $\chi$ and $\langle\cdot\rangle_k$ averages uniformly in $\ln k$ over the Limber wavenumbers $(\ell+\tfrac12)/\chi$ of the exact multipoles on the bin's range.
For a cross pair of lens bins $i$ and $j$ each bin keeps its own mean distance, $\chi_b^i$ and $\chi_b^j$, and its own growth factors.
The factorized spectrum $P^b$ is exact for scale-independent linear growth, where it reduces to the separable model of Eq.~(\ref{eq:separable}).
In general, it differs from the full spectrum $P$ and we correct the difference with the Limber approximation:
\begin{align} \label{eq:factorization}
 C_\ell=C^{\rm exact}_\ell\big[P^b\big]+C^{\rm Limber}_\ell\big[P-P^b\big].
\end{align}
With $P^b$ the double distance integral separates into products of single Bessel transforms of $n_ib_iD^b_\delta$ and $n_iD^b_v$.
We compute these with the FFTLog transforms of the reference~\cite{Fang:2019xat}, of order $\ell+\tfrac12$ for the density and of orders $\ell-\tfrac32$, $\ell+\tfrac12$ and $\ell+\tfrac52$, combined by Eq.~(\ref{eq:jpp}), for the velocity; this gives $C^{\rm exact}_\ell[P^b]$ at $\ell<200$.
The second term, $C^{\rm Limber}_\ell[P-P^b]$, is the Limber integral of the residual spectrum, with the velocity forms of Eq.~(\ref{eq:limber-velocity}) for $P_{\delta v}$ and $P_{vv}$.
We approximate only the non-Limber part of the residual's contribution, so the error is of the order of the residual times the Limber error.

\subsection{Intrinsic alignments sourced by the Newtonian potential}\label{sec:model-ia}

In the NLA model the alignment field is proportional to the matter density, $I=C_1\delta$, with the amplitude $C_1$ of Eq.~(\ref{eq:tatt-amplitudes}).
The alignment spectra are
\begin{align} \label{eq:nla-spectra}
 P_{XI}=C_1P_{X\delta},\qquad P^{EE}_{II}=C_1^2P_{\delta\delta},
\end{align}
with $X$ the field that the alignment field correlates with (galaxy density, lensing or velocity).
In this model the density is only a proxy for the field that galaxies respond to.

Gravity acts on the shape of a galaxy through the tidal field.
A galaxy is in free fall, so by the equivalence principle it cannot respond to the potential or to its gradient, which can be removed locally by a change of coordinates.
The leading local effect of gravity is then the second derivative of the potential.
Its trace compresses or expands the galaxy equally in all directions, while its trace-free part, the tidal field, stretches it along one direction and squeezes it along the others.
The linear alignment model is the linear response of shapes to this field~\cite{Catelan:2000vm,Hirata:2004gc,Schmidt:2015xka,Chisari:2025gsy}.
The tidal field in the galaxy's free-falling frame is the trace-free part of the geodesic-deviation tensor $R_{0i0j}$ of the Riemann tensor $R_{\alpha\beta\mu\nu}$, with $i,j$ spatial indices~\cite{Dai:2015rda}; at linear order it is $(\partial_i\partial_j-\tfrac13\delta_{ij}\nabla^2)\Psi_N$~\cite{Schmidt:2015xka}.

The standard NLA model rewrites this tidal field in terms of the matter density.
It uses the Poisson equation, which for equal potentials is Eq.~(\ref{eq:poisson}) with $\Psi_N$ in place of $\mathcal W$.
It also refers the field to today, dividing it by its linear growth, since in the linear alignment model the shape is set by the tidal field when the galaxy forms and not by its later evolution~\cite{Catelan:2000vm,Hirata:2004gc}.
These two steps give the factor $\Omega_{\rm m}/D$ of Eq.~(\ref{eq:tatt-amplitudes}), which therefore assumes the Poisson equation for the total matter, no anisotropic stress and one growth function on all scales.

We remove these assumptions by sourcing the alignments with the tidal field of $\Psi_N$ itself, referred to today with the potential's own growth:
\begin{align}
 I(k,z)&=\mathcal A(z)\,\frac{k^2\Psi_N(k,z)}{D_{\Psi_N}(k,z)},\label{eq:ia-potential}\\
 D_{\Psi_N}(k,z)&=\bigg[\frac{P^{\rm lin}_{\Psi_N\Psi_N}(k,z)}{P^{\rm lin}_{\Psi_N\Psi_N}(k,0)}\bigg]^{1/2}.
 \label{eq:ia-growth}
\end{align}
Here $P^{\rm lin}_{\Psi_N\Psi_N}$ is the linear power spectrum of $\Psi_N$ and the amplitude is
\begin{align} \label{eq:ia-amplitude}
 \mathcal A(z)=A_1\Big(\frac{1+z}{1+z_0}\Big)^{\eta_1}\frac{K_{\rm IA}}{h^2},\qquad
 K_{\rm IA}=\frac{\bar C_1\rho_{\rm crit}}{1.5}\Big(\frac{c}{H_{100}}\Big)^2,
\end{align}
with $H_{100}=100\,{\rm km\,s^{-1}\,Mpc^{-1}}$; the factor $h^{-2}$ only converts $k^2$ to $h^2\,\Mpc^{-2}$.
We measure the growth $D_{\Psi_N}$ from the potential at each wavenumber, so it can depend on scale.
The alignment spectra become
\begin{align} \label{eq:ia-potential-spectra}
 P_{XI}=\mathcal A\,\frac{P_{X,k^2\Psi_N}}{D_{\Psi_N}},\qquad
 P^{EE}_{II}=\mathcal A^2\,\frac{P_{k^2\Psi_N,k^2\Psi_N}}{D_{\Psi_N}^2}.
\end{align}
Here $P_{X,k^2\Psi_N}$ is the cross spectrum of $X$ with $k^2\Psi_N$ and $P_{k^2\Psi_N,k^2\Psi_N}$ the spectrum of $k^2\Psi_N$.
$A_1$ and $\eta_1$ keep their meaning; $\Omega_{\rm m}$ and $D$ leave the amplitude.

This form reduces exactly to the standard NLA for a Poisson potential with scale-independent growth.
In that case $k^2\Psi_N=A_{\rm P}\delta$ and $D_{\Psi_N}=(1+z)D$, hence Eq.~(\ref{eq:ia-potential}) gives $I=C_1\delta$ with the $C_1$ of Eq.~(\ref{eq:tatt-amplitudes}).
In this limit the potential today differs from the one at the time when the galaxy forms, to which the linear alignment model refers~\cite{Hirata:2004gc}, by a constant that $A_1$ absorbs, while in an extended model their ratio depends on the model and, through $D_{\Psi_N}(k,z)$, on scale: the meaning of $A_1$ and the comparison of its values between models change accordingly.
Since we detect the NLA amplitude at only a few standard deviations, we leave a more precise treatment of the scale dependence associated with the galaxy-formation epoch to future work.

The replacement covers NLA and TATT only in its NLA limit.
The one-loop terms of Eq.~(\ref{eq:tatt-spectra}) are written for the matter density and we do not generalize them.
They are relevant on nonlinear scales, which analyses of extended models usually remove with linear scale cuts~\cite{DES:2018ufa,DES:2022ccp}.

\subsection{Geometry}\label{sec:model-curvature}

The projections of Sec.~\ref{sec:model-baseline} simplify the geometry in two ways: the Limber spectra approximate the curvature of the sky and space is assumed to be flat.
We restore the full-sky multipole prefactors and allow for spatial curvature, with the radial-mode approximations specified below.

The first concerns the dependence of the lensing fields on the multipole.
We define
\begin{align} \label{eq:prefactors}
 T_\ell=\sqrt{\frac{(\ell+2)(\ell-1)}{\ell(\ell+1)}},\qquad
 F_\ell=\frac{\ell(\ell+1)}{(\ell+\frac12)^2}.
\end{align}
The $\gamma_t$ and $\xi_\pm$ kernels of Eq.~(\ref{eq:real-space}) are the exact full-sky kernels times $T_\ell$ for each shear field, so their spectra are those of the corresponding convergence fields.
Equation~(\ref{eq:limber}) evaluates the angular Laplacian of each lensing, magnification and alignment field as $(\ell+\frac12)^2$, through $k=(\ell+\frac12)/\chi$, where the sphere gives $\ell(\ell+1)$.
Relative to Eq.~(\ref{eq:limber}), each such field therefore has the exact prefactor $F_\ell$ and a shear field $T_\ell F_\ell=\sqrt{(\ell+2)!/(\ell-2)!}/(\ell+\frac12)^2$ in total~\cite{Kilbinger:2017lvu}.
The official pipeline sets $F_\ell=1$, while the exact value is 0.96 at $\ell=2$ and $1-1/(2\ell+1)^2$ in general.
We allow for the exact prefactor, which matters only at the lowest multipoles.

The second is the spatial curvature of the background.
The standard model is written for a flat universe and for curved models it substitutes the transverse distance into the flat formulas.
With spatial curvature $K=-\Omega_{\rm k}(H_0/c)^2$, where $\Omega_{\rm k}$ is the curvature density parameter today, the comoving transverse separation per unit angle at comoving distance $\chi$ is
\begin{align} \label{eq:fk}
 f_K(\chi)=\begin{cases}
 \sin(\sqrt K\chi)/\sqrt K, & K>0,\\
 \chi, & K=0,\\
 \sinh(\sqrt{-K}\chi)/\sqrt{-K}, & K<0,
 \end{cases}
\end{align}
with derivative $\cos_K(\chi)=\dd f_K/\dd\chi$.
The theory code supplies $\chi(z)$ and the spectra of the curved background and the kernels $n_i(\chi)$ are unchanged.

In the Limber spectra and in the lensing windows, $f_K$ replaces $\chi$ wherever a transverse separation enters~\cite{Bartelmann:1999yn},
\begin{align} \label{eq:limber-curved}
 \begin{gathered}
 C^{ij}_{XY}(\ell)=\int\dd\chi\,\frac{W^i_X\,W^j_Y}{f_K^2}\,
 P_{XY}\Big(\frac{\ell+\frac12}{f_K},z(\chi)\Big),\\
 W^i_G(\chi)=\frac32\,\Omega_{\rm m}\Big(\frac{H_0}{c}\Big)^2\frac{f_K(\chi)}{a}
 \int_\chi\dd\chi'\,n_i(\chi')\,\frac{f_K(\chi'-\chi)}{f_K(\chi')},
 \end{gathered}
\end{align}
which reduce to Eqs.~(\ref{eq:limber}) and~(\ref{eq:kernels}) when $K=0$.

The non-Limber contribution to clustering below $\ell=200$ needs more than this substitution, because the spherical Bessel functions of Eq.~(\ref{eq:transfer}) are the radial eigenfunctions of the flat Laplacian.
In a curved background the radial eigenfunctions of the curved Laplacian, with eigenvalue $-k^2=-(q^2-K)$, are the hyperspherical Bessel functions $\Phi^\ell_q(\chi)$~\cite{Kosowsky:1998nc,Lesgourgues:2013bra}, which replace $j_\ell(k\chi)$ in Eq.~(\ref{eq:transfer}).
Their exact evaluation is expensive and for the small curvatures of interest we approximate them to first order in $K$.
With $u=f_K\Phi^\ell_q$ and primes denoting derivatives with respect to $\chi$, they solve
\begin{align} \label{eq:radial}
 u''+\Big[q^2-\frac{\ell(\ell+1)}{f_K^2}\Big]u=0.
\end{align}
Since $1/f_K^2=1/\chi^2+K/3+O(K^2\chi^2)$, to first order in $K$
\begin{align} \label{eq:hyperspherical}
 \Phi^\ell_q(\chi)\simeq\Big(\frac{\tilde q}{q}\Big)^{1/2}\frac{\chi}{f_K(\chi)}\,
 j_\ell(\tilde q\chi),\qquad \tilde q^2=q^2-\frac{K\ell(\ell+1)}3.
\end{align}
At this order we use the continuum form of the completeness relation, with the normalization chosen to preserve it,
\begin{align} \label{eq:completeness}
 \frac2\pi\int\dd q\,q^2\,\Phi^\ell_q(\chi)\,\Phi^\ell_q(\chi')
 =\frac{\delta_D(\chi-\chi')}{f_K^2(\chi)},
\end{align}
with $\delta_D$ the Dirac delta, so that the high-$\ell$ limit is the curved Limber integral of Eq.~(\ref{eq:limber-curved}).
For closed backgrounds the integral additionally approximates the discrete mode sum and requires the projection kernels to vary slowly over the mode spacing.
The transfer of Eq.~(\ref{eq:transfer}) is then the flat one with kernel $n_i\chi/f_K$, which we compute with the same FFTLog transforms at wavenumber $\tilde q$.
The linear power enters at $k^2=\tilde q^2+K[\ell(\ell+1)/3-1]$, the Kaiser term is scaled by $\tilde q^2/k^2$ and wavenumbers without real $q$ and $k$ carry no mode.
In the Limber velocity terms we place each Bessel order at the turning point of Eq.~(\ref{eq:radial}), where $\tilde qf_K\simeq\ell+\frac12$.

In these expressions we neglect the following terms.
In the Limber integrals and in the lensing windows, we neglect terms of relative order $K/k^2$, which come from the curved Poisson operator $\nabla^2+3K$, from the difference between $q$ and $k$ in the power spectrum and from the normalization of the Weyl spectra.
In the non-Limber clustering contribution, we neglect terms of second order in $K\chi^2$ and, in the Kaiser term, terms of relative order $K\chi^2/\ell$.
These projections therefore require $|K|/k^2\ll1$ and $|K|\chi^2\ll1$ over the contributing modes and distances.

\subsection{Point-mass marginalization}\label{sec:model-pm}

The point-mass amplitudes are free, so the normalization of each template of Eq.~(\ref{eq:pm-templates}) does not change the marginalized $\chi^2$ of Eq.~(\ref{eq:chi2}), which depends only on its shape.
The shape is the $\theta^{-2}$ dependence on angle and the relative weights $\beta_{ls}$ of the source bins.
These weights depend on ratios of distances and on the redshift distributions of lenses and sources and therefore on the cosmology and on the calibration of the redshift distributions~\cite{MacCrann:2019ntb,DES:2021qnp}.

As discussed in Sec.~\ref{sec:model-baseline}, the standard analysis computes $\beta_{ls}$ once, at a fiducial flat \LCDM\ cosmology and at the nominal redshift distributions.
This is adequate while the sampled distances stay close to the fiducial ones, but it builds a \LCDM\ geometry into the likelihood.
We instead compute $\beta_{ls}$ at every evaluation of the likelihood, from the distances of the theory code and from the calibrated redshift distributions of Eq.~(\ref{eq:nz-modes}).
In a curved background, the substitution of Eq.~(\ref{eq:limber-curved}) also enters $\Sigma^{-1}_{{\rm crit},s}$ of Eq.~(\ref{eq:sigma-crit}) and the squared distance dividing it in Eq.~(\ref{eq:pm-templates}), which becomes $f_K^2$.

The templates then depend on the sampled parameters and so does the normalization of the marginalized likelihood.
Integrating the Gaussian likelihood over the amplitudes with their Gaussian prior gives
\begin{align}
 -2\ln\mathcal L_{\rm m}&=\chi^2+\ln\det F+{\rm const},\label{eq:pm-marginal}\\
 F&=\sigma_\zeta^{-2}\mathbf 1+U^T\Sigma^{-1}U.\label{eq:pm-X}
\end{align}
Here $\mathcal L_{\rm m}$ is the likelihood marginalized over the amplitudes, $\mathbf 1$ the identity matrix and the constant collects the terms that do not depend on the parameters.
This follows from the Gaussian integral over the $n_a$ amplitudes,
\begin{align} \label{eq:pm-integral}
 \begin{split}
 &\int\dd^{n_a}\zeta\;\mathcal N(\zeta;0,\sigma_\zeta^2\mathbf 1)\,
 e^{-\frac12(r+U\zeta)^T\Sigma^{-1}(r+U\zeta)}\\
 &\qquad=\frac{e^{-\frac12r^T(\Sigma+\sigma_\zeta^2UU^T)^{-1}r}}{\sigma_\zeta^{n_a}\,(\det F)^{1/2}},
 \end{split}
\end{align}
where $\mathcal N(\zeta;0,\sigma_\zeta^2\mathbf 1)$ is their Gaussian prior.
The exponent on the right-hand side is the marginalized $\chi^2$ of Eq.~(\ref{eq:chi2}) and the constant of Eq.~(\ref{eq:pm-marginal}) contains $2n_a\ln\sigma_\zeta$.
By the Woodbury identity~\cite{Petersen:2012cookbook}, $(\Sigma+\sigma_\zeta^2UU^T)^{-1}=\Sigma^{-1}-\Sigma^{-1}UF^{-1}U^T\Sigma^{-1}$, so the marginalization removes the part of the residual along the templates and for a wide prior it depends only on the space that they span.

The matrix $F$ is the inverse covariance of the amplitudes at fixed values of the other parameters.
For fixed templates $\ln\det F$ is a constant and Eq.~(\ref{eq:chi2}) is all that is needed.
For sampled templates it is an Occam factor, which penalizes the parameter values at which the data constrain the amplitudes more tightly.
With the wide prior of the amplitudes, including it corresponds to a flat prior on the physical point masses, while omitting it corresponds to a prior on them that depends on the sampled parameters.

\section{Implementation}\label{sec:implementation}

In this section we describe the implementation of the likelihood and its options.
In Sec.~\ref{sec:impl-accuracy} we discuss its numerical accuracy against a converged calculation, in Sec.~\ref{sec:impl-performance} its performance and in Sec.~\ref{sec:impl-combined} we introduce a combination of the data vector over redshift that we use to display data and predictions.
We give further details in the likelihood documentation.

The likelihood we develop is a Cobaya likelihood component~\cite{Torrado:2020dgo}.
We implement the modeling of Sec.~\ref{sec:model} in the package itself.
Cobaya's theory provider, by default CAMB, supplies only the distances and the spectra of the fields and the FAST-PT one-loop alignment terms.

In Table~\ref{tab:options} we list the options of the likelihood.
The default of each option reproduces the published DES Y6 analysis.
The options fall in four groups.
The first group selects the replacements of Sec.~\ref{sec:model}: the source of lensing, the clustering spectra with their redshift-space distortions, the source of the alignments, the multipole prefactors and the point-mass templates with their Occam factor.
Spatial curvature follows the theory code's $\Omega_{\rm k}$ (Sec.~\ref{sec:model-curvature}) without an option.
The second group selects the modeling: linear or nonlinear spectra, TATT or NLA alignments.
Linear spectra and NLA are needed for models whose nonlinear evolution is not provided by the theory codes and NLA for the alignments sourced by $\Psi_N$.
The third group selects the data.
The scale cuts can be selected from the following: the published cuts, which are the default; cuts that keep only linear scales; the linear cuts extended to the $w$ cross pairs of the lens bins; or either of the latter two with the upper angular limit raised from 250$'$ to 1000$'$.
User-defined angular ranges are also supported.
A second option predicts $w$ for the lens auto-correlations alone or also for the cross pairs, as cuts that keep the cross pairs require.
The fourth group is the numerical grids, as discussed in Sec.~\ref{sec:impl-accuracy}.

In the following, the default configuration is our likelihood with every replacement of the first group at its default, which implements the standard model of Sec.~\ref{sec:model-baseline}, and CosmoSIS is the official DES pipeline~\cite{Zuntz:2014csq,DES:2026zjp}.
The full model switches on every replacement of the first group, with the NLA alignments that the Newtonian-potential source requires.
Both names refer to the first group only: the alignment model, the linear or nonlinear spectra and the data selection are stated for each run, so that the default configuration with NLA alignments on linear scales differs from the full model only in the replacements.

\subsection{Numerical accuracy}\label{sec:impl-accuracy}

We first test the numerical accuracy of the likelihood.
As ground truth, we take its own prediction with all numerical settings converged.
We compare the Y6 3$\times$2pt $\chi^2$ with this converged baseline at four points in parameter space: the fiducial point, a random point, $\Omega_{\rm m}=0.27$ and $\sum m_\nu=0.25$\,eV.
The test is performed for the default and for the full model.
The converged baseline uses each configuration with the likelihood's \opt{accuracy} option at 16, which refines its wavenumber, background, multipole and radial grids 16 times, and CAMB \opt{AccuracyBoost}~4.
Refining CAMB's wavenumber sampling moves $\chi^2$ by at most 0.036 and halving the grid refinement by at most 0.043, so the baseline is known to $\simeq0.04$.
We measure the full model from its own baseline.
The $\chi^2$ is the point-mass-marginalized one; the Occam factor of the full model's sampled templates does not change with the likelihood's grid refinement, to $10^{-13}$ at the fiducial point and is therefore omitted.

Convergence depends on the accuracy of both CAMB and the likelihood grids. With \opt{AccuracyBoost}~1.1, refining only the grids, up to 8 times, results in deviations in $\chi^2$ up to 0.31 from the baseline (0.43 for the full model).
\opt{accuracy}~8 with \opt{AccuracyBoost}~4 reduces these deviations to 0.02 (0.04), at a computational cost 10–20 times that of a cosmological parameter step.
As default we choose the official numerical settings (\opt{accuracy}~1, \opt{AccuracyBoost}~1.1), ensuring consistency with the official pipeline: using the same CAMB version, 1.6.6, and FAST-PT on the official grid of half the power-spectrum resolution, CosmoSIS agrees with it to $10^{-5}$ at these points.
By default our likelihood evaluates FAST-PT on the power-spectrum grid itself, which moves $\chi^2$ by up to 0.03, and it uses CAMB 2.0.5, which moves $\chi^2$ by up to 0.44.
At the four points, in the order above, the default is $\Delta\chi^2=+0.40$, $-0.07$, $+0.42$ and $+0.51$ from its baseline and the full model $+0.44$, $-0.05$, $+0.52$ and $+0.52$ from its own.
The offset varies by up to 0.58 between the four points (0.57 for the full model).
The official pipeline has offsets of the same size, which we measure ourselves: with its CAMB version and numerical settings, where it agrees with our default to $10^{-5}$, it is $+0.29$, $+0.11$, $+0.53$ and $+0.51$ from the baseline converged with that CAMB version.
The refined settings remain available for analyses that need them.

\subsection{Performance}\label{sec:impl-performance}

We now compare the performance of our code with CosmoSIS in the official pipeline.

We implement the likelihood to maximize the reuse of intermediate results and enable a fast/slow decomposition of the parameter space.
A step that changes only nuisance parameters therefore recomputes only the parts of the prediction that depend on them.
In addition, we parallelize the numerical kernels of the likelihood to run on multiple threads.
These kernels are compiled and run in parallel and the predictions are identical for any thread count.

\begin{figure}[!ht]
\centering
\includegraphics{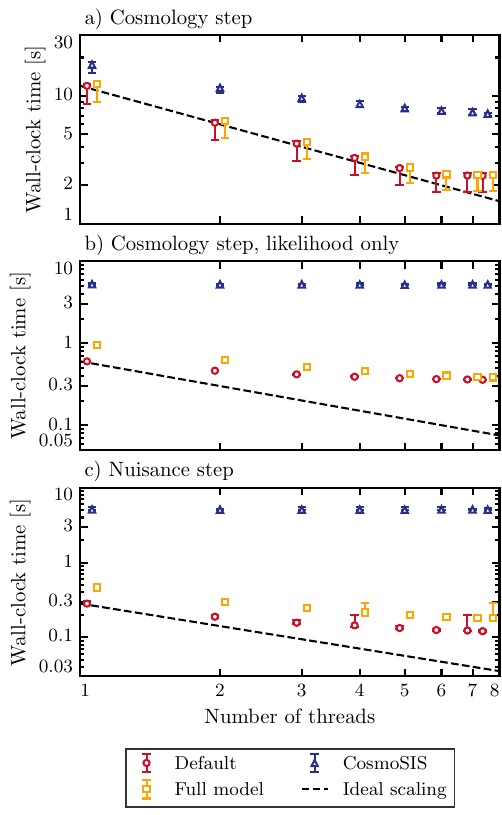}
\caption{\textbf{Thread scaling.}
Wall-clock time of one DES Y6 3$\times$2pt likelihood evaluation against the number of threads.
a) Cosmology step, in which CAMB runs; b) the part of the cosmology step spent in the likelihood, without CAMB; c) nuisance step, which uses cached CAMB results.
Different markers show our default configuration, the full model and the official CosmoSIS pipeline, as in the legend.
Markers have small horizontal offsets for visibility.
The dashed line is ideal scaling from the single-thread time of the default.}
\label{fig:scaling}
\end{figure}
To benchmark the computational performance, we run the code on one to eight threads.
We consider both a cosmology step, which changes the cosmological parameters, and a nuisance step, which changes only the nuisance parameters.
A cosmology step changes $A_{\rm s}$ and $h$, requiring CAMB to be rerun.
A nuisance step changes the first source and lens $n(z)$ modes, the first alignment amplitude and the first lens bias at fixed cosmology.
The likelihood then reuses the CAMB output cached by Cobaya, while CosmoSIS reruns its modules after FAST-PT.
We report each time as the median of twelve evaluations, three at each of the four points of Sec.~\ref{sec:impl-accuracy}, after two warm-up calls.

In Fig.~\ref{fig:scaling} we show the benchmark results. The markers are the median results and the bars span the fastest and slowest of the twelve evaluations.
For a cosmology step, CAMB takes 95\% of the default's time on one thread and 83\% on eight.
From one thread to eight, our default implementation becomes 5.1 times faster and CosmoSIS 2.4 times.
Without CAMB, the likelihood itself takes 0.60\,s of this step on one thread and 0.36\,s on eight for the default and 0.95\,s and 0.39\,s for the full model, as shown in panel (b).
Most of the speed-up occurs within the first four threads.
The one-loop alignment terms of FAST-PT take 0.16\,s of the default's step.
The full model's NLA alignments skip them, while the official pipeline computes them for NLA as well.
Without CAMB, the CosmoSIS step takes 5.2\,s regardless of thread count.
The likelihood itself is therefore about 9 to 15 times faster than CosmoSIS for the default and 6 to 14 times for the full model.
A nuisance step takes our default 0.28\,s on one thread and 0.12\,s on eight and the full model 0.46\,s and 0.18\,s.
CosmoSIS takes 5.1\,s at any thread count, 42 times the default on eight threads.

\subsection{Redshift-combined correlation functions}\label{sec:impl-combined}

\begin{figure*}[!ht]
\includegraphics{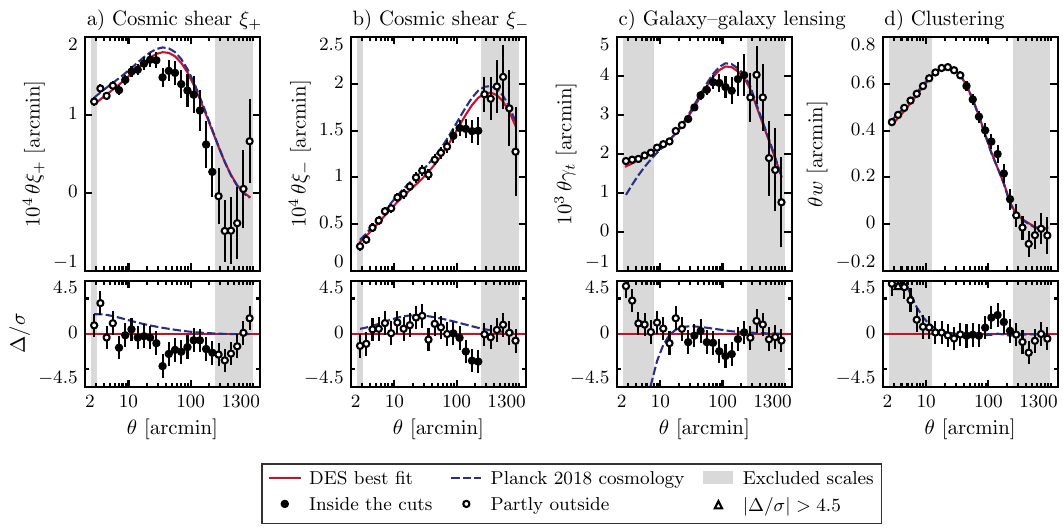}
\caption{\textbf{Redshift-combined DES Y6 data.}
The combined data follow the DES best fit, while the Planck 2018 cosmology predicts more cosmic shear.
DES Y6 3$\times$2pt correlation functions combined over redshift bins, $\theta\xi_+$, $\theta\xi_-$, $\theta\gamma_t$ and $\theta w$ in panels a)--d), Eq.~(\ref{eq:combined-matrix}) and the prediction of the default configuration at its maximum posterior and with the cosmology fixed to the Planck 2018 best fit~\cite{Planck:2018vyg} and the DES nuisance parameters refitted.
Both include their best-fit point-mass amplitudes of Eq.~(\ref{eq:pm-bestfit}) in $\gamma_t$.
Filled markers lie entirely inside the scale cuts, open markers partly outside; gray bands mark angular bins entirely outside, shown for completeness.
Lower panels: data and the Planck prediction minus the DES best fit, in units of the combined error; points beyond $\pm4.5$ are drawn at the edge as triangles, $|\Delta/\sigma|>4.5$ in the legend.}
\label{fig:combined-bestfit}
\end{figure*}

The Y6 data vector has 1690 entries across 65 bin pairs.
Plots of the individual pairs, such as Figs.~3--5 of Ref.~\cite{DES:2026fyc}, can reveal gross failures, but are generally hard to interpret and hide small coherent changes.
The cosmic microwave background (CMB) is the counterexample: a few spectra (TT, TE, EE) carry all the information that is easy to process and interpret~\cite{Planck:2019nip}.

In this section, we work out how to combine the tomographic measurements into one function of angle per statistic, which we use to display data and predictions.
This combination integrates the measurements over redshift.
Redshift-dependent effects remain visible as scale-dependent ones, because each redshift bin projects onto different angles.

Traditionally this has been done by combining the data into a single, merged catalog. However, assuming a linear, redshift-independent bias across the whole redshift range is unrealistic and a fit to such a catalog does not directly connect to the tomographic analysis.

We combine the tomographic measurements instead.
This is possible because all 3$\times$2pt statistics are bilinear in the redshift distributions.
Each real-space statistic of Eq.~(\ref{eq:real-space}) is linear in the angular spectra, which are bilinear in the windows of the two bins, and each window is linear in the normalized distribution of its bin,
\begin{align} \label{eq:nz-normalized}
 n_i=\frac{\hat n_i}{\int\hat n_i\dd z},
\end{align}
with $\hat n_i(z)$ the unnormalized distribution of bin $i$, that is the number of objects (or, for sources, the summed shape weights) per unit redshift.
Bilinearity holds at fixed nuisance parameters of each bin, which the windows absorb so the redshift dependence of the nuisance parameters is retained.
This distinguishes the combined statistic from that of a single merged catalog with one bias.

The merged sample has the unnormalized distribution $\hat N=\sum_i\hat n_i$ and therefore the normalized distribution
\begin{align} \label{eq:merged-weights}
 N(z)=\sum_i\omega_i\,n_i(z),\qquad
 \omega_i=\frac{N_i}{N_{\rm tot}},
\end{align}
where $\omega_i$ is the weight of bin $i$, $N_i=\int\hat n_i\dd z$ the number of objects (or the summed weights) in it and $N_{\rm tot}=\sum_iN_i$.
By bilinearity, the statistics of the merged sample follow from the tomographic ones,
\begin{align} \label{eq:combined}
 \xi_{XY}=\sum_{ij}\omega^X_i\omega^Y_j\,\xi^{ij}_{XY},
\end{align}
where $X$ and $Y$ are the tracers (lens counts or source shear), $\omega^X_i$ is the weight of bin $i$ in the sample of tracer $X$ and $\xi_{XY}$ the statistic of the merged samples.
In matrix form, one linear map $R$ acts on the measured and predicted full data vectors and on the covariance,
\begin{align} \label{eq:combined-matrix}
 d_{\rm c}=Rd,\qquad t_{\rm c}=Rt,\qquad\Sigma_{\rm c}=R\Sigma R^T,
\end{align}
and gives one function of angle for each statistic ($\xi_+$, $\xi_-$, $\gamma_t$, $w$).
Here $d$, $t$ and $\Sigma$ are those of Eq.~(\ref{eq:chi2}), and the subscript c denotes combined quantities.
Each row of $R$ holds the weights $\omega^X_i\omega^Y_j$ of the bin pairs combined into one angular bin of one statistic, normalized by their sum.

As lens weights, we use the object counts per bin and as source weights the effective number densities per bin.
A merged source catalog would instead weight its bins by their summed shape weights, which give more weight to the low-redshift bins.
Therefore the combined source statistics are not exactly those of a merged catalog.
We list both in Table~\ref{tab:weights}.
It would be fully consistent to use other arbitrary weights since they are propagated consistently. One would lose the connection to a merged catalog, but the combined data would still be a valid summary of the tomographic measurements.
\begin{table}[!ht]
\caption{\label{tab:weights} Bin weights of the redshift combination, normalized to unit sum over the listed bins of each row; the combination renormalizes over the bins it keeps.
Lens weights are object counts for Y6 and number densities for Y3 and Y1; source $n_{\rm eff}$ weights, which the combination uses, are effective number densities.
Y6 values are from Table~2 of Ref.~\cite{DES:2026fyc}.
Y3 and Y1 values are those recorded in the official data files~\cite{DES:2021bat, DES:2021bvc, DES:2017tss}.
$\sum w$ weights are the shape weights summed over the selected objects of each source bin in the analysis catalogs: Y6 metadetection~\cite{Yamamoto:2025jsd}, Y3 metacalibration~\cite{DES:2020ekd} and Y1 metacalibration~\cite{DES:2017ibv} in the SPT region; Y1 shapes are unweighted, so its sums are object counts.
}
\begin{ruledtabular}
\begin{tabular}{lrrrrrr}
Bin & 1 & 2 & 3 & 4 & 5 & 6\\
\hline
\multicolumn{7}{l}{Lens}\\
Y6 MagLim++ & 0.202 & 0.145 & 0.154 & 0.194 & 0.151 & 0.153\\
Y3 MagLim & 0.209 & 0.149 & 0.152 & 0.203 & 0.148 & 0.139\\
Y3 redMaGiC & 0.128 & 0.220 & 0.337 & 0.170 & 0.145 & \\
Y1 redMaGiC & 0.097 & 0.250 & 0.368 & 0.220 & 0.064 & \\
\hline
\multicolumn{7}{l}{Source}\\
Y6 $n_{\rm eff}$ & 0.238 & 0.244 & 0.249 & 0.269 & & \\
Y6 $\sum w$ & 0.296 & 0.271 & 0.237 & 0.196 & & \\
Y3 $n_{\rm eff}$ & 0.250 & 0.251 & 0.251 & 0.248 & & \\
Y3 $\sum w$ & 0.317 & 0.286 & 0.236 & 0.160 & & \\
Y1 $n_{\rm eff}$ & 0.275 & 0.280 & 0.295 & 0.150 & & \\
Y1 $\sum w$ & 0.275 & 0.280 & 0.294 & 0.150 & & \\
\end{tabular}
\end{ruledtabular}
\end{table}

We define the data combination with three further choices.
The first is the selection of the bins.
We combine only the bins that enter the analysis, which in the fiducial Y6 selection are all source bins and the lens bins without bin 2, and a cross pair of one sample enters twice, as $ij$ and $ji$.
Since the angular cuts differ between pairs, we combine all pairs contributing to each angular bin.
In the plots, we indicate the fraction of each point's weight that falls within the cuts.
For a $w$ cross pair, we define its cut as the intersection of the cuts applied to its two corresponding auto pairs.

Second, the $w$ of a merged catalog includes the clustering cross-correlations between lens bins, which are nonzero where their distributions overlap.
The Y6 data vector contains all 21 measured pairs, while the analysis uses only the auto-correlations.
The Y3 and Y1 data do not contain the cross pairs and without them the combined $w$ is the $\omega_i^2$-weighted mean of the auto-correlations.

Third, the combined $\gamma_t$ contains the small-scale point-mass contribution that the likelihood marginalizes.
We plot the predictions with the best-fit amplitudes of the analysis,
\begin{align} \label{eq:pm-bestfit}
 \hat\zeta=-F^{-1}U^T\Sigma^{-1}r,
\end{align}
which maximize the likelihood before marginalization, at fixed values of the other parameters, with $F$ from Eq.~(\ref{eq:pm-X}).
The alternative, combining the marginalized covariance of Eq.~(\ref{eq:chi2}), would leave the $\gamma_t$ errors dominated by the unconstrained template modes.

As an example, in Fig.~\ref{fig:combined-bestfit} we show the Y6 data with the prediction of the default configuration at the maximum of its posterior.
The lower panels show the deviations of the data from this prediction, in units of the combined error.
Neighboring combined points are correlated, so these deviations are not independent.
For comparison, we fix the cosmology to the Planck 2018 TT,TE,EE+lowE+lensing best fit~\cite{Planck:2018vyg} and refit the DES nuisance parameters.

\section{\LCDM\ Validation}\label{sec:validation}

In this section, we validate the likelihood in \LCDM.
We show that the default reproduces the official analysis, that each option passes tests against known solutions and that in \LCDM\ the model-independent configuration agrees with the default at the level of predictions and posteriors.

The validation has two steps.
We first compare the predictions of two codes, or of two configurations of one code, at the same points in parameter space, and then their posteriors for the same data.
The two steps test different things.
The first is independent of the data and of the sampler and covers the whole prior, including regions that no posterior reaches.
The second shows how the remaining differences propagate to the constraints and includes what the predictions do not contain, the marginalization over the point-mass amplitudes.

For the first step, we use 10\,000 draws from the prior of the published DES Y6 3$\times$2pt analysis~\cite{DES:2026fyc}.
The cosmological parameters, including the sum of the neutrino masses, the galaxy biases and the alignment amplitudes are uniform within the published ranges.
Most draws lie far from the posterior, at extreme $\Omega_{\rm m}$, $A_{\rm s}$, $\sum m_\nu$ and alignment amplitudes, so the comparison covers the whole region a sampler explores.
We compare three selections of the data: cosmic shear ($\xi_\pm$), 2$\times$2pt ($\gamma_t$ and $w$) and 3$\times$2pt.
We discard a point where either code fails; the official pipeline fails where $\Omega_{\rm b}h^2$ leaves the table from which it interpolates the primordial helium fraction.

We compare two predictions $t_1$ and $t_2$ of the same data vector only through
\begin{align} \label{eq:dtcdt}
 \Delta  \equiv \Delta t^T\Sigma^{-1}\Delta t,\qquad \Delta t=t_2-t_1,
\end{align}
with $\Sigma$ the data covariance of the entries inside the scale cuts, without the point-mass term of Eq.~(\ref{eq:chi2}).
This is the $\chi^2$ of one prediction taken as data for the other and it is independent of the measured data vector and of how well the model fits it.
The $\chi^2$ difference depends on both:
\begin{align} \label{eq:dchi2-split}
 \Delta\chi^2=\Delta + 2\,\Delta t^T\Sigma^{-1} (t_1-d).
\end{align}
If the first model is the reference and the noise is expected to have zero mean, then $\langle\Delta\chi^2\rangle=\Delta$.
For a given data realization the second term grows with the residual: by the Cauchy--Schwarz inequality
\begin{align} \label{eq:dchi2-bound}
 |\Delta\chi^2|\leq \Delta
 +2\sqrt{\Delta}\,\sqrt{\chi^2_1},
\end{align}
where $\chi^2_1=(t_1-d)^T\Sigma^{-1}(t_1-d)$ is the $\chi^2$ of the reference model $t_1$ against the measured data $d$.
At the prior draws the 3$\times$2pt $\chi^2$ has a median of $1.3\times10^4$ and reaches $10^9$, so there $\Delta\chi^2$ measures the misfit more than the agreement.

The difference $\Delta$ also bounds the parameter shifts.
To linear order in the parameters $\vartheta$, a change $\Delta t$ of a Gaussian likelihood's prediction moves its maximum by $\Delta\vartheta$ with
\begin{align} \label{eq:shift-bound}
 \Delta\vartheta^T\mathcal F\Delta\vartheta \leq \Delta,
\end{align}
where $\mathcal F$ is the Fisher matrix.
This means that no combination of parameters moves by more than $\Delta^{1/2}$ of its standard deviation.
The shift is the linear response of the maximum to the change of the prediction, as in Fisher estimates of the bias from a systematic error~\cite{Huterer:2005ez}, and the bound holds because only the part of $\Delta t$ that the parameters can absorb moves them.

For these reasons we report only $\Delta^{1/2}$.
We consider the agreement good when $\Delta^{1/2}\lesssim0.1$, which bounds the parameter shifts to about 0.1 standard deviations, and we refer to this value as the acceptance limit.

For the second step, we sample each configuration through Cobaya with nautilus~\cite{Lange:2023ydq}, an importance nested sampler.
We use the settings of the published analysis~\cite{DES:2026fyc}: 10\,000 live points, 16 neural networks, the exploration phase discarded and all other options at their defaults.
The nuisance priors are those of the published analysis and so are the ranges of $\Omega_{\rm m}$, $\Omega_{\rm b}$ and $A_{\rm s}$.
As in CMB analyses, we use broad uniform priors on $h\in[0.2,1]$ and $n_{\rm s}\in[0.8,1.2]$ and we fix $\sum m_\nu=0.06$\,eV in one massive eigenstate.
We find the best fits with BOBYQA~\cite{BOBYQA,Cartis:2018xum,Cartis:2018jxl} from four starts, one at the highest-posterior sample of the chain following the procedure studied in Appendix H of~\cite{DES:2026zjp}.

\subsection{Reproducing the nominal analysis}\label{sec:val-default}

Our reference is the official DES Y6 CosmoSIS pipeline with the published configuration~\cite{DES:2026fyc,DES:2026zjp}.
In this configuration, the reference pipeline does not compute the one-loop alignment terms of TATT deterministically for extreme parameter values.
FAST-PT runs on a grid of half the resolution of the power spectrum and each term is interpolated onto the power-spectrum grid either logarithmically or linearly, according to whether it changes sign.
For terms that approach zero this test is decided by rounding noise, so the same parameters can give different predictions.
We avoid the issue by computing the one-loop terms with FAST-PT on the power-spectrum grid itself, with no interpolation.
For this comparison, we run the official pipeline in the same way, setting its FAST-PT resolution factor \opt{k\_res\_fac} to 1 instead of the official 0.5; all its other settings are the published ones.

\begin{figure*}[tp]
\includegraphics{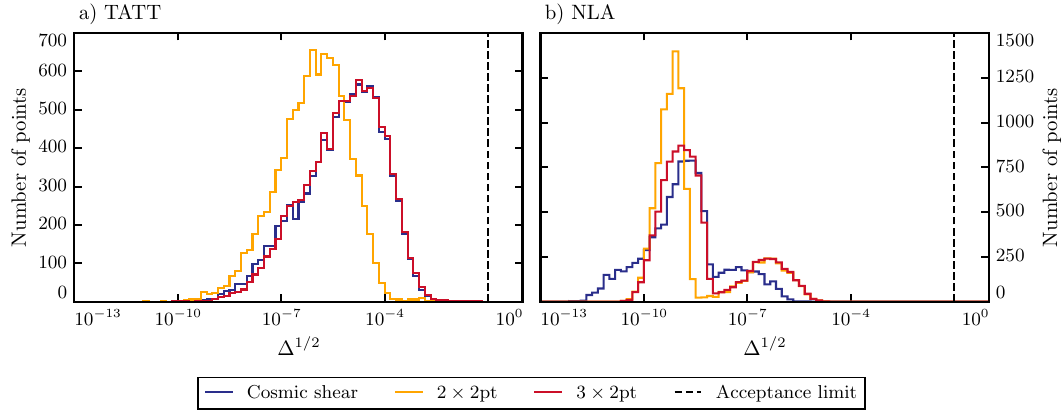}
\caption{\textbf{Agreement with the official pipeline.}
Over the whole prior, our default settings reproduce the official DES Y6 pipeline, with both TATT and NLA alignments.
Histograms of the square root of the prediction difference $\Delta$ of Eq.~(\ref{eq:dtcdt}) between our default configuration and the official CosmoSIS pipeline, at 10\,000 draws from the prior of the published analysis: a) with TATT alignments, both with the FAST-PT alignment terms on the power-spectrum grid; b) with NLA alignments at the same draws, both at their default settings.
Different lines show different data combinations, as in the legend.
The dashed vertical line is the acceptance limit $\Delta^{1/2}=0.1$.}
\label{fig:prior-difference}
\end{figure*}

In Fig.~\ref{fig:prior-difference}a we show the prediction differences.
We keep the points at which both codes of the comparison return a prediction, 98.2\% of the total: the official pipeline stops at the other 1.8\%, where $\Omega_{\rm b}h^2>0.04$ lies beyond the helium table described above.
The median of $\Delta^{1/2}$ is $8\times10^{-6}$ for cosmic shear, $9\times10^{-6}$ for 3$\times$2pt and $10^{-6}$ for 2$\times$2pt.
It stays below $5.9\times10^{-2}$ for cosmic shear, $4.4\times10^{-2}$ for 2$\times$2pt and $6.4\times10^{-2}$ for 3$\times$2pt, more than 1.5 times below the acceptance limit at every point.
The largest differences are at extreme amplitudes, far outside the posterior.
The cosmic-shear and 3$\times$2pt histograms nearly coincide, so the 3$\times$2pt differences come from the shear part.

We repeat the comparison with NLA alignments and both pipelines at their default settings, the official one with its FAST-PT resolution factor of 0.5.
At the same draws, we set the TATT-only parameters to the official NLA values $A_2=\eta_2=b_{\rm TA}=0$, which remove the one-loop terms and with them the non-deterministic interpolation.
In Fig.~\ref{fig:prior-difference}b, we show the prediction differences.
We keep the same 98.2\% of the draws.
The median of $\Delta^{1/2}$ is $10^{-9}$ and it stays below $1.5\times10^{-4}$.
The medians are more than three orders of magnitude below those of the TATT comparison, so the differences there come from the one-loop terms.
About a quarter of the points form a second peak near $10^{-6}$, which follows no single parameter.

\subsection{Impact of model-independent options}\label{sec:val-lcdm}

\begin{figure*}[!ht]
\includegraphics{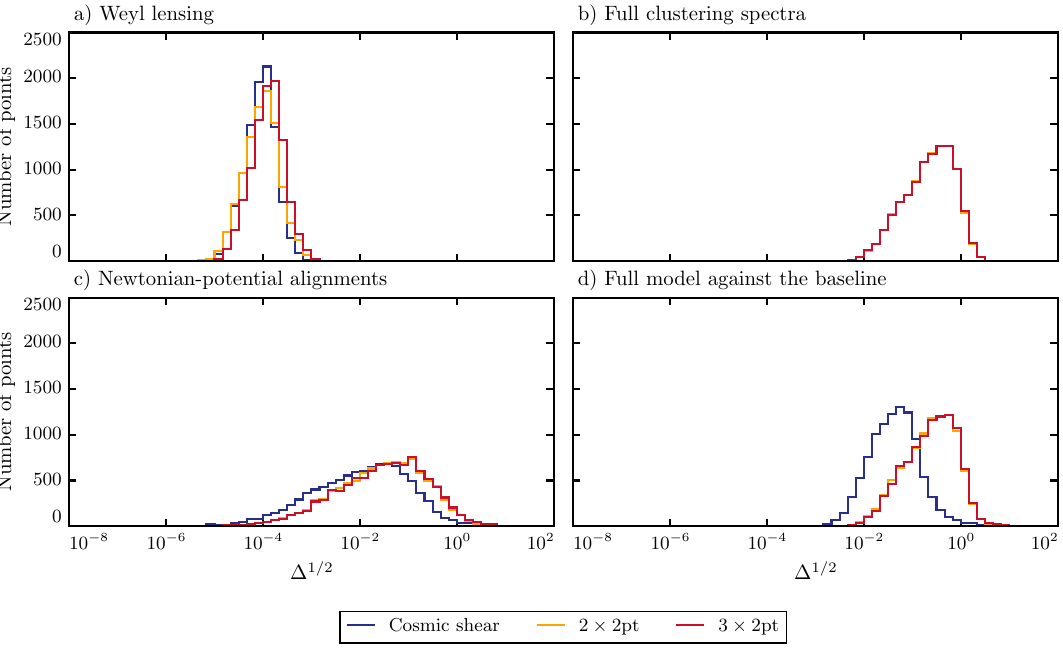}
\caption{\textbf{Impact of the model-independent options.}
In \LCDM, the full clustering spectra change the prediction most, the Newtonian-potential alignments matter only at extreme alignment parameters and Weyl lensing is negligible.
a)--c) Difference caused by switching on each option, on top of the previous ones, starting from our default configuration with NLA alignments: a) Weyl lensing; b) full clustering spectra; c) alignments sourced by the Newtonian potential.
d) Full model against that baseline.
Different lines show different data combinations, as in the legend.
Cosmic shear does not change in b) and is absent there.
}
\label{fig:option-sequence}
\end{figure*}

We now measure how much each model-independent option changes the prediction in \LCDM.
The baseline is our default configuration with NLA alignments, since the model-independent alignment source covers only NLA (Sec.~\ref{sec:model-ia}).
We switch on one option at a time, each on top of the previous ones (Table~\ref{tab:options}), and measure $\Delta^{1/2}$ against the previous step.
The sequence is:
\begin{itemize}
\item Weyl lensing, \opt{lensing\_source: weyl} (Sec.~\ref{sec:model-weyl}).
\item Full clustering spectra, \opt{clustering\_spectra: full}: RSD in every lens-count term and non-separable growth (Sec.~\ref{sec:model-rsd}).
\item Alignments sourced by the Newtonian potential, \opt{alignment\_source: newtonian} (Sec.~\ref{sec:model-ia}).
\end{itemize}
We then compare the full model-independent configuration against the baseline.
The full model, as defined in Sec.~\ref{sec:implementation}, is the last step of the sequence with sampled point-mass templates and their Occam factor.
The sampled templates are not a step of the sequence because they leave the prediction unchanged: they enter only the marginalized $\chi^2$ and its Occam factor, which $\Delta$ does not contain, and therefore their effect is tested in the second step of the validation, with the posteriors.
We use the same 10\,000 prior draws.
In Fig.~\ref{fig:option-sequence} we show the results.

Weyl lensing has a negligible impact: $\Delta^{1/2}\leq1.5\times10^{-3}$, with a median of $10^{-4}$.
In \LCDM\ the Weyl spectra reproduce the Poisson equation since the anisotropic stress from massive neutrinos is negligible, even at the prior extremes.

The full clustering spectra cause the largest change.
In 2$\times$2pt and 3$\times$2pt, $\Delta^{1/2}$ has a median of 0.25 and exceeds 1 at 7.9\% of the points, reaching 3.9.
It grows with $\sigma_8$.
This is the correction to the separable model: RSD at all multipoles and in $\gamma_t$ and scale-dependent growth.

For the Newtonian-potential alignments, $\Delta^{1/2}$ has a median of 0.035 in 3$\times$2pt, but it exceeds 1 at 2.8\% of the points.
These points have large alignment amplitudes ($A_1\gtrsim2$), steep redshift dependence ($\eta_1\gtrsim4$) and $\sum m_\nu=0.2$--0.5\,eV.
This is consistent with the scale-dependent growth from massive neutrinos.

Against the baseline, the full model (panel d) has a median of 0.27 in 3$\times$2pt and exceeds 1 at 10.3\% of the points, dominated by the full clustering spectra.
Cosmic shear changes less, with a median of 0.044.

In this comparison, we draw from the prior, which covers a very large parameter space.
The effect on the posterior follows from the chains and is limited by the amount of prior volume that the data allow.

\subsection{\LCDM\ posteriors}\label{sec:val-chains}

\begin{figure*}[tp]
\includegraphics{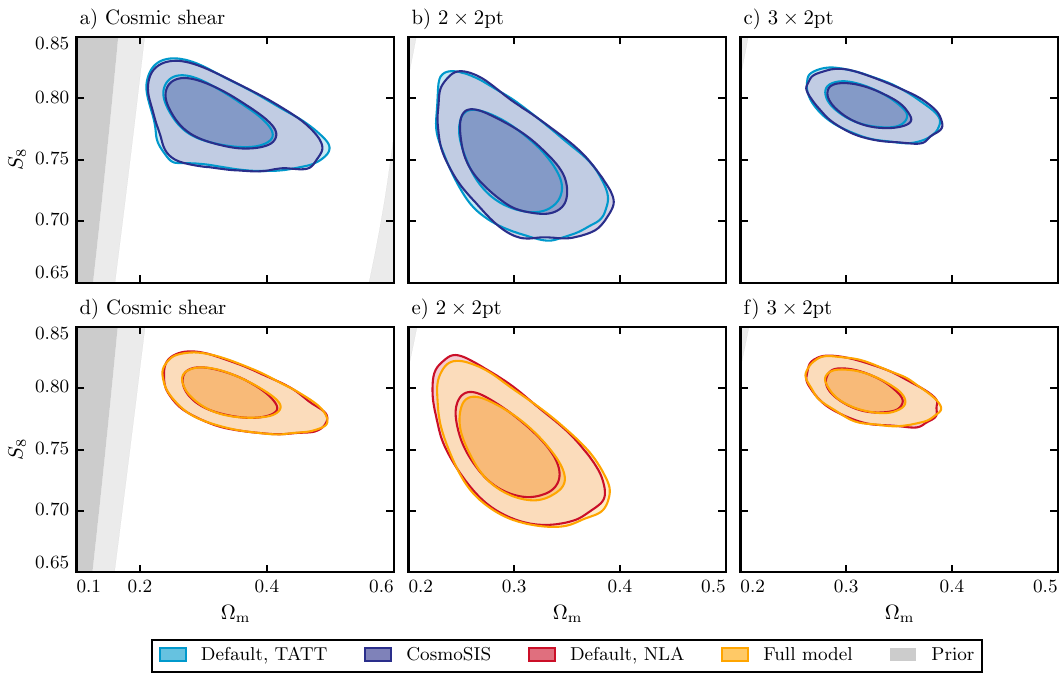}
\caption{\textbf{Default likelihood configuration against CosmoSIS and against the full model.}
The default configuration reproduces the official CosmoSIS posterior and in \LCDM\ the full model reproduces the posterior of the default configuration.
Marginalized 68\% (darker) and 95\% credible regions of $\Omega_{\rm m}$ and $S_8$ from DES Y6 cosmic shear, 2$\times$2pt and 3$\times$2pt.
a)--c) The default configuration, with TATT alignments, and the official CosmoSIS pipeline.
d)--f) The default configuration with NLA alignments, the alignment model of the full model, and the full model; the two therefore differ only in the model-independent options.
The gray shading shows the complement of the cosmological prior shared by the runs of each row: light gray between its 68\% and 95\% regions and darker gray outside 95\%, with the 68\% interior unshaded.}
\label{fig:posterior-default-validation}
\end{figure*}

We now compare the \LCDM\ posteriors of different likelihood configurations.
We show them in the plane of $\Omega_{\rm m}$ and $S_8=\sigma_8(\Omega_{\rm m}/0.3)^{0.5}$.
In panels a)--c) of Fig.~\ref{fig:posterior-default-validation}, we compare the default configuration, with TATT alignments, and the official CosmoSIS pipeline.
As we can see, the two agree to sampling precision for all three data selections.

In panels d)--f) of Fig.~\ref{fig:posterior-default-validation}, we show the comparison between the default configuration and the full model.
Here, the default uses NLA alignments, the alignment model of our full model, so that the two differ only in the model-independent options.
In \LCDM\ these options leave the posteriors virtually unchanged.

All these results are consistent and further validate the bounds of Eq.~(\ref{eq:shift-bound}) with the prediction differences discussed in Sec.~\ref{sec:val-lcdm}.

\section{\LCDM\ at Linear Scales}\label{sec:linear-chains}

Models beyond \LCDM\ often lack a description of nonlinear scales and their analysis has to be restricted to the scales where linear theory holds.
In this section, we study how the likelihood performs in this regime, in \LCDM, where we can compare the results with those of the standard analysis.
On linear scales, we use the linear matter power spectrum, NLA alignments and the linear scale cuts of Table~\ref{tab:options}.
On these scales the likelihood is fully model independent and essentially exact.

\begin{figure*}[tp]
\includegraphics{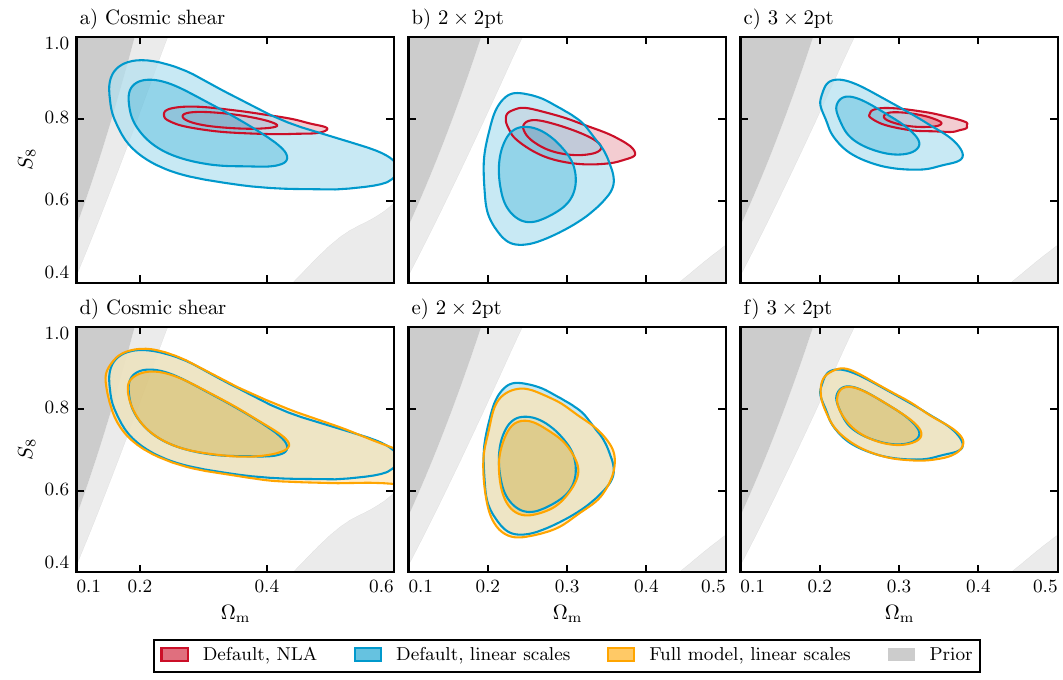}
\caption{\textbf{Default and full-model posteriors on linear scales.}
Marginalized 68\% (darker) and 95\% credible regions of $\Omega_{\rm m}$ and $S_8$ from DES Y6 cosmic shear, 2$\times$2pt and 3$\times$2pt.
a)--c) The default configuration with NLA alignments, with the standard scale cuts and with linear scales.
d)--f) The default configuration and the full model, both on linear scales.
Colors are as in the legend.
Gray shading marks the DES prior with light gray outside 68\% and darker gray outside 95\%.}
\label{fig:posterior-linear-validation}
\end{figure*}

In panels a)--c) of Fig.~\ref{fig:posterior-linear-validation} we compare the default configuration with NLA alignments on the standard scale cuts and on linear scales.
Removing the nonlinear scales costs most of the constraining power on $S_8$, whose uncertainty grows by a factor of about five for cosmic shear, three for 2$\times$2pt and four for 3$\times$2pt.
The linear-scale posteriors remain compatible with those of the standard cuts.

In panels d)--f) of Fig.~\ref{fig:posterior-linear-validation}, we compare the default configuration and the full model, both on linear scales.
As with the standard scale cuts, in \LCDM\ the model-independent options leave the posteriors virtually unchanged.

Linear scales carry less information and it is natural to ask whether data that the standard analysis leaves out can recover part of it.
We consider three additions: lens bin 2, the $w$ cross-correlations between lens bins and larger angular scales.
We show the corresponding posteriors in Fig.~\ref{fig:posterior-linear-additional-data}.
We find that none of these additions recovers much of the constraining power.
Lens bin 2 and the $w$ cross pairs leave the 3$\times$2pt constraint on $S_8$ unchanged.
Interestingly, the $w$ cross pairs do not improve the $S_8$ constraints much, but for 2$\times$2pt they shift its central value toward better agreement with cosmic shear and 3$\times$2pt.
They raise the 2$\times$2pt $S_8$ from $0.658\pm0.074$ to $0.727\pm0.072$, against $0.770\pm0.067$ for cosmic shear and $0.775\pm0.045$ for 3$\times$2pt.
Raising the upper limit of the linear cuts from 250$'$ to 1000$'$ nearly doubles the number of data points, but reduces the uncertainty on $S_8$ by at most 10\%.
With all lens bins and the $w$ cross pairs as well, 3$\times$2pt gives $S_8=0.780\pm0.041$ and $\Omega_{\rm m}=0.283\pm0.035$, with uncertainties about 10\% smaller than for the fiducial selection up to 250$'$.
We warn the reader that this particular data combination may not be fully robust, as explored in Sec.~\ref{sec:good-fit}.

\section{Clustering Dark Energy Example}\label{sec:wcs}

We now apply our likelihood to a model beyond \LCDM\ in which the model-independent options become relevant.
We consider a dark-energy fluid in General Relativity, with constant equation of state $w_{\rm DE}$ and rest-frame sound speed $c_{\rm s}$~\cite{Weller:2003hw}.
For $w_{\rm DE}\neq-1$ this fluid clusters on scales above its sound horizon, which for $c_{\rm s}^2\lesssim10^{-5}$ cover all DES scales.

This model tests the model-independent options because the dark-energy perturbations source the gravitational potentials but are not part of the matter density.
They therefore break the Poisson relation between the Weyl potential and the matter density, change the growth of matter and change the tidal field of $\Psi_N$ that aligns galaxies.
The default model computes lensing, clustering and alignments from the matter power spectrum of CAMB~\cite{Lewis:1999bs,Howlett:2012mh}, which excludes the dark-energy perturbations, and is therefore nearly blind to $c_{\rm s}$.
The full model uses the Weyl and Newtonian potentials, which include them.

We run the default and the full model on linear scales, as in Sec.~\ref{sec:linear-chains}, with the fiducial selection and scales up to 250$'$, so that the two differ only in the model-independent options.
The nonlinear power spectrum of HMCode assumes smooth dark energy, so only linear scales are modeled consistently.
We use cosmic shear, 2$\times$2pt, 3$\times$2pt and 3$\times$2pt with the DES-Dovekie supernovae~\cite{DES:2025sig} to constrain distances and break geometric degeneracies.
We use priors that are flat in $w_{\rm DE}\in[-2,-0.33]$ and in $\log_{10}c_{\rm s}^2\in[-6,0]$, since $c_{\rm s}^2>1$ is superluminal, and the others are as in \LCDM.

\begin{figure*}[tp]
\includegraphics{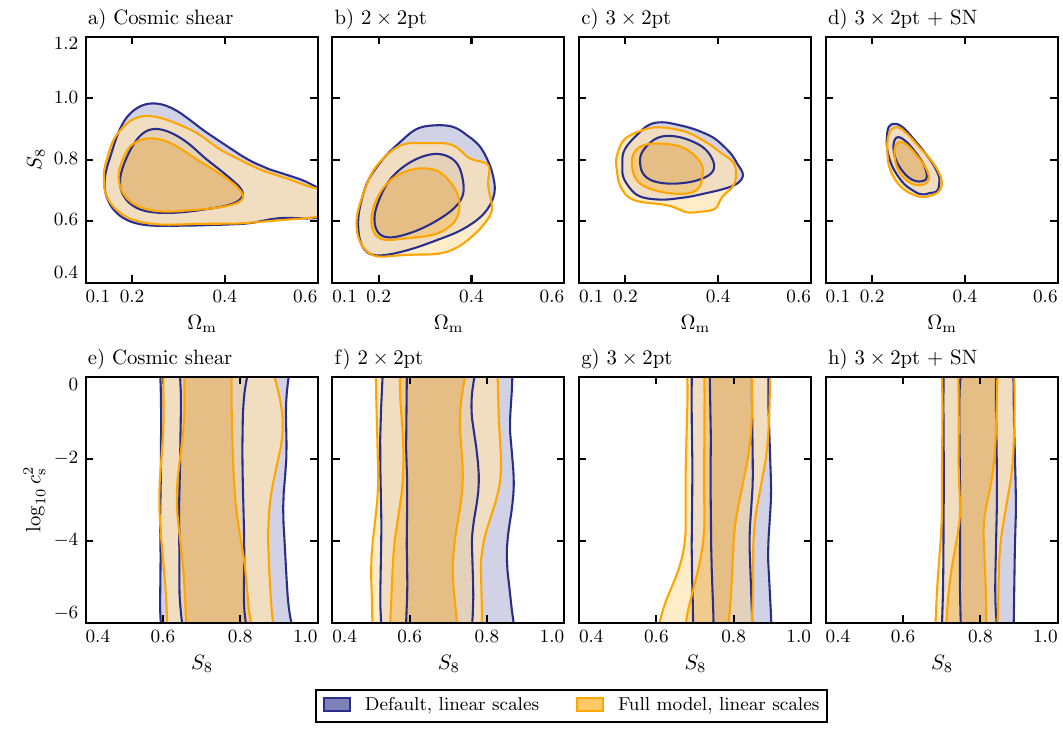}
\caption{\textbf{Default configuration against full model with clustering dark energy.}
When dark energy may cluster, standard assumptions may bias the results.
Marginalized 68\% (darker) and 95\% credible regions from DES Y6 cosmic shear, 2$\times$2pt, 3$\times$2pt and 3$\times$2pt with the DES-Dovekie supernovae, for the default and the full model, as in the legend, both with the fiducial selection on linear scales up to 250$'$.
a)--d) $\Omega_{\rm m}$ and $S_8$, marginalized over the constant equation of state $w_{\rm DE}$ and the sound speed $c_{\rm s}$ of dark energy.
e)--h) $S_8$ and $\log_{10}c_{\rm s}^2$.}
\label{fig:posterior-wcs}
\end{figure*}

In panels a)--d) of Fig.~\ref{fig:posterior-wcs}, we compare the posteriors of $\Omega_{\rm m}$ and $S_8$ of the two models.
The full model lowers $S_8$ by up to 0.5 standard deviations from the default, most in 3$\times$2pt, and moves $\Omega_{\rm m}$ by at most 0.3~$\sigma$.
Supernovae break geometric degeneracies and measure $w_{\rm DE}$ for which we find $w_{\rm DE}=-0.875\pm0.057$ for the default and $-0.881\pm0.060$ for the full model.
Note that differences between the two results arise only from the modeling and every other aspect of the analysis is identical.

In panels e)--h) of Fig.~\ref{fig:posterior-wcs} we show $S_8$ against the DE sound speed.
Every data combination leaves $c_{\rm s}$ mostly unconstrained but with a non-trivial correlation with $S_8$ when clustering of DE is properly included.
In the full model $S_8$ is correlated with $c_{\rm s}$, because a small sound speed allows dark energy to cluster on the DES scales.
On scales above its sound horizon, dark energy falls into the potential wells of matter with density contrast $\delta_{\rm DE}\simeq(1+w_{\rm DE})\,\delta/(1-3w_{\rm DE})$~\cite{Sapone:2009mb}.
For $w_{\rm DE}>-1$ these perturbations have the sign of the matter ones and add to the source of the potentials a fraction $(1-\Omega_{\rm m})\,\delta_{\rm DE}/(\Omega_{\rm m}\,\delta)$.
The full model takes lensing and alignments from the potentials, which include this contribution, and fits the same signal with smaller matter fluctuations, so with a lower $S_8$.
By contrast, the default model, which leaves out this contribution, finds the same $S_8$ at all sound speeds.
As $c_{\rm s}$ grows, the sound horizon extends over the DES scales and pressure keeps dark energy smooth on them and for $c_{\rm s}^2\gtrsim10^{-2}$ the two models agree.
For $w_{\rm DE}<-1$ the dark-energy perturbations have the opposite sign and raise $S_8$ instead.
Without supernovae $w_{\rm DE}$ spans both sides of $-1$ and the two shifts partly cancel.
The supernovae select $w_{\rm DE}>-1$ and including them lowers the mean $S_8$ at small sound speeds.

\section{Posterior analysis}\label{sec:posterior-analysis}

In this section, we analyze the posteriors of the previous sections in more detail.
We first test whether the best fits describe the data as a whole in Sec.~\ref{sec:good-fit}, and in their parts in Sec.~\ref{sec:conditional-good-fit}, and whether the data move the calibration parameters away from their priors in Sec.~\ref{sec:prior-compatibility}.
We then identify the parameter combinations constrained by the data in Sec.~\ref{sec:measured-params}, and compare the linear-scale results with CMB observations in Sec.~\ref{sec:cmb-consistency}.
For each test, we derive the relevant statistic and discuss the main results.
We present the complete results in the tables at the end of the paper.

In total, we perform about a thousand tests, of which we estimate that 50 to 100 are really independent, since the runs share most of their data and many tests differ only in analysis choices intended to reproduce the same results.
We therefore flag a result, in bold in the tables, only when its probability is below $10^{-3}$, corresponding to a significance above 3.3 standard deviations.
At this threshold, we expect about one false flag, a result flagged by chance alone, if all the tests were independent.
For 50 to 100 independent tests, the probability of at least one false flag is approximately 5 to 10\%.
Note this is only an order of magnitude estimate that serves to guide the interpretation of the results.

\subsection{Goodness of fit}\label{sec:good-fit}\

We now test whether the best fits of the previous sections describe the data.
We consider all the configurations discussed so far: the \LCDM\ fits with the standard scale cuts of Sec.~\ref{sec:val-chains}, the \LCDM\ fits on linear scales of Sec.~\ref{sec:linear-chains} and the clustering dark energy fits of Sec.~\ref{sec:wcs}.

We measure the goodness of fit with the $\chi^2$ of Eq.~(\ref{eq:chi2}) at the maximum posterior, evaluated over the $N_{\rm data}$ data points inside the cuts.
With informative priors, the fit does not remove one degree of freedom per parameter, but one per parameter that the data constrain.
For the $N_{\rm s}$ sampled parameters the number of parameters that the data constrain beyond their priors is~\cite{Raveri:2018wln}:
\begin{align} \label{eq:neff-sampled}
 N_{\rm eff}^{\rm s}&=N_{\rm s}-{\rm tr}\big[(\mathcal C_\Pi^{\rm s})^{-1}\mathcal C_p^{\rm s}\big],
\end{align}
where $\mathcal C_p^{\rm s}$ and $\mathcal C_\Pi^{\rm s}$ are their posterior and prior covariances; the superscript indicates the set of parameters to which each covariance refers.
A parameter that the data measure much better than its prior counts as one and a prior-dominated one as zero.
We estimate $\mathcal C_p^{\rm s}$ from the samples and $\mathcal C_\Pi^{\rm s}$ from a prior-only chain.

In this case we need to take into account an additional subtlety.
We marginalize the point-mass amplitudes analytically rather than sampling them, but they nevertheless contribute to the number of parameters constrained by the data and must be accounted for.
With the wide DES prior the data constrain all of them: each of the $n_a$ amplitudes, one per lens bin, effectively removes one degree of freedom.
To demonstrate this, we apply Eq.~(\ref{eq:neff-sampled}) to the amplitudes.
Their prior covariance is $\sigma_\zeta^2\mathbf 1$ and, at fixed sampled parameters, their posterior covariance is $F^{-1}$ of Eq.~(\ref{eq:pm-X}).
Their effective number of constrained parameters is therefore
\begin{align} \label{eq:neff-pm}
 N_{\rm eff}^{\rm pm}=n_a-\sigma_\zeta^{-2}\,{\rm tr}\,F^{-1}
 = \sum_{i=1}^{n_a}\Big(1-\frac1{\lambda_i}\Big),
\end{align}
where $\lambda_i$ are the eigenvalues of $\sigma_\zeta^2F=\mathbf 1+\sigma_\zeta^2U^T\Sigma^{-1}U$, which quantify the ratios of the prior to the posterior variance of the amplitudes along the eigenvectors of $F$, so that $\sigma_\zeta^{-2}\,{\rm tr}\,F^{-1}=\sum_i1/\lambda_i$.
For each combination of amplitudes, $\lambda_i-1$ measures the ratio of the information from the data to that from the prior.
An amplitude that the data measure, $\lambda_i\gg1$, counts as one and one that they cannot reach, $\lambda_i\to1$, as zero.
The amplitudes and the sampled parameters have independent priors, so their effective parameter counts add.
Eq.~(\ref{eq:neff-pm}) holds the sampled parameters fixed and allowing their uncertainties to vary changes the result only at order $\sigma_\zeta^{-2}$.
With the DES width $\sigma_\zeta=10^4$ we have $N_{\rm eff}^{\rm pm}\simeq n_a$.

The goodness of fit probability then follows from~\cite{Raveri:2018wln}
\begin{align}
 N_{\rm eff}&=N_{\rm eff}^{\rm s}+n_a,\label{eq:neff}\\
 p&=P\big(\chi^2_{N_{\rm data}-N_{\rm eff}}\geq\chi^2\big),\label{eq:pte}\\
 n_\sigma&=\sqrt2\,{\rm erf}^{-1}(1-p),\label{eq:nsigma}
\end{align}
where $\chi^2_\nu$ is a $\chi^2$ variable with $\nu$ degrees of freedom, $p$ is the probability to exceed and $n_\sigma$ the equivalent number of Gaussian standard deviations.

In Fig.~\ref{fig:full-bestfits-combined}, we show the best fitting models with the standard scale cuts and at linear scales against the combined measurements.
This type of figure is useful for a visual assessment of the goodness of fit.
In Figs.~\ref{fig:full-bestfits-shear}, \ref{fig:full-bestfits-clustering} and~\ref{fig:full-bestfits-lensing}, we show this comparison for every bin pair.
These plots also illustrate the value of compressing the data vector for each probe into a single figure.

In Table~\ref{tab:goodness}, we list the goodness of fit tests for all the best fits models we derive.

The results show that the model-independent options do not change the goodness of fit.
The default configuration and the full model fit the data equally well in every case.
Cosmic shear is fit well in every configuration, within 1.7 standard deviations.
With the standard scale cuts 3$\times$2pt is fit at 2.2 to 2.3 standard deviations, consistent with the results obtained by the official CosmoSIS pipeline.
Adding lens bin 2 raises this to 2.7 to 2.8 standard deviations.
On linear scales up to 250$'$ all best fits are acceptable, within 2.2 standard deviations, also with lens bin 2 and the $w$ cross pairs.
When scales above 250$'$ are included, the fits are in tension with the data, with 3$\times$2pt data at 2.9 to 3.6 standard deviations.
Including clustering dark energy does not improve the fit.

\subsection{Conditional Goodness of Fit}\label{sec:conditional-good-fit}

The $\chi^2$ tests in the previous section probe each fit as a whole but they do not indicate which part of the data is poorly fit.
In this section, we test subsets of the data, such as a probe or a redshift bin, at the best fit of the joint fit. Since the subsets are correlated, we split the total $\chi^2$ into a contribution from one subset and that from the remaining data defining a conditional statistic that accounts for their correlations.
We first discuss the statistics and their distributions, and then apply them to the 3$\times$2pt fits of Sec.~\ref{sec:good-fit}.

The split requires the likelihood with the data covariance $\Sigma$ alone.
We therefore start from the likelihood before the marginalization over the point-mass amplitudes and treat the amplitudes as parameters, on the same footing as the sampled ones.
We call $\vartheta$ the full set of $N_\vartheta=N_{\rm s}+n_a$ parameters and $\vartheta_p$ the maximum of their joint posterior.
At $\vartheta_p$ the amplitudes take the values of Eq.~(\ref{eq:pm-bestfit}), and the residual of the prediction $t+U\zeta$ is therefore $\hat r=r+U\hat\zeta$.
The hat only adds the point-mass contribution: $\hat r$ differs from $r$ on the $\gamma_t$ entries alone, where the templates are non-zero.
The goodness-of-fit statistic of Ref.~\cite{Raveri:2018wln} is minus twice the log-likelihood at this point,
\begin{align} \label{eq:qmap}
 Q_{\rm MAP}\equiv-2\ln\mathcal L(\vartheta_p)=\hat r^T\,\Sigma^{-1}\,\hat r,
\end{align}
where here and below we drop the constants normalization terms.
$Q_{\rm MAP}$ is the $\chi^2$ of Eq.~(\ref{eq:chi2}) minus prior term $\hat\zeta^T\hat\zeta/\sigma_\zeta^2$.
Because the prior is wide, this term is negligible and $Q_{\rm MAP}$ reduces to the statistic of Sec.~\ref{sec:good-fit}.

We now split the data vector into a subset $A$ of $N_A$ entries and the rest, $B$, of $N_B$ entries.
The probability of the data is the probability of $A$ times the probability of $B$ given $A$, consequently, the likelihood factorizes as $\mathcal L=\mathcal L_A\,\mathcal L_{B|A}$ where a Gaussian likelihood both factors are Gaussian: the first with the covariance block $\Sigma_{AA}$ of entries of $A$, the second for the entries of $B$ once those of $A$ are known.
Since the noise of the two subsets is correlated, the residual of $A$ predicts a part of the residual of $B$ and only the remainder is new information:
\begin{align} \label{eq:conditional-residual}
 \begin{split}
 r_{B|A}&=r_B-\Sigma_{BA}\Sigma_{AA}^{-1}\,r_A,\\
 \Sigma_{B|A}&=\Sigma_{BB}-\Sigma_{BA}\Sigma_{AA}^{-1}\Sigma_{AB},
 \end{split}
\end{align}
where subscripts select the entries of a subset and the blocks of $\Sigma$.
Here $r_{B|A}$ is the residual of $B$ minus its expectation given the residual of $A$, $\Sigma_{B|A}$ is its covariance and $\hat r_{B|A}$ is the same with $\hat r$ in place of $r$.
Without correlations between the two subsets these reduce to $r_B$ and $\Sigma_{BB}$.
Evaluating both factors at $\vartheta_p$ splits the statistic of Eq.~(\ref{eq:qmap}) into
\begin{align} \label{eq:qmap-split}
 \begin{split}
 Q_{\rm MAP}&=Q_{\rm MAP}^{A}+Q_{\rm MAP}^{B|A},\\
 Q_{\rm MAP}^{A}&\equiv-2\ln\mathcal L_A(\vartheta_p)=\hat r_A^T\,\Sigma_{AA}^{-1}\,\hat r_A,\\
 Q_{\rm MAP}^{B|A}&\equiv-2\ln\mathcal L_{B|A}(\vartheta_p)=\hat r_{B|A}^T\,\Sigma_{B|A}^{-1}\,\hat r_{B|A}.
 \end{split}
\end{align}
The first term tests $A$ alone at the best fit to all the data, without refitting it and the second tests $B$ given the data of $A$.
The split depends on the order of the subsets i.e. exchanging them gives $Q_{\rm MAP}=Q_{\rm MAP}^{B}+Q_{\rm MAP}^{A|B}$, where $Q_{\rm MAP}^{A|B}$ tests a subset given all the rest of the data.
This conditional statistic is the one that identifies the part of the data that is poorly fit.

To turn these statistics into probabilities we need their distributions over realizations of the data.
As in Ref.~\cite{Raveri:2018wln}, we work in the Gaussian linear model (GLM): the likelihood is Gaussian, with covariance $\Sigma$, the priors are Gaussian, with covariance $\mathcal C_\Pi$, and the prediction is linear in the parameters, with derivatives $M=\partial(t+U\zeta)/\partial\vartheta$.
Without a superscript, $\mathcal C_\Pi$ and the posterior covariance $\mathcal C_p$ refer to all $N_\vartheta$ parameters, amplitudes included.
In the GLM approximation, the evidence is Gaussian-distributed in data space. We draw data realizations, $d$, from the evidence i.e. with parameters drawn from the prior and noise drawn from the likelihood.
Data realizations scatter around the prediction of the prior mean, $\bar d$, with covariance
\begin{align} \label{eq:evidence-covariance}
 \big\langle(d-\bar d)(d-\bar d)^T\big\rangle=\Sigma+M\,\mathcal C_\Pi M^T.
\end{align}
For each realization the posterior is Gaussian, with covariance
\begin{align} \label{eq:posterior-covariance}
 \mathcal C_p=\big(\mathcal C_\Pi^{-1}+M^T\Sigma^{-1}M\big)^{-1},
\end{align}
where $M^T\Sigma^{-1}M$ is the information on the parameters in the data, which adds to that of the prior.
The maximum of the posterior moves linearly with the data and so does the residual:
\begin{align} \label{eq:residual-linear}
 \hat r=-\big(\mathbf 1-\Sigma_t\Sigma^{-1}\big)(d-\bar d),\qquad \Sigma_t=M\,\mathcal C_pM^T.
\end{align}
Here $\Sigma_t$ is the posterior covariance of the prediction, projected back in data space, and $\Sigma_t\Sigma^{-1}$ is the part of a fluctuation of the data that the best fit follows.
The residual has zero mean and, from Eqs.~(\ref{eq:evidence-covariance}) and~(\ref{eq:residual-linear}), covariance
\begin{align} \label{eq:residual-covariance}
 \begin{split}
 \big\langle\hat r\,\hat r^T\big\rangle&=\big(\mathbf 1-\Sigma_t\Sigma^{-1}\big)\big(\Sigma+M\,\mathcal C_\Pi M^T\big)\big(\mathbf 1-\Sigma^{-1}\Sigma_t\big)\\
 &=\Sigma-\Sigma_t,
 \end{split}
\end{align}
where the second equality uses Eq.~(\ref{eq:posterior-covariance}).
The residual scatters less than the noise, because the fit removes the part of the noise that the prediction can follow.

Each statistic of Eq.~(\ref{eq:qmap-split}) is then quadratic in Gaussian variables with zero mean.
If the covariance of $\hat r_A$ were $\Sigma_{AA}$, $Q_{\rm MAP}^{A}$ would be a $\chi^2$ variable with $N_A$ degrees of freedom.
With the covariance of Eq.~(\ref{eq:residual-covariance}) its mean is lower,
\begin{align}
 \big\langle Q_{\rm MAP}^{A}\big\rangle&={\rm tr}\big(\Sigma_{AA}^{-1}[\Sigma-\Sigma_t]_{AA}\big)=N_A-N_{\rm eff}^{A},\label{eq:qmap-mean}\\
 N_{\rm eff}^{A}&={\rm tr}\big(\Sigma_{AA}^{-1}[\Sigma_t]_{AA}\big)={\rm tr}\big[\big(\mathcal C_{pA}^{-1}-\mathcal C_\Pi^{-1}\big)\mathcal C_p\big].\label{eq:neff-subset}
\end{align}
The last equality follows from $[\Sigma_t]_{AA}=M_A\,\mathcal C_pM_A^T$, with $M_A$ the rows of $M$ in $A$, and from Eq.~(\ref{eq:posterior-covariance}) applied to $A$: the information on the parameters in $A$ is $M_A^T\Sigma_{AA}^{-1}M_A=\mathcal C_{pA}^{-1}-\mathcal C_\Pi^{-1}$, where $\mathcal C_{pA}$ is the posterior covariance of a fit to $A$ alone.
$N_{\rm eff}^{A}$ is the number of parameters that $A$ constrains within the joint fit.
If the prior and the rest of the data fix the parameters, $N_{\rm eff}^{A}\to0$ and $Q_{\rm MAP}^{A}$ has $N_A$ degrees of freedom.
If $A$ alone constrains them, $\mathcal C_{pA}=\mathcal C_p$ and Eq.~(\ref{eq:neff-subset}) becomes $N_\vartheta-{\rm tr}\big(\mathcal C_\Pi^{-1}\mathcal C_p\big)$, the $N_{\rm eff}$ of the joint fit of Sec.~\ref{sec:good-fit}.

The same steps apply to $Q_{\rm MAP}^{B|A}$, since $\hat r_{B|A}$ is linear in $\hat r$.
The information in $B$ given $A$ is that of all the data minus that of $A$, $\mathcal C_p^{-1}-\mathcal C_{pA}^{-1}$, and therefore the mean is $N_B-N_{\rm eff}^{B|A}$ with
\begin{align} \label{eq:neff-conditional}
 N_{\rm eff}^{B|A}=N_\vartheta-{\rm tr}\big(\mathcal C_{pA}^{-1}\mathcal C_p\big).
\end{align}
This is Eq.~(\ref{eq:neff-sampled}) with the posterior of $A$ in place of the prior: for $B$, the data of $A$ act as a prior.
The two counts of Eqs.~(\ref{eq:neff-subset}) and~(\ref{eq:neff-conditional}) add up to the $N_{\rm eff}$ of the joint fit, as the two statistics add up to $Q_{\rm MAP}$.

As Ref.~\cite{Raveri:2018wln} does for $Q_{\rm MAP}$, we approximate the distribution of each statistic with that of a $\chi^2$ variable with the same mean.
The probability to exceed and the number of standard deviations then follow from Eqs.~(\ref{eq:pte}) and~(\ref{eq:nsigma}), with $N_A-N_{\rm eff}^{A}$ degrees of freedom for $Q_{\rm MAP}^{A}$ and $N_B-N_{\rm eff}^{B|A}$ for $Q_{\rm MAP}^{B|A}$.
The approximation is exact when each parameter combination is either fully measured by the data or fixed by its prior and conservative in between: the $\chi^2$ variable has a larger variance than the statistic and therefore, if anything, underestimates tensions.

In practice both counts need only $\Sigma_t$, which we obtain from the posterior predictive samples of the joint fit.
We do not fit any subset alone: one chain tests all its subsets.
Since the chains do not sample the amplitudes, we write
\begin{align} \label{eq:prediction-covariance}
 \Sigma_t={\rm cov}\big(t+U\hat\zeta\big)+UF^{-1}U^T.
\end{align}
The first term is the covariance, over the posterior samples, of the prediction with the amplitudes of Eq.~(\ref{eq:pm-bestfit}), which depend on each sample through its residual.
The second term is the covariance of the amplitudes at fixed values of the other parameters, with $F$ of Eq.~(\ref{eq:pm-X}) at the best fit.
We estimate the first term from samples drawn from each chain.
We use 2000 samples for each covariance.
As a check, we also evaluate it in the linear model itself, as $J\big((\mathcal C_\Pi^{\rm s})^{-1}+J^T\Sigma^{-1}J\big)^{-1}J^T$, where $J$ is the derivative of $t+U\hat\zeta$ with respect to the sampled parameters at the best fit.
We compute $J$ from differences over 0.1 posterior standard deviations.
The two estimates agree within 0.6 in $N_{\rm eff}$.

We apply these tests to the 3$\times$2pt fits of Table~\ref{tab:goodness} obtained with our likelihood.
For clustering dark energy on linear scales up to 250$'$ we also test the 3$\times$2pt data at the best fits of the joint fits with the supernovae, whose noise is independent of the DES data.
For each fit, we test three probes $\xi_\pm$, $\gamma_t$ and $w$; each lens bin, with its $\gamma_t$ entries and all the $w$ pairs that contain it; and each source bin, with all the $\xi_\pm$ and $\gamma_t$ pairs that contain it.
On linear scales, we also test the data that a fit adds to the fiducial selection: lens bin 2, the $w$ cross pairs and the scales above 250$'$.
We test each subset alone, with $Q_{\rm MAP}^{A}$, and given the rest of the data, with $Q_{\rm MAP}^{A|B}$.

In Tables~\ref{tab:conditional-goodness-standard} to~\ref{tab:conditional-goodness-wcs-large}, we report the results of the tests.
With the standard scale cuts no part of the data is poorly fit: every subset is within 2.5 standard deviations, both alone and given the rest of the data.
On linear scales up to 250$'$ every probe is fit within 2.5 standard deviations and the data that the standard analysis leaves out, lens bin 2 and the $w$ cross pairs, are fit within 1.4~$\sigma$.
Among the bins only lens bin 5 stands out, at 2.8 to 3.0 standard deviations given the rest of the data in eight of the nine fits.
The results depend little on the analysis: the default configuration and the full model agree within 0.2 standard deviations, the clustering dark energy fits repeat the \LCDM\ fits to the same data within 0.12~$\sigma$ and the joint fits with the supernovae repeat the fits to 3$\times$2pt alone within 0.1~$\sigma$.
With scales up to 1000$'$, the scales up to 250$'$ are still fit within 1.9 standard deviations, indicating that the tension arises from the additional scales.
These scales are outside the range of the published analysis and may be affected by systematic effects.

The 25 tests that report a tension all belong to the fits with scales up to 1000$'$, in addition to the tests of the full data vectors for the three fits flagged in Sec.~\ref{sec:good-fit}.
Thirteen of them concern the scales above 250$'$.
Conditioned on the rest of the data, the cosmic shear in this range is flagged in all six fits, at 3.6 to 4.1 standard deviations, although when tested alone it reaches only 3.1~$\sigma$.
With all lens bins the scales above 250$'$ as a whole are flagged alone, at 3.4 to 3.8~$\sigma$, and with the $w$ cross pairs also given the rest of the data, at 4.2~$\sigma$, the largest value.
In the three fits with all lens bins and the $w$ cross pairs, lens bin 5 is flagged as well, at 3.4 to 3.6~$\sigma$ alone and given the rest of the data, and so is 2$\times$2pt given the rest of the data, at 3.4~$\sigma$.
Source bin 2 is flagged given the rest of the data in three fits, at 3.3 to 3.4~$\sigma$, although when tested alone it is fit within 0.9~$\sigma$.

\subsection{Prior compatibility}\label{sec:prior-compatibility}

The magnification coefficients $\alpha_i$ of Eq.~(\ref{eq:counts}), the redshift mode coefficients $u_{iq}$ of Eq.~(\ref{eq:nz-modes}) and the shear calibrations $m_i$ of Eq.~(\ref{eq:shear-calibration}) have Gaussian priors that come from external calibration, as described in Sec.~\ref{sec:model-baseline}.
The data provide additional information about these parameters and can shift their posterior means relative to their prior means.
A large shift could indicate a disagreement between the data and the external calibration, or that the calibration parameters compensate for shortcomings in the model. In this section, we test whether the observed shifts are consistent with the statistical fluctuations expected when updating the priors with the data.

We call $\bar\vartheta_\Pi$ and $\bar\vartheta_p$ the prior and posterior means of the parameters.
The shift $\bar\vartheta_p-\bar\vartheta_\Pi$ is not the difference of two independent measurements, because the posterior is informed by the prior.
Its expected size is therefore not set by the sum of the two covariances.
To determine the expected size, we again consider the GLM of Sec.~\ref{sec:conditional-good-fit}, in which the posterior mean is the maximum of the posterior and moves linearly with the data,
\begin{align} \label{eq:mean-shift}
 \bar\vartheta_p-\bar\vartheta_\Pi=\mathcal C_pM^T\Sigma^{-1}(d-\bar d).
\end{align}
Without data fluctuations, $d=\bar d$, the posterior mean coincides with the prior mean.
Over data realizations drawn from the evidence, with the covariance of Eq.~(\ref{eq:evidence-covariance}), the shift has zero mean and covariance
\begin{align} \label{eq:shift-covariance}
 \begin{split}
 &\big\langle(\bar\vartheta_p-\bar\vartheta_\Pi)(\bar\vartheta_p-\bar\vartheta_\Pi)^T\big\rangle\\
 &\quad=\mathcal C_pM^T\Sigma^{-1}\big(\Sigma+M\,\mathcal C_\Pi M^T\big)\Sigma^{-1}M\,\mathcal C_p\\
 &\quad=\mathcal C_\Pi-\mathcal C_p,
 \end{split}
\end{align}
where the last equality uses Eq.~(\ref{eq:posterior-covariance}).
The covariance of the shift is therefore set by the reduction in
parameter covariance from prior to posterior.
If the data barely improves the constraints
(i.e. $\mathcal C_p\simeq\mathcal C_\Pi$), the expected shift is small, whereas parameters that are well constrained by data (i.e. $\mathcal C_p \ll \mathcal C_\Pi$), move by as much as the prior allows indicating that the expected shift is as large as the improvement of the posterior over the prior.
Although derived for the full parameter vector, the result also
applies to any subset of calibration parameters: the mean shift
and its covariance are obtained by selecting the corresponding
components and covariance submatrices, since a block of a Gaussian vector is Gaussian.

For a block $b$ of calibration parameters, with means $\bar\vartheta^{b}_\Pi$ and $\bar\vartheta^{b}_p$ and covariances $\mathcal C^{b}_\Pi$ and $\mathcal C^{b}_p$, the natural statistic is then the shift in units of its covariance, the update difference in mean of Ref.~\cite{Raveri:2018wln},
\begin{align} \label{eq:qudm-full}
 Q_{\rm UDM}=(\bar\vartheta^{b}_p-\bar\vartheta^{b}_\Pi)^T\big(\mathcal C^{b}_\Pi-\mathcal C^{b}_p\big)^{-1}(\bar\vartheta^{b}_p-\bar\vartheta^{b}_\Pi),
\end{align}
which is $\chi^2$ distributed with as many degrees of freedom as
parameters in the block if the data agree with the prior.
In practice, this form is numerically unstable:
along prior-dominated directions, the difference
$\mathcal C^{b}_\Pi-\mathcal C^{b}_p$ is small and can be dominated by
sampling noise in the estimate of $\mathcal C^{b}_p$.
We therefore separate the directions by how much the data improve them, with the modes
\begin{align} \label{eq:kl-modes}
 \mathcal C^{b}_\Pi\,\phi_i=\lambda_i\,\mathcal C^{b}_p\,\phi_i,\qquad\phi_i^T\,\mathcal C^{b}_p\,\phi_j=\delta_{ij}.
\end{align}
These modes are uncorrelated in both the prior and the posterior and $\lambda_i$ is the ratio of the prior to the posterior variance of mode $i$, see Sec.~IV C of Ref.~\cite{Raveri:2018wln}.
By Eq.~(\ref{eq:shift-covariance}), the shifts $\phi_i^T(\bar\vartheta^{b}_p-\bar\vartheta^{b}_\Pi)$ of different modes are uncorrelated, with variance $\lambda_i-1$.
Equation~(\ref{eq:qudm-full}) is then a sum over the modes, of which we keep those that the data improve by more than a threshold $\lambda_c$:
\begin{align} \label{eq:qudm}
 Q_{\rm UDM}&=\sum_{\lambda_i>\lambda_c}\frac{\big[\phi_i^T(\bar\vartheta^{b}_p-\bar\vartheta^{b}_\Pi)\big]^2}{\lambda_i-1}.
\end{align}
Each retained mode contributes its squared shift in units of its variance, hence $Q_{\rm UDM}$ is $\chi^2$ distributed with as many degrees of freedom as retained modes.
We set $\lambda_c$ to the larger between 1.05 and the 95th percentile of the largest noise eigenvalue in 200 Gaussian simulations of an uninformative update, using the posterior sample size and weights for each parameter block.

We apply the test once including all the calibration parameters and then to separate blocks: the shear calibrations, the source-redshift coefficients, both source blocks with their joint prior, the lens-redshift coefficients, the magnification coefficients and both lens blocks.
We take $\bar\vartheta^{b}_\Pi$ and $\mathcal C^{b}_\Pi$ as the exact moments of the priors, which are truncated at three standard deviations, and $\bar\vartheta^{b}_p$ and $\mathcal C^{b}_p$ from the posterior samples.
We leave out the NLA index $\eta_1$, whose Gaussian prior is truncated at 1.7 standard deviations and the point-mass amplitudes, whose prior is effectively uninformative.

In Tables~\ref{tab:prior-compatibility-standard} and~\ref{tab:prior-compatibility} we list the results of these tests.
On linear scales the data agree with the calibration priors: no block moves beyond 2.4 standard deviations, with or without the supernovae.
Cosmic shear never moves its calibration parameters beyond 2.7 standard deviations with the standard scale cuts, or beyond 0.5~$\sigma$ on linear scales.
With the standard scale cuts the data move the calibration parameters of the lens sample: with 3$\times$2pt the magnification coefficients are at 2.8 to 3.5 standard deviations, mostly because of the coefficient of lens bin 6.
There 3$\times$2pt moves this coefficient by 1.8 to 2.0 prior standard deviations.
The default configuration and the full model agree within 0.6 standard deviations in this case.

The nine problematic tests are all of 3$\times$2pt with the standard scale cuts.
With the fiducial selection the test including all the parameters is flagged for the default configuration with TATT alignments, at 3.4 standard deviations, and for the full model, at 3.6~$\sigma$, where the magnification coefficients are flagged as well, at 3.5~$\sigma$.
With all lens bins the test including all the parameters is at 5.1~$\sigma$ for the default configuration and 4.1~$\sigma$ for the full model, the largest values, and the two lens blocks together are at 4.4 and 3.9~$\sigma$; the lens-redshift coefficients of the default configuration are at 3.6~$\sigma$ and the magnification coefficients of the full model at 3.3~$\sigma$.
The rise with respect to the fiducial selection comes from the redshift coefficients of lens bin 2: this test singles out the bin that the standard analysis removes.
The first redshift coefficient of lens bin 2 moves by 2.7 prior standard deviations.

\subsection{Best-Measured parameters}\label{sec:measured-params}

In the previous sections, we show the posteriors in $\Omega_{\rm m}$ and $\sigma_8$, but the data do not measure these two parameters separately.
In this section, we identify the best-constrained parameter combinations that the data measure, following Ref.~\cite{Dacunha:2021uig}, and use them to compare the DES probes with each other.

We work with the logarithms of $\vartheta^{\rm c}=(\Omega_{\rm m},\sigma_8,\Omega_{\rm b},h,n_{\rm s})$ so that a linear combination with coefficients $\phi_j$ is a power law of the parameters,
\begin{align} \label{eq:power-law}
 p=\exp\Big(\sum_j\phi_j\ln\vartheta^{\rm c}_j\Big)=\prod_j\big(\vartheta^{\rm c}_j\big)^{\phi_j}.
\end{align}
We call $\mathcal C_\Pi^{\ln}$ and $\mathcal C_p^{\ln}$ the prior and posterior covariances of $\ln\vartheta^{\rm c}$.
For clustering dark energy, we add $|w_{\rm DE}|$ and $c_{\rm s}^2$ to the parameters we consider.
The data measure a combination well if they shrink its variance with respect to the prior.
We quantify this with the ratio of the prior to the posterior variance of $\ln p = \phi^T \ln \vartheta^{\rm c}$,
\begin{align} \label{eq:variance-ratio}
 \lambda(\phi)\equiv\frac{\phi^T\mathcal C_\Pi^{\ln}\,\phi}{\phi^T\mathcal C_p^{\ln}\,\phi}.
\end{align}
The best-constrained combination is the one that maximizes this ratio.
Setting to zero the derivative of Eq.~(\ref{eq:variance-ratio}) with respect to $\phi$ gives
\begin{align} \label{eq:cpca}
 \mathcal C_\Pi^{\ln}\,\phi_i=\lambda_i\,\mathcal C_p^{\ln}\,\phi_i,
\end{align}
so that the stationary combinations are the modes of Eq.~(\ref{eq:kl-modes}) for $\ln\vartheta^{\rm c}$, with power laws $p_i$, and $\lambda_i=\lambda(\phi_i)$.
The first mode has the largest ratio, the second has the largest ratio among the combinations uncorrelated with the first and so on.
The modes are uncorrelated in both the prior and the posterior: each of them is constrained independently of the others.

The eigenvalues are indicators of how much each mode is improved by the data.
For Gaussian distributions, the information added by the data is quantified by $\lambda_i-1$, the ratio of the information from the data to that from the prior.
We quote the gain $\sqrt{\lambda_i-1}$, which is the prior width divided by the width from the data alone.
A mode with $\lambda_i\gg1$ is measured by the data, whereas one with $\lambda_i\simeq1$ is prior dominated.
Each mode counts as $1-1/\lambda_i$ parameters in Eq.~(\ref{eq:neff-sampled}), where the trace term for these parameters contributes $1/\lambda_i$ per mode.
We report the data-dominated modes, with $\lambda_i>2$, which count more than half a parameter each.
Each power law is defined up to an overall power and we normalize each mode so that the exponent of the parameter contributing most to its posterior variance is one.

The modes of Eq.~(\ref{eq:cpca}) involve all five parameters, most of them with small exponents/ small sensitivities.
In the main text, we use shorter power laws, $\tilde p_i$, and we round the exponents to one decimal and drop those that round to zero.
These are nearby directions and not the modes themselves, so for each of them we quote the gain that it actually keeps, from its own variance ratio $\tilde\lambda_i$ of Eq.~(\ref{eq:variance-ratio}).

In Table~\ref{tab:best-constrained-approx}, we show the results for the full model, in \LCDM\ on linear scales and with the standard scale cuts and with clustering dark energy on linear scales.
In \LCDM\, cosmic shear and 3$\times$2pt measure best a combination $\sigma_8\Omega_{\rm m}^\alpha$, close to the usual $S_8$, with gains over the prior of 8 and 21 on linear scales and of 63 and 64 with the standard scale cuts.
On linear scales, 2$\times$2pt instead measures best a combination dominated by $\Omega_{\rm m}$, with a gain of 6, and with the standard scale cuts $\sigma_8\Omega_{\rm m}^{1.1}$, with a gain of 20.
The remaining combinations involve $n_{\rm s}$, $h$ and $\Omega_{\rm b}$ and have gains of at most 5.

With clustering dark energy cosmic shear and 2$\times$2pt measure best the same combinations as in \LCDM\ on linear scales, with gains of 8 and 5, and 3$\times$2pt measures $\sigma_8\Omega_{\rm m}^{0.9}$, with a gain of 12 instead of 21.
The equation of state enters only weaker combinations: 2$\times$2pt and 3$\times$2pt each measure a product of $|w_{\rm DE}|$ with powers of $\Omega_{\rm m}$ and of the other parameters, with a gain of 3, and cosmic shear measures none.
The sound speed enters none of the combinations, as expected from the results of Sec.~\ref{sec:wcs}.
\begin{table}[!ht]
\caption{\label{tab:best-constrained-approx}
\textbf{Approximate best-constrained parameter combinations.}
Best-measured parameter combinations of Table~\ref{tab:best-constrained} with exponents rounded to one decimal, their posterior mean and standard deviation and the gain $\sqrt{\tilde\lambda_i-1}$ over the prior that each keeps, from Eq.~(\ref{eq:variance-ratio}), for the full model in \LCDM\ on linear scales and with the standard scale cuts and with clustering dark energy on linear scales.}
\begin{ruledtabular}
\begin{tabular}{lcr}
Probes and $\tilde p_i$ & Posterior & $\sqrt{\tilde\lambda_i-1}$\\
\hline
\multicolumn{3}{l}{\LCDM, linear scales}\\
\multicolumn{3}{l}{\quad Cosmic shear}\\
\quad\quad $\sigma_8\Omega_{\rm m}^{0.4}$ & $0.477\pm0.051$ & 8.2\\
\quad\quad $n_{\rm s}\Omega_{\rm m}^{0.5}h^{0.6}$ & $0.430\pm0.049$ & 3.1\\
\multicolumn{3}{l}{\quad 2$\times$2pt}\\
\quad\quad $\Omega_{\rm m}\sigma_8^{0.3}h^{0.7}$ & $0.193\pm0.025$ & 5.6\\
\quad\quad $\sigma_8\Omega_{\rm m}^{-1.2}n_{\rm s}^{-2.0}$ & $3.83\pm0.72$ & 3.6\\
\quad\quad $h\Omega_{\rm m}^{0.1}\Omega_{\rm b}^{-0.6}$ & $4.26\pm0.48$ & 4.0\\
\multicolumn{3}{l}{\quad 3$\times$2pt}\\
\quad\quad $\sigma_8\Omega_{\rm m}^{0.7}$ & $0.327\pm0.015$ & 21.2\\
\quad\quad $n_{\rm s}\Omega_{\rm m}^{0.6}h^{0.7}$ & $0.360\pm0.030$ & 5.2\\
\quad\quad $h\Omega_{\rm m}^{-0.7}\Omega_{\rm b}^{-0.8}$ & $22.8\pm4.3$ & 2.8\\
\multicolumn{3}{l}{\LCDM, standard scale cuts}\\
\multicolumn{3}{l}{\quad Cosmic shear}\\
\quad\quad $\sigma_8\Omega_{\rm m}^{0.6}$ & $0.3909\pm0.0060$ & 62.5\\
\quad\quad $n_{\rm s}h^{0.6}$ & $0.735\pm0.067$ & 3.0\\
\quad\quad $\Omega_{\rm m}\sigma_8^{-0.6}$ & $0.417\pm0.087$ & 2.0\\
\multicolumn{3}{l}{\quad 2$\times$2pt}\\
\quad\quad $\sigma_8\Omega_{\rm m}^{1.1}$ & $0.198\pm0.011$ & 20.4\\
\quad\quad $n_{\rm s}\Omega_{\rm m}^{0.6}\sigma_8^{-0.5}h^{0.7}$ & $0.424\pm0.025$ & 3.4\\
\quad\quad $h\Omega_{\rm m}^{-0.6}\Omega_{\rm b}^{-0.6}$ & $9.9\pm1.7$ & 3.0\\
\multicolumn{3}{l}{\quad 3$\times$2pt}\\
\quad\quad $\sigma_8\Omega_{\rm m}^{0.7}$ & $0.3472\pm0.0053$ & 64.3\\
\quad\quad $n_{\rm s}\Omega_{\rm m}^{0.6}\sigma_8^{-0.6}h^{0.8}$ & $0.408\pm0.026$ & 3.4\\
\quad\quad $\Omega_{\rm m}\sigma_8^{-0.1}h^{-0.9}$ & $0.442\pm0.091$ & 3.0\\
\quad\quad $n_{\rm s}\Omega_{\rm b}^{0.4}h^{-0.2}$ & $0.282\pm0.027$ & 1.6\\
\multicolumn{3}{l}{Clustering dark energy, linear scales}\\
\multicolumn{3}{l}{\quad Cosmic shear}\\
\quad\quad $\sigma_8\Omega_{\rm m}^{0.4}$ & $0.457\pm0.053$ & 7.9\\
\quad\quad $n_{\rm s}\Omega_{\rm m}^{0.5}h^{0.6}$ & $0.418\pm0.051$ & 2.9\\
\multicolumn{3}{l}{\quad 2$\times$2pt}\\
\quad\quad $\Omega_{\rm m}\sigma_8^{0.3}h^{0.7}$ & $0.198\pm0.031$ & 4.8\\
\quad\quad $|w_{\rm DE}|\Omega_{\rm m}^{1.3}\sigma_8^{-0.7}h^{-0.1}n_{\rm s}^{1.6}$ & $0.208\pm0.045$ & 3.3\\
\quad\quad $\sigma_8h^{-1.4}n_{\rm s}^{-1.7}$ & $1.19\pm0.26$ & 2.6\\
\quad\quad $\Omega_{\rm b}\Omega_{\rm m}^{-0.2}h^{0.5}n_{\rm s}^{1.3}$ & $0.049\pm0.013$ & 1.0\\
\multicolumn{3}{l}{\quad 3$\times$2pt}\\
\quad\quad $\sigma_8\Omega_{\rm m}^{0.9}$ & $0.257\pm0.023$ & 11.9\\
\quad\quad $n_{\rm s}\Omega_{\rm m}^{0.6}\sigma_8^{-0.5}h^{0.8}$ & $0.399\pm0.038$ & 2.2\\
\quad\quad $|w_{\rm DE}|\Omega_{\rm m}^{1.1}\Omega_{\rm b}^{0.7}h^{-0.5}$ & $0.0306\pm0.0072$ & 3.3\\
\quad\quad $\Omega_{\rm b}\Omega_{\rm m}^{-0.4}h^{0.7}|w_{\rm DE}|^{0.6}$ & $0.057\pm0.019$ & 1.0\\
\end{tabular}
\end{ruledtabular}
\end{table}

\begin{figure*}[tp]
\includegraphics{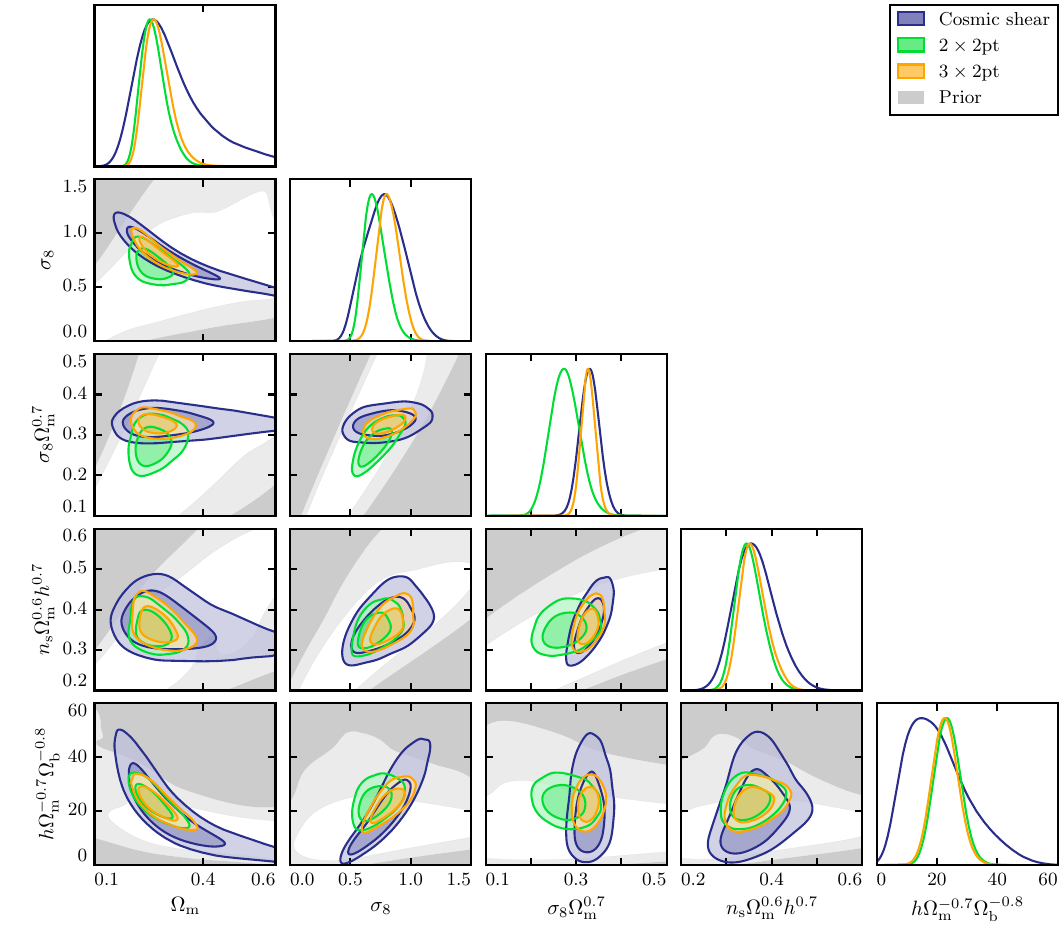}
\caption{
\textbf{Probe combinations on the best-constrained 3$\times$2pt combinations.}
Marginal distributions (diagonal) and 68\% (darker) and 95\% credible regions of
$\Omega_{\rm m}$, $\sigma_8$ and the three approximate linear-scale
3$\times$2pt power laws of Table~\ref{tab:best-constrained-approx}, from cosmic
shear, 2$\times$2pt and 3$\times$2pt for the full model on linear scales, as in
the legend.
Gray shading shows the prior projected through the same power laws. Light gray outside 68\% and darker gray outside 95\%.
}
\label{fig:best-constrained-linear}
\end{figure*}

In Fig.~\ref{fig:best-constrained-linear}, we compare the probes on the three linear-scale 3$\times$2pt combinations of Table~\ref{tab:best-constrained-approx}.
On $\sigma_8\Omega_{\rm m}^{0.7}$, cosmic shear and 2$\times$2pt differ by 1.4 standard deviations, more than the 0.5~$\sigma$ on $\Omega_{\rm m}$ and $\sigma_8$ separately.
The other two combinations are set by 2$\times$2pt alone and on the last one cosmic shear does not improve on the prior.

In Table~\ref{tab:best-constrained}, we list the modes themselves, without rounding.
Their gains are larger than those of the short power laws, since a small exponent of a parameter that the data barely constrain can dominate the variance of a combination that they measure tightly.
The best 3$\times$2pt and standard-cut cosmic-shear power laws keep most of the gain of their modes, while those of linear-scale cosmic shear and of 2$\times$2pt keep only 40 to 55\% of it.
The variance ratio of a short power law can also exceed the $\lambda_i$ of its mode, when the shorter direction leans toward a better-measured mode.

\subsection{Consistency with CMB observations}\label{sec:cmb-consistency}

In this section, we test whether the DES Y6 results agree with the CMB.
We compare every \LCDM\ and clustering dark energy posterior of Table~\ref{tab:goodness} with a collection of CMB data (SPA) consisting of the CMB temperature and polarization data of SPT-3G D1~\cite{SPT-3G:2025bzu}, Planck 2018~\cite{Planck:2019nip} and ACT DR6~\cite{AtacamaCosmologyTelescope:2025blo}.
SPA keeps the Planck high-$\ell$ spectra up to $\ell=1000$ in temperature and $\ell=600$ in polarization, as in the combination of ACT DR6 with Planck~\cite{AtacamaCosmologyTelescope:2025blo}, and we compute the lensing of the CMB spectra with the nonlinear matter power spectrum of HMCode.

The posteriors are not Gaussian, in particular on linear scales, so we quantify the disagreement with the parameter shift statistic of Ref.~\cite{Raveri:2021wfz}, as implemented in tensiometer.
The two data sets are independent, hence their joint posterior is the product of the two posteriors, $P_{\rm DES}(\vartheta_1)\,P_{\rm CMB}(\vartheta_2)$, where $\vartheta_1$ and $\vartheta_2$ are the values that each data set assigns to the parameters that the two share.
If the two data sets agree, the difference $\Delta\vartheta=\vartheta_1-\vartheta_2$ is compatible with zero.
Its distribution follows from the joint posterior by integrating over the other combination of the parameters,
\begin{align} \label{eq:difference-posterior}
 P(\Delta\vartheta)=\int\dd\vartheta\;P_{\rm DES}(\vartheta)\,P_{\rm CMB}(\vartheta-\Delta\vartheta).
\end{align}
In practice, we do not compute this integral: we obtain samples of $P(\Delta\vartheta)$ by pairing the samples of the DES chain with those of the CMB chain, taking their difference and the product of their weights.

The probability of a parameter shift is then the posterior mass contained in the regions where the difference distribution is more probable than at the no-shift point,
\begin{align} \label{eq:shift-probability}
 P_{\rm shift}=\int_{P(\Delta\vartheta)>P(0)}\dd\Delta\vartheta\;P(\Delta\vartheta),
\end{align}
that is the mass inside the contour of constant probability that passes through $\Delta\vartheta=0$.
If zero lies near the peak of the distribution, $P_{\rm shift}$ is small and the data sets agree, while if it lies in the tails, $P_{\rm shift}$ approaches one.
We quote it as the equivalent number of Gaussian standard deviations, Eq.~(\ref{eq:nsigma}) with $p=1-P_{\rm shift}$.
For a Gaussian $P(\Delta\vartheta)$, we obtain $P_{\rm shift}$ from the cumulative $\chi^2$ distribution of the squared Mahalanobis distance with as many degrees of freedom as compared parameters and then convert it to the equivalent one-dimensional Gaussian significance; Eq.~(\ref{eq:shift-probability}) also applies to non-Gaussian distributions.

Evaluating Eq.~(\ref{eq:shift-probability}) requires the value of the density $P(\Delta\vartheta)$ at each sample and at zero, which the samples alone do not give.
We obtain it from a normalizing flow, an invertible map from a Gaussian to the difference distribution that we train on the samples and whose density is known analytically.
The shift probability is then the fraction of the samples whose density is higher than that at zero.
We repeat the calculation five times, with different pairings of the samples and different trainings of the flow, and quote the mean and scatter of the results.

\begin{figure}[!ht]
\centering
\includegraphics{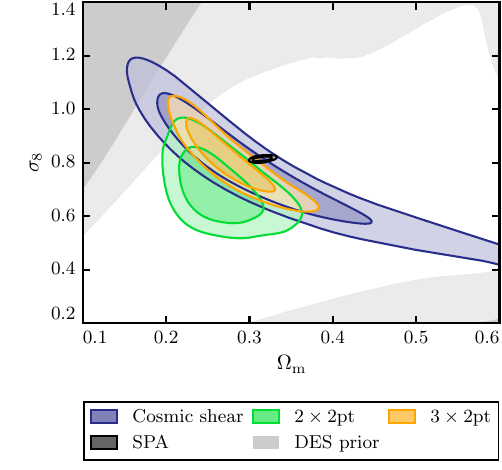}
\caption{
\textbf{Full-model posteriors from each probe combination on linear scales and the CMB.}
Marginalized 68\% (darker) and 95\% credible regions of $\Omega_{\rm m}$ and $\sigma_8$ from DES Y6 cosmic shear, 2$\times$2pt and 3$\times$2pt for the full model on linear scales and from SPA, the SPT-3G D1 temperature and polarization~\cite{SPT-3G:2025bzu}, ACT DR6~\cite{AtacamaCosmologyTelescope:2025blo} and Planck 2018~\cite{Planck:2019nip} CMB data, in \LCDM\ with $\sum m_\nu=0.06$\,eV, as in the legend.
Linear scales use the linear matter power spectrum, NLA alignments and the linear scale cuts of Table~\ref{tab:options}.
Gray shading shows the DES prior: light gray outside 68\% and darker gray outside 95\%.
}
\label{fig:posterior-linear-full-model-probes}
\end{figure}

\begin{figure*}[tp]
\includegraphics{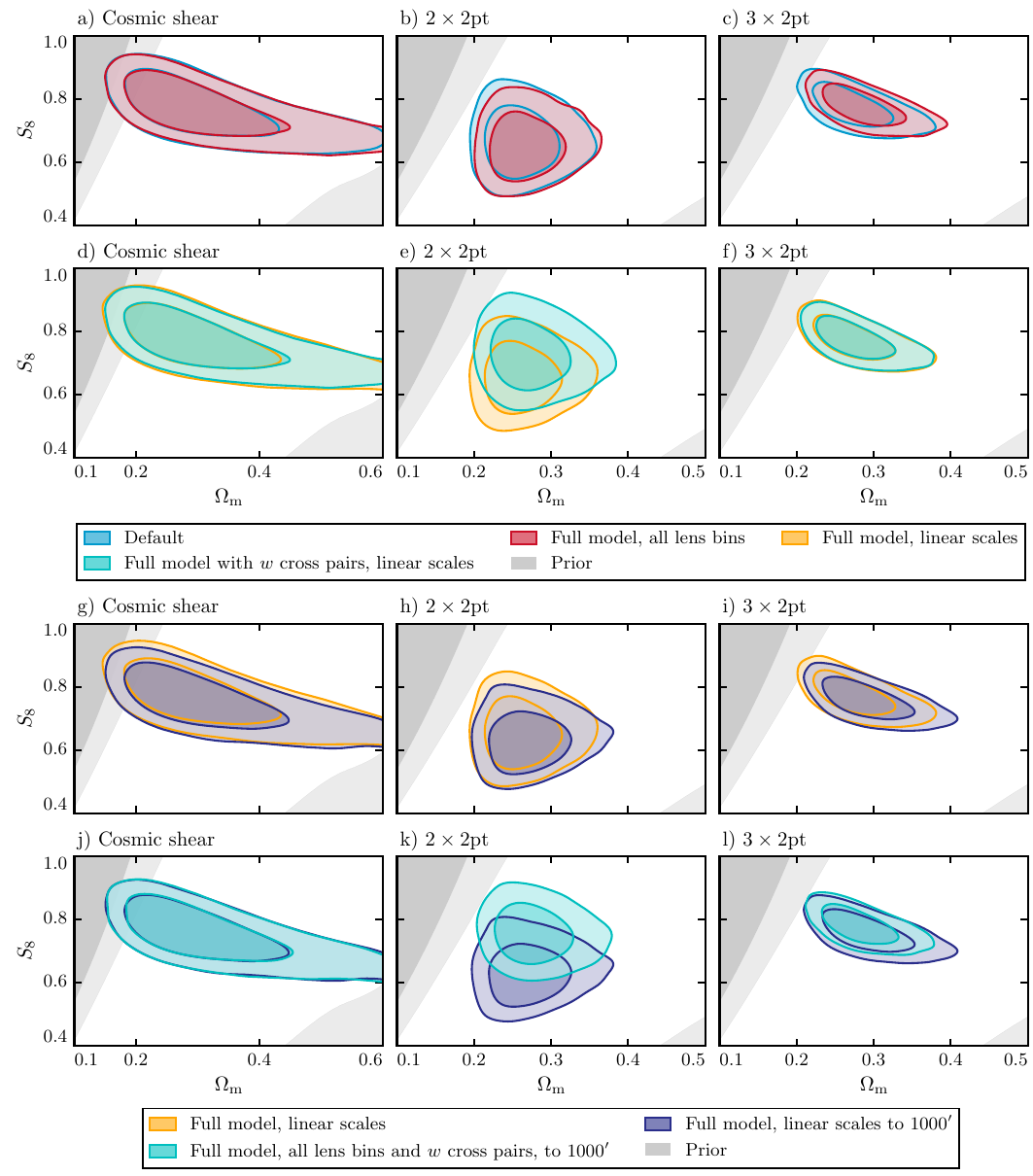}
\caption{
\textbf{Additional data on linear scales: all lens bins, the $w$ cross pairs and scales up to 1000$'$.}
a)--c) The default configuration with the fiducial selection without lens bin 2 and the full model with all lens bins.
d)--f) The full model without and with the $w$ cross pairs.
g)--i) The full model with the upper angular limit of the published cuts, 250$'$, and raised to 1000$'$.
j)--l) The full model up to 1000$'$ with the fiducial selection and with all lens bins and the $w$ cross pairs.
Colors are as in the legend below each pair of rows.
Gray shading marks the DES prior with light gray outside 68\% and darker gray outside 95\%.}
\label{fig:posterior-linear-additional-data}
\end{figure*}

\begin{figure*}[tp]
\vbox to 0.99\textheight{\vfil
\includegraphics{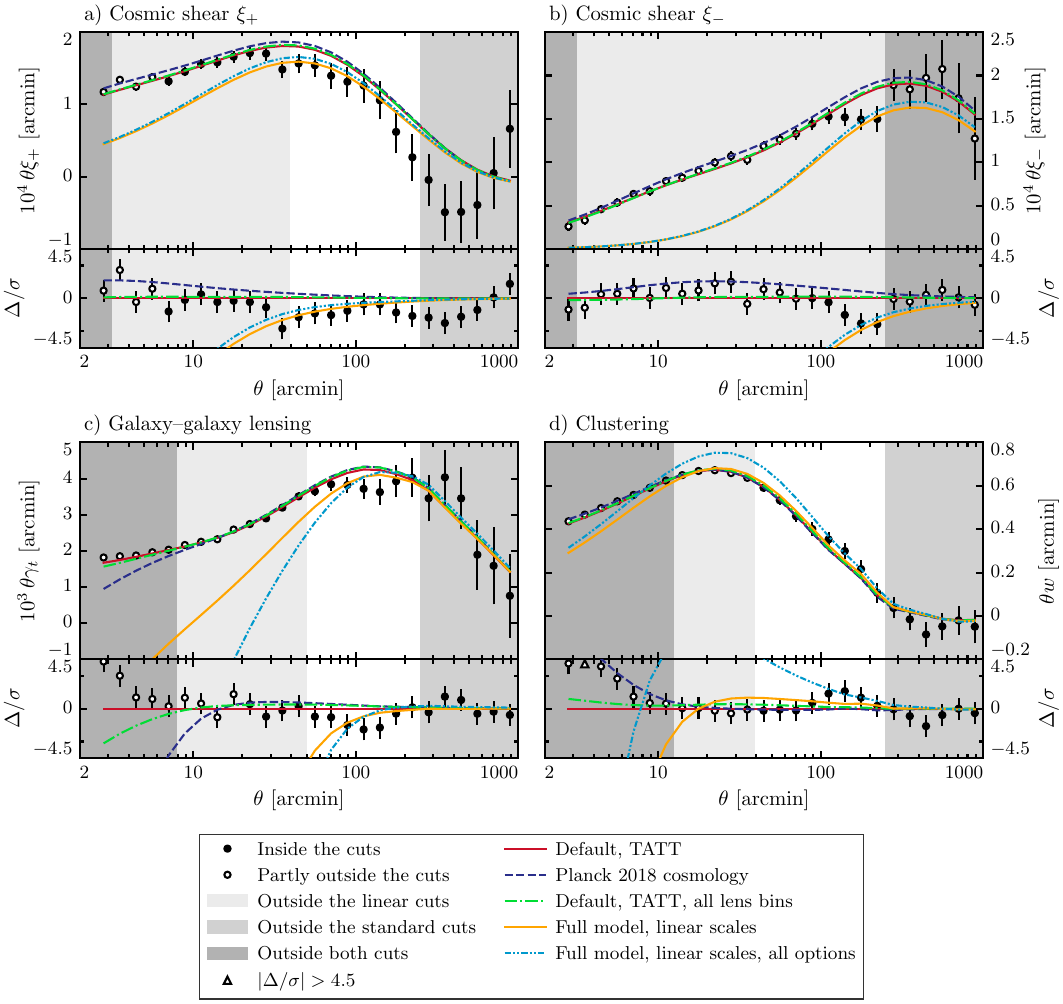}
\caption{
\textbf{Redshift-combined correlation functions.}
DES Y6 3$\times$2pt correlation functions combined over the redshift bins of the fiducial selection without lens bin 2, as in Fig.~\ref{fig:combined-bestfit}, a) $\theta\xi_+$, b) $\theta\xi_-$, c) $\theta\gamma_t$ and d) $\theta w$, at all angles with errors from the combined covariance, and the maximum-posterior predictions of five 3$\times$2pt fits, as in the legend.
With the standard scale cuts: the default configuration with TATT alignments, with the fiducial selection and with all lens bins, and with the cosmology fixed to the Planck 2018 best fit~\cite{Planck:2018vyg} and the DES nuisance parameters refitted.
On linear scales: the full model with the fiducial selection up to 250$'$ and with all options, all lens bins, the $w$ cross pairs and scales up to 1000$'$.
Each prediction is combined on these bins with its best-fit point-mass amplitudes of Eq.~(\ref{eq:pm-bestfit}).
Gray bands mark the angular bins entirely outside the cuts of the fits: outside the linear cuts only (lightest), outside the standard cuts only (medium) and outside both (darkest); filled markers lie entirely inside either set of cuts and open markers partly outside both.
Lower panels: data and the other predictions minus the default best fit, in units of the combined error, $\Delta/\sigma$.
Triangles at the edge of the lower panels are the points beyond the plotted range, $|\Delta/\sigma|>4.5$, as in the legend.
}
\label{fig:full-bestfits-combined}
\vfil}
\end{figure*}

\begin{figure*}[tp]
\vbox to 0.99\textheight{\vfil
\includegraphics{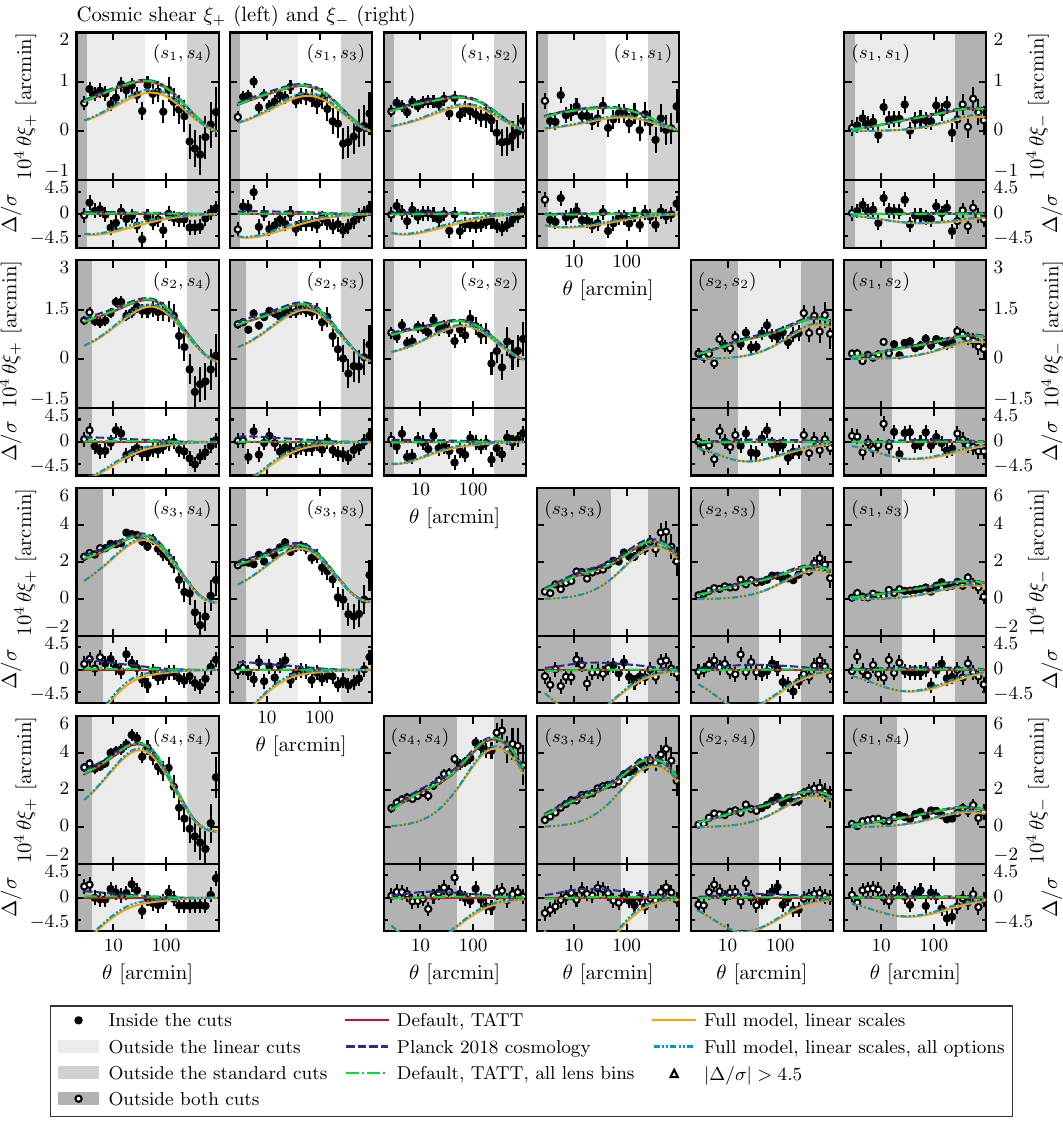}
\caption{
\textbf{Cosmic shear of every source-bin pair with the standard-cut and linear-scale best fits.}
DES Y6 cosmic-shear correlation functions $\theta\xi_+$ (left triangle, axis labels on the left) and $\theta\xi_-$ (right triangle, axis labels on the right) of every pair of source bins $(s_i,s_j)$ at all angles, with errors from the diagonal of the covariance, and the predictions of the five fits of Fig.~\ref{fig:full-bestfits-combined}.
Gray bands mark the angles outside the cuts of the fits drawn in each panel: outside the linear cuts only (lightest), outside the standard cuts only (medium) and outside both (darkest), where the data are open markers; filled markers lie inside either set of cuts.
Lower panels: data and the other predictions minus the default best fit, in units of the error of each entry, $\Delta/\sigma$.
Triangles at the edge of the strips are the points beyond the plotted range, $|\Delta/\sigma|>4.5$, as in the legend.
}
\label{fig:full-bestfits-shear}
\vfil}
\end{figure*}

\begin{figure*}[tp]
\vbox to 0.99\textheight{\vfil
\includegraphics{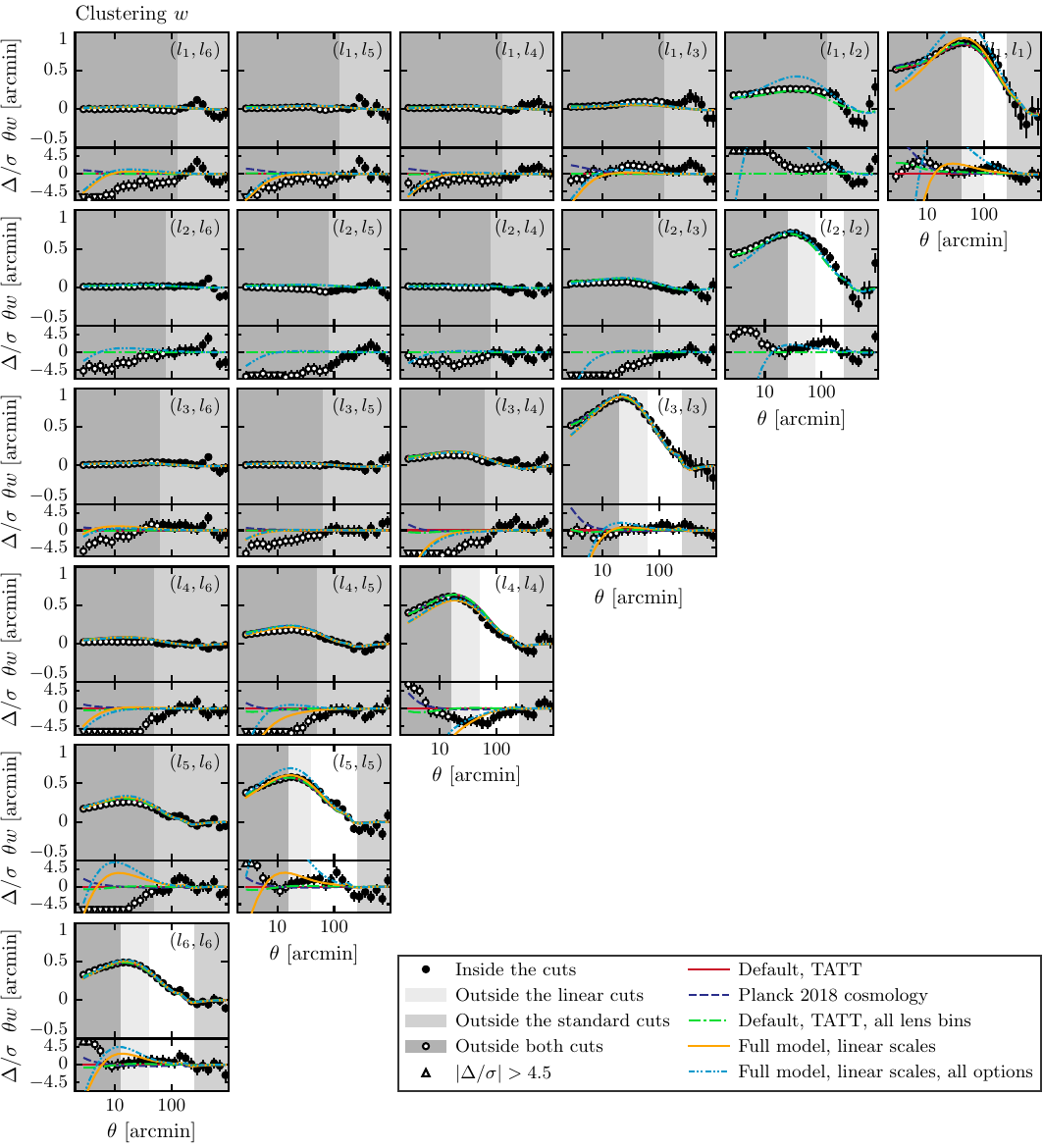}
\caption{
\textbf{Clustering of every lens-bin pair with the standard-cut and linear-scale best fits.}
DES Y6 clustering $\theta w$ of every pair of lens bins $(l_i,l_j)$ at all angles, lens bin 2 and the cross pairs included, with errors from the diagonal of the covariance, and the predictions of the five fits of Fig.~\ref{fig:full-bestfits-combined}; panels with lens bin 2 show the two fits that include it.
Gray bands and markers as in Fig.~\ref{fig:full-bestfits-shear}; the cuts of lens bin 2 are those of the fits that include it and the linear cuts of the cross pairs those of the fit with all options, the only one that uses them.
Lower panels: data and the other predictions minus the first prediction of the panel, the default best fit or, with lens bin 2, the default best fit with all lens bins, in units of the error of each entry, $\Delta/\sigma$.
Triangles at the edge of the strips are the points beyond the plotted range, $|\Delta/\sigma|>4.5$, as in the legend.}
\label{fig:full-bestfits-clustering}
\vfil}
\end{figure*}

\begin{figure*}[tp]
\vbox to 0.99\textheight{\vfil
\includegraphics{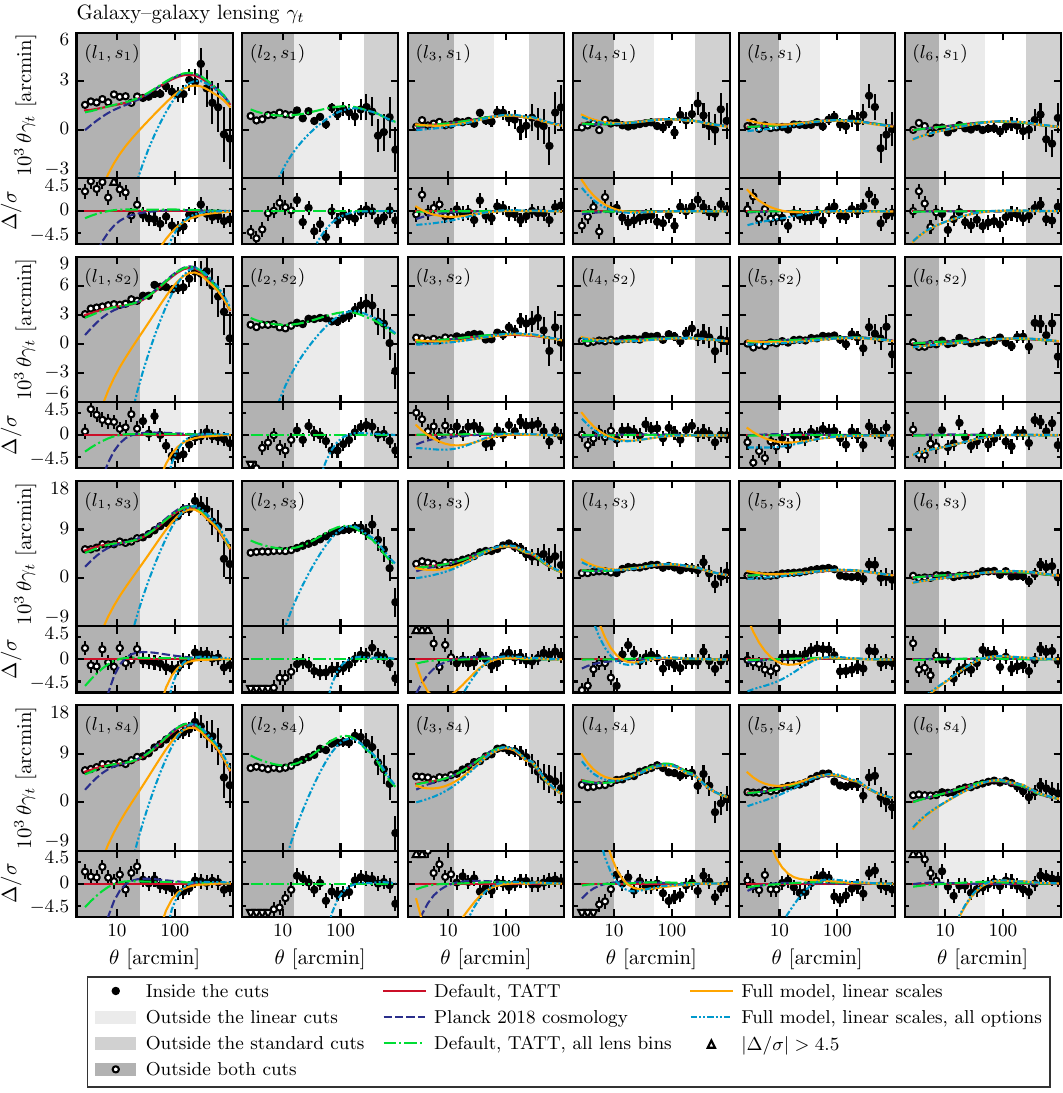}
\caption{
\textbf{Galaxy--galaxy lensing of every lens-source pair with the standard-cut and linear-scale best fits.}
DES Y6 galaxy--galaxy lensing $\theta\gamma_t$ of every lens-source pair $(l_i,s_j)$ at all angles, lens bin 2 included, lens bins in columns and source bins in rows, with errors from the diagonal of the covariance, and the predictions of the five fits of Fig.~\ref{fig:full-bestfits-combined}, each with its best-fit point-mass amplitudes of Eq.~(\ref{eq:pm-bestfit}); panels with lens bin 2 show the two fits that include it.
Gray bands and markers as in Fig.~\ref{fig:full-bestfits-shear}, with the cuts of lens bin 2 from the fits that include it.
Lower panels: data and the other predictions minus the first prediction of the panel, as in Fig.~\ref{fig:full-bestfits-clustering}, in units of the error of each entry, $\Delta/\sigma$.
Triangles at the edge of the strips are the points beyond the plotted range, $|\Delta/\sigma|>4.5$, as in the legend.
}
\label{fig:full-bestfits-lensing}
\vfil}
\end{figure*}

In Table~\ref{tab:cmb-tension}, we list the shifts in the $\Omega_{\rm m}$--$\sigma_8$ plane and in all shared cosmological parameters: $\Omega_{\rm m}$, $\sigma_8$, $\Omega_{\rm b}$, $h$ and $n_{\rm s}$ in \LCDM, adding $w_{\rm DE}$ and $\log_{10}c_{\rm s}^2$ for clustering dark energy.
Cosmic shear and 3$\times$2pt agree with SPA in every configuration, within 2.0 and 2.3 standard deviations, while 2$\times$2pt has the largest shifts.
The model-independent options do not change this: in \LCDM\ the default configuration, the official CosmoSIS pipeline and the full model agree within 0.2 standard deviations.
In Fig.~\ref{fig:posterior-linear-full-model-probes}, we show this comparison for the full model in \LCDM\ on linear scales up to 250$'$, with the fiducial selection.
SPA lies on the 68\% contour of cosmic shear but near the 99\% contours of 2$\times$2pt and 3$\times$2pt, offset along their best-constrained combination $\sigma_8\Omega_{\rm m}^{0.7}$ of Table~\ref{tab:best-constrained-approx}.
With clustering dark energy we find shifts of at most 1.6 standard deviations in the $\Omega_{\rm m}$--$\sigma_8$ plane and 2.1~$\sigma$ over all seven shared parameters, with the largest seven-parameter shifts for the 3$\times$2pt fits that include the supernovae.
The free equation of state widens the SPA constraint on $\Omega_{\rm m}$ from $0.316\pm0.007$ to $0.28\pm0.07$, along the geometric degeneracy of the CMB.

The six reported significant shifts are all of 2$\times$2pt with the standard scale cuts.
In the $\Omega_{\rm m}$--$\sigma_8$ plane, the default configuration and the official CosmoSIS pipeline with TATT alignments are at 3.3 standard deviations, while with NLA alignments the default configuration and the full model are just below the threshold, at 3.2~$\sigma$.
With all lens bins the shifts rise to 4.0 to 4.2~$\sigma$ in the plane and to 3.5 to 3.9~$\sigma$ over the five parameters, against 2.6 to 2.7~$\sigma$ without lens bin 2.
We note that, at linear scales, the shifts of 2$\times$2pt with the fiducial selection are at the level of 2.0 standard deviations, but that this decreases when we include $w$ cross pairs, as already noted in Sec.~\ref{sec:linear-chains}.

\section{Conclusions}\label{sec:conclusions}

In this paper we have developed a Cobaya likelihood for the DES Y6 3$\times$2pt analysis that asks the theory code only for the distances and the spectra of the fields each observable responds to.
It removes the \LCDM\ and General Relativity assumptions of the standard model one at a time, as opt-in options whose defaults reproduce the published analysis: Weyl lensing, unequal-time density and velocity spectra, alignments from the Newtonian potential, curved projections and sampled point-mass templates.
We have validated it against the official CosmoSIS pipeline, at prior draws and with full posteriors.
The code is publicly available at \url{https://github.com/mraveri/des-y6-likelihood}.
We have then restricted the analysis to linear scales, where we studied the addition of data that the standard analysis leaves out: lens bin 2, the $w$ cross pairs and scales up to 1000$'$.
As a worked example beyond \LCDM\ we have studied a dark-energy fluid with constant equation of state and sound speed.
We have tested every fit for its goodness of fit, as a whole and by parts, its compatibility with the calibration priors, the parameter combinations that it measures and its agreement with the CMB.

Several of our findings support the use of the likelihood.
The default reproduces the official pipeline throughout the prior and the posteriors agree to sampling precision.
In \LCDM\ the model-independent options leave the posteriors unchanged, showing that the added generality comes at no cost,  and the likelihood is 1.3 times faster than CosmoSIS for a cosmology step and approximately 15 times for a nuisance step.
On linear scales up to 250$'$ every fit is acceptable, within 2.2 standard deviations, the calibration priors are consistent with the data, within 2.4~$\sigma$, and lens bin 2 and the $w$ cross pairs are fit well.
The $w$ cross pairs raise the 2$\times$2pt $S_8$ by 0.9 standard deviations, bringing it into agreement with the cosmic shear and 3$\times$2pt values, and lower its shift from the CMB from 2.5 to 1.6 standard deviations.
Cosmic shear and 3$\times$2pt agree with the CMB in every configuration, within 2.0 and 2.3 standard deviations.
Modeling choices matter for beyond \LCDM\ analyses.
Considering clustering dark energy the full model lowers $S_8$ by up to 0.5 standard deviations and finds $S_8$ lower by 0.7 standard deviations at small sound speed, revealing a correlation that the default model misses.

We also find that scales above 250$'$ are poorly fit: 3$\times$2pt with all the data shows a tension at 3.6 standard deviations, its cosmic shear above 250$'$ is in tension at 3.6 to 4.1~$\sigma$ given the rest of the data and clustering dark energy does not help.
With the standard scale cuts lens bin 2 worsens the fit, pulls the lens redshift calibration away from its prior, at up to 3.6 standard deviations, and raises the 2$\times$2pt shift from the CMB to 4.0 to 4.2~$\sigma$.
With the standard scale cuts and the fiducial selection the data move the calibration parameters, mostly the magnification coefficient of lens bin 6, by up to 3.6 standard deviations and 2$\times$2pt is shifted from the CMB by 3.3~$\sigma$.
On linear scales lens bin 5 stands out at about 3 standard deviations given the rest of the data.

The likelihood still relies on a few assumptions that we plan to later relax.
The covariance and the scale cuts are computed around a \LCDM\ fiducial.
The one-loop terms of TATT are not generalized, while NLA is now model independent.
Galaxy bias is defined with respect to the total matter in the synchronous-comoving gauge~\cite{Baldauf:2011bh,Dai:2015jaa,Wagner:2014aka,Li:2014sga,Desjacques:2016bnm}, and becomes scale dependent when growth is~\cite{Castorina:2013wga,Villaescusa-Navarro:2013pva,Chiang:2017vuk}.
We keep the velocity at linear order and neglect the Doppler, potential and light-cone terms~\cite{Yoo:2009au,Yoo:2010ni,Challinor:2011bk,Bonvin:2011bg,Jeong:2011as}.
The nonlinear modeling of all the relevant fields is left for the theory code to provide.

From these results, we draw three recommendations for the use of the likelihood.
In \LCDM\ the default configuration with the standard scale cuts and the fiducial selection can be used in place of the official pipeline: it is faster and it reproduces its predictions, posteriors, goodness of fit and shifts from the CMB.
Beyond \LCDM\ we recommend the full model on linear scales up to 250$'$ with the fiducial selection: every fit is acceptable, within 2.0 standard deviations, the calibration priors are consistent with the data and in \LCDM\ it returns the posterior of the default configuration.
On linear scales up to 250$'$ lens bin 2 and the $w$ cross pairs can be added: they are fit within 1.4 standard deviations and leave the calibration priors within 2.4~$\sigma$.
They do not tighten the 3$\times$2pt constraints, but the $w$ cross pairs bring 2$\times$2pt in line with cosmic shear, 3$\times$2pt and the CMB.
The scales above 250$'$ should not be used, unless the model is specifically designed for them, since they are poorly fit, with tensions reaching 4.2 standard deviations.

The approach is not tied to DES Y6 or to one theory code.
Any theory code that provides the distances and the spectra of the Weyl and Newtonian potentials and of the matter density and velocity can be used without changes to the likelihood, such as MGCAMB, EFTCAMB or hi\_class.
The same options exist for the DES Y1 and Y3 likelihoods and the Y6 likelihood also runs on the Y3 and Y1 data.
Other photometric 3$\times$2pt analyses, current and Stage-IV need only their data vector, covariance, redshift distributions and nuisance models to be used with our likelihood.

\section*{Contribution Statement}

All authors contributed to this paper and/or carried out infrastructure work that made this analysis possible.

Marco Raveri led the project.
M.R. developed the Cobaya likelihood with their model-independent options, validated them against the official DES pipeline, ran and analyzed all the chains, developed the posterior-analysis tools, produced the figures and tables and wrote the manuscript.

R.B. checked the modeling assumptions, reviewed the whole manuscript and discussed the interpretation of the results.

G.C. checked the modeling assumptions, reviewed the whole manuscript, discussed the interpretation of the results and proposed the clustering dark energy example.

N.S. contributed to the development of the project idea, through earlier work on implementing Weyl lensing and the Newtonian potential in intrinsic alignments, and to the review of the manuscript.

K.K. contributed to the development of the project concept, including the direct implementation of Weyl lensing and the Newtonian potential, and participated in the review of the manuscript.

S.L. checked the modeling assumptions and reviewed the whole manuscript.

J.R. checked the modeling assumptions and reviewed the whole manuscript.

P.R. checked the modeling assumptions and reviewed the whole manuscript.

J.B. contributed to the FAST-PT implementation of TATT.

O.A., A.F., J.J., M.-X.L., J.M., J.P., P.R. and D.S.C. contributed to the development of the project concept as members of the DES Y6 extensions analysis team.

The remaining authors have made contributions to this paper that include, but are not limited to, the construction of DECam and other aspects of collecting the data; data processing and calibration; developing broadly used methods, codes and simulations; running the pipelines and validation tests; and promoting the science analysis.

\begin{acknowledgments}

M.R., R.B. and G.C. acknowledge financial support from the INFN InDark initiative.

N.S. is supported by a UK Science and Technology Facilities Council (STFC) studentship (ST/X508688/1) and funding from the University of Portsmouth and University College London.

K.K. is supported by UK STFC grant number ST/B001175/1.

J.B. is supported in part by the National Science Foundation (AST-2442796) and the Department of Energy (DE-SC0024787).

Computing resources were provided by the National Energy Research Scientific Computing Center (NERSC), a U.S. Department of Energy Office of Science User Facility, and by the Leonardo supercomputer at CINECA, through the INFN--CINECA agreement.

M.R. acknowledges support from Anthropic through the Claude Team plan for scientists, which provided Claude access to his research group.
We used the coding agents OpenAI Codex and Anthropic Claude Code throughout the project: to develop and test the software, to run the analyses and to draft the manuscript.
The authors directed, checked, and revised all outputs used here. All scientific judgments, derivations, calculations, interpretation, and responsibility for the manuscript remain solely with the authors.

\end{acknowledgments}

\renewcommand{\floatpagefraction}{2}
\renewcommand{\dblfloatpagefraction}{2}
\makeatletter
\global\@fpmin=2\textheight
\@booleanfalse\force@deferlist@sw
\let\@fltstk\relax
\makeatother
\extrafloats{30}
\begin{table*}[p]
\caption{\label{tab:options} Likelihood options of the model-independent configuration.
The default of each, listed first, reproduces the published DES Y6 analysis.}
\begin{ruledtabular}
\begin{tabular}{p{0.17\textwidth}p{0.2\textwidth}p{0.55\textwidth}}
Option & Values (default first) & Choices\\
\hline
\multicolumn{3}{l}{\textit{Replacements of Sec.~\ref{sec:model}}}\\
\opt{lensing\_source} & \opt{matter}, \opt{weyl} & Shear, $\gamma_t$
and magnification from the matter power spectrum through the Poisson equation,
or from the theory code's Weyl-potential spectra
(Sec.~\ref{sec:model-weyl}).\\
\opt{clustering\_spectra} & \opt{separable}, \opt{full} & Separable
linear growth from the power spectrum today, with RSD only in clustering below
$\ell=200$; or unequal-time spectra built from the theory code's density, density--velocity and
velocity spectra, with RSD in every lens-count term at all $\ell$
(Sec.~\ref{sec:model-rsd}).\\
\opt{rsd} & \opt{true}, \opt{false} & Redshift-space distortions of the
lens counts on or off (Sec.~\ref{sec:model-rsd}).\\
\opt{linear\_velocities} & \opt{false}, \opt{true} & With full spectra
and RSD, density--velocity and velocity spectra that follow
\opt{nonlinear\_model}, or linear ones (Sec.~\ref{sec:model-rsd}).\\
\opt{alignment\_source} & \opt{matter}, \opt{newtonian} & Alignment
amplitudes $\propto\Omega_{\rm m}/D$ on the matter power spectrum, or NLA sourced by
the theory code's $\Psi_N$ spectra, with TATT only in its NLA limit
(Sec.~\ref{sec:model-ia}).\\
\opt{multipole\_prefactors} & \opt{limber}, \opt{exact} &
$F_\ell=1$ as in the official pipeline, or the exact prefactor $F_\ell$
of Eq.~(\ref{eq:prefactors}) for each lensing, magnification and alignment
field.\\
\opt{point\_mass\_template} & \opt{fiducial}, \opt{sampled} &
$\Sigma_{\rm crit}^{-1}$ of the $\gamma_t$ point-mass templates from flat
\LCDM\ ($\Omega_{\rm m}=0.3$, $H_0=69$) and the nominal $n(z)$, or from the sampled
distances and calibrated $n(z)$ (Sec.~\ref{sec:model-pm}).\\
\opt{point\_mass\_logdet} & \opt{false}, \opt{true} & With sampled
templates, add the Occam factor $\ln\det F$ of Eq.~(\ref{eq:pm-marginal}) to
$-2\ln\mathcal L_{\rm m}$ (Sec.~\ref{sec:model-pm}). \\
\hline
\multicolumn{3}{l}{\textit{Modeling}}\\
\opt{nonlinear\_model} & \opt{theory}, \opt{linear} & Nonlinear spectra
from the theory code (HMCode 2020 with baryonic feedback for CAMB), or linear
theory.\\
\opt{ia\_model} & \opt{tatt}, \opt{nla} & TATT alignments, or their NLA
limit (Sec.~\ref{sec:model-baseline}).\\
\hline
\multicolumn{3}{l}{\textit{Data}}\\
\opt{scale\_cuts} & \raggedright\opt{standard}, \opt{linear}, \opt{linear\_cross}, \opt{linear\_large}, \opt{linear\_cross\_large} &
Published cuts (602 entries); cuts that keep the scales where linear
and nonlinear predictions differ by $\Delta\chi^2\leq1$ at the fiducial point
(233); or these cuts extended to the $w$ cross pairs (289); the last two with the upper limit raised from 250$'$ to 1000$'$ (443 and 559); a user-defined mapping of angular ranges is also accepted.\\
\opt{clustering\_pairs} & \opt{auto}, \opt{all} & $w$ of the lens
auto-correlations only, or also of the lens cross pairs in the data; $\chi^2$
changes only if the cuts keep them.\\
\hline
\multicolumn{3}{l}{\textit{Numerical grids}}\\
\opt{accuracy} & \opt{1}, \opt{2}, \opt{4}, \ldots &
Refinement of the wavenumber, background, multipole and radial grids;
1 reproduces the official pipeline (Sec.~\ref{sec:impl-accuracy}).\\
\end{tabular}
\end{ruledtabular}
\end{table*}
\begin{table*}[p]
\caption{\label{tab:goodness} \textbf{Goodness of fit of all best fits.}
Data $\chi^2$ at the maximum posterior, number of data points $N_{\rm data}$ used in the fit, effective number of parameters $N_{\rm eff}$ of Eq.~(\ref{eq:neff}), probability to exceed $p$ of Eq.~(\ref{eq:pte}) and equivalent number of standard deviations $n_\sigma$ of Eq.~(\ref{eq:nsigma}), for each run and probe combination.
Bold marks the tests with $p<10^{-3}$.}
\renewcommand{\arraystretch}{0.85}
\begin{ruledtabular}
\begin{tabular}{lrrrrr}
Run and probes & $\chi^2$ & $N_{\rm data}$ & $N_{\rm eff}$ & $p$ & $n_\sigma$\\
\hline
\multicolumn{6}{l}{\textit{\LCDM, standard scale cuts}}\\
\multicolumn{6}{l}{\quad Default, TATT}\\
\quad\quad Cosmic shear & 300.6 & 282 & 5.0 & 0.16 & 1.4\\
\quad\quad 2$\times$2pt & 325.8 & 320 & 19.9 & 0.15 & 1.4\\
\quad\quad 3$\times$2pt & 649.6 & 602 & 21.7 & 0.024 & 2.3\\
\multicolumn{6}{l}{\quad CosmoSIS, TATT}\\
\quad\quad Cosmic shear & 300.6 & 282 & 5.4 & 0.15 & 1.4\\
\quad\quad 2$\times$2pt & 327.9 & 320 & 20.2 & 0.13 & 1.5\\
\quad\quad 3$\times$2pt & 649.4 & 602 & 22.0 & 0.024 & 2.3\\
\multicolumn{6}{l}{\quad Default, NLA}\\
\quad\quad Cosmic shear & 307.7 & 282 & 4.5 & 0.10 & 1.6\\
\quad\quad 2$\times$2pt & 331.1 & 320 & 18.6 & 0.12 & 1.6\\
\quad\quad 3$\times$2pt & 649.4 & 602 & 20.3 & 0.027 & 2.2\\
\multicolumn{6}{l}{\quad Full model, NLA}\\
\quad\quad Cosmic shear & 307.4 & 282 & 4.6 & 0.10 & 1.6\\
\quad\quad 2$\times$2pt & 331.6 & 320 & 18.8 & 0.11 & 1.6\\
\quad\quad 3$\times$2pt & 649.9 & 602 & 20.4 & 0.026 & 2.2\\
\multicolumn{6}{l}{\quad Default, TATT, all lens bins}\\
\quad\quad Cosmic shear & 300.6 & 282 & 5.0 & 0.16 & 1.4\\
\quad\quad 2$\times$2pt & 394.2 & 378 & 22.9 & 0.075 & 1.8\\
\quad\quad 3$\times$2pt & 729.5 & 660 & 24.8 & 0.0055 & 2.8\\
\multicolumn{6}{l}{\quad Full model, NLA, all lens bins}\\
\quad\quad Cosmic shear & 307.4 & 282 & 4.6 & 0.10 & 1.6\\
\quad\quad 2$\times$2pt & 397.1 & 378 & 21.8 & 0.067 & 1.8\\
\quad\quad 3$\times$2pt & 728.4 & 660 & 23.8 & 0.0064 & 2.7\\
\hline
\multicolumn{6}{l}{\textit{\LCDM, linear scales up to 250$'$}}\\
\multicolumn{6}{l}{\quad Default}\\
\quad\quad Cosmic shear & 63.9 & 80 & 2.8 & 0.86 & 0.2\\
\quad\quad 2$\times$2pt & 168.4 & 153 & 14.9 & 0.041 & 2.0\\
\quad\quad 3$\times$2pt & 239.3 & 233 & 15.4 & 0.15 & 1.4\\
\multicolumn{6}{l}{\quad Full model}\\
\quad\quad Cosmic shear & 63.9 & 80 & 2.7 & 0.86 & 0.2\\
\quad\quad 2$\times$2pt & 167.1 & 153 & 15.0 & 0.046 & 2.0\\
\quad\quad 3$\times$2pt & 239.6 & 233 & 15.3 & 0.15 & 1.5\\
\multicolumn{6}{l}{\quad Full model, all lens bins}\\
\quad\quad Cosmic shear & 63.9 & 80 & 2.7 & 0.86 & 0.2\\
\quad\quad 2$\times$2pt & 178.3 & 172 & 17.3 & 0.094 & 1.7\\
\quad\quad 3$\times$2pt & 250.8 & 252 & 17.6 & 0.22 & 1.2\\
\multicolumn{6}{l}{\quad Full model, $w$ cross pairs}\\
\quad\quad 2$\times$2pt & 231.8 & 209 & 16.1 & 0.029 & 2.2\\
\quad\quad 3$\times$2pt & 304.0 & 289 & 16.3 & 0.094 & 1.7\\
\end{tabular}
\end{ruledtabular}
\end{table*}
\begin{table*}[tp]
\vbox to 0.97\textheight{
\addtocounter{table}{-1}
\renewcommand{\theHtable}{\thetable-continued}
\caption{\textit{(Continued.)}}
\renewcommand{\arraystretch}{0.85}
\begin{ruledtabular}
\begin{tabular}{lrrrrr}
Run and probes & $\chi^2$ & $N_{\rm data}$ & $N_{\rm eff}$ & $p$ & $n_\sigma$\\
\hline
\multicolumn{6}{l}{\textit{\LCDM, linear scales up to 250$'$ (continued)}}\\
\multicolumn{6}{l}{\quad Full model, all lens bins, $w$ cross pairs}\\
\quad\quad 2$\times$2pt & 256.0 & 246 & 18.5 & 0.094 & 1.7\\
\quad\quad 3$\times$2pt & 324.7 & 326 & 18.8 & 0.24 & 1.2\\
\hline
\multicolumn{6}{l}{\textit{\LCDM, linear scales up to 1000$'$}}\\
\multicolumn{6}{l}{\quad Full model}\\
\quad\quad Cosmic shear & 160.3 & 140 & 2.6 & 0.089 & 1.7\\
\quad\quad 2$\times$2pt & 323.6 & 303 & 15.4 & 0.071 & 1.8\\
\quad\quad 3$\times$2pt & 510.8 & 443 & 15.4 & 0.0034 & 2.9\\
\multicolumn{6}{l}{\quad Full model, all lens bins}\\
\quad\quad Cosmic shear & 160.3 & 140 & 2.6 & 0.089 & 1.7\\
\quad\quad 2$\times$2pt & 382.0 & 352 & 17.6 & 0.037 & 2.1\\
\quad\quad 3$\times$2pt & 563.9 & 492 & 17.8 & 0.0028 & 3.0\\
\multicolumn{6}{l}{\quad Full model, $w$ cross pairs}\\
\quad\quad 2$\times$2pt & 464.3 & 419 & 16.2 & 0.018 & 2.4\\
\quad\quad 3$\times$2pt & 640.3 & 559 & 16.4 & 0.0024 & 3.0\\
\multicolumn{6}{l}{\quad Full model, all lens bins, $w$ cross pairs}\\
\quad\quad 2$\times$2pt & 587.5 & 516 & 18.9 & 0.0032 & 3.0\\
\quad\quad \flagged{3$\times$2pt} & \flagged{766.7} & \flagged{656} & \flagged{19.3} & \flagged{0.00029} & \flagged{3.6}\\
\hline
\multicolumn{6}{l}{\textit{Clustering dark energy, linear scales up to 250$'$}}\\
\multicolumn{6}{l}{\quad Default}\\
\quad\quad Cosmic shear & 63.9 & 80 & 2.8 & 0.86 & 0.2\\
\quad\quad 2$\times$2pt & 168.1 & 153 & 14.6 & 0.043 & 2.0\\
\quad\quad 3$\times$2pt & 237.9 & 233 & 15.3 & 0.16 & 1.4\\
\quad\quad 3$\times$2pt + SN & 1868.7 & 2053 & 17.3 & 1.0 & 0.0\\
\multicolumn{6}{l}{\quad Full model}\\
\quad\quad Cosmic shear & 63.5 & 80 & 2.8 & 0.87 & 0.2\\
\quad\quad 2$\times$2pt & 166.3 & 153 & 14.8 & 0.052 & 1.9\\
\quad\quad 3$\times$2pt & 238.6 & 233 & 15.2 & 0.16 & 1.4\\
\quad\quad 3$\times$2pt + SN & 1869.1 & 2053 & 17.1 & 1.0 & 0.0\\
\hline
\multicolumn{6}{l}{\textit{Clustering dark energy, linear scales up to 1000$'$}}\\
\multicolumn{6}{l}{\quad Default, all lens bins, $w$ cross pairs}\\
\quad\quad Cosmic shear & 160.4 & 140 & 2.6 & 0.087 & 1.7\\
\quad\quad 2$\times$2pt & 586.9 & 516 & 18.6 & 0.0034 & 2.9\\
\quad\quad \flagged{3$\times$2pt} & \flagged{765.1} & \flagged{656} & \flagged{19.3} & \flagged{0.00034} & \flagged{3.6}\\
\multicolumn{6}{l}{\quad Full model, all lens bins, $w$ cross pairs}\\
\quad\quad Cosmic shear & 160.3 & 140 & 2.6 & 0.089 & 1.7\\
\quad\quad 2$\times$2pt & 587.2 & 516 & 18.7 & 0.0033 & 2.9\\
\quad\quad \flagged{3$\times$2pt} & \flagged{765.4} & \flagged{656} & \flagged{19.3} & \flagged{0.00033} & \flagged{3.6}\\
\end{tabular}
\end{ruledtabular}
\vfil}
\end{table*}
\begin{table*}[tp]
\vbox to 0.99\textheight{
\caption{\label{tab:conditional-goodness-standard}
\textbf{Conditional goodness of fit for \LCDM\ with the standard scale cuts.}
Tests of subsets ($A$) of the data of each 3$\times$2pt fit at its best fit: alone, with $Q_{\rm MAP}^{A}$ of Eq.~(\ref{eq:qmap-split}), and given the rest of the data, with $Q_{\rm MAP}^{A|B}$.
$N_A$ is the number of entries of the subset.
For each statistic, $Q$ is its value, $N_{\rm eff}$ the effective number of parameters of Eqs.~(\ref{eq:neff-subset}) and~(\ref{eq:neff-conditional}), with $\Sigma_t$ from the posterior samples, $p$ the probability to exceed of Eq.~(\ref{eq:pte}) and $n_\sigma$ the equivalent number of standard deviations of Eq.~(\ref{eq:nsigma}).
The first row of each run is the whole data vector, for which $Q$ is $Q_{\rm MAP}$.
A lens bin collects its $\gamma_t$ and $w$ entries and a source bin all the $\xi_\pm$ and $\gamma_t$ pairs that contain it, so that two source bins share their cross pair.
Bold marks the tests with $p<10^{-3}$.}
\begin{ruledtabular}
\begin{tabular}{lrrrrrrrrr}
 & & \multicolumn{4}{c}{$Q_{\rm MAP}^{A}$} & \multicolumn{4}{c}{$Q_{\rm MAP}^{A|B}$}\\
Subset $A$ & $N_A$ & $Q$ & $N_{\rm eff}$ & $p$ & $n_\sigma$ & $Q$ & $N_{\rm eff}$ & $p$ & $n_\sigma$\\
\hline
\multicolumn{10}{l}{Default, TATT}\\
\quad All data & 602 & 649.6 & 21.3 & 0.025 & 2.25 &  &  &  & \\
\quad Cosmic shear & 282 & 308.7 & 4.5 & 0.096 & 1.67 & 310.3 & 3.9 & 0.090 & 1.70\\
\quad 2$\times$2pt & 320 & 339.3 & 18.1 & 0.068 & 1.82 & 340.9 & 17.4 & 0.064 & 1.85\\
\quad $\gamma_t$ & 264 & 278.3 & 12.0 & 0.12 & 1.54 & 278.1 & 11.1 & 0.13 & 1.50\\
\quad $w$ & 56 & 63.9 & 6.4 & 0.083 & 1.73 & 63.7 & 6.2 & 0.088 & 1.70\\
\quad Lens bin 1 & 48 & 52.4 & 3.9 & 0.18 & 1.33 & 47.8 & 3.5 & 0.34 & 0.96\\
\quad Lens bin 3 & 63 & 54.3 & 3.8 & 0.66 & 0.44 & 54.1 & 3.5 & 0.67 & 0.42\\
\quad Lens bin 4 & 68 & 81.8 & 4.0 & 0.067 & 1.83 & 80.3 & 3.5 & 0.089 & 1.70\\
\quad Lens bin 5 & 68 & 68.4 & 3.9 & 0.33 & 0.97 & 74.3 & 3.2 & 0.19 & 1.30\\
\quad Lens bin 6 & 73 & 75.1 & 3.8 & 0.29 & 1.05 & 86.6 & 3.3 & 0.083 & 1.74\\
\quad Source bin 1 & 194 & 203.0 & 3.5 & 0.25 & 1.14 & 203.7 & 2.9 & 0.25 & 1.14\\
\quad Source bin 2 & 180 & 184.8 & 3.7 & 0.32 & 1.00 & 193.5 & 2.3 & 0.20 & 1.29\\
\quad Source bin 3 & 167 & 203.5 & 6.4 & 0.012 & 2.50 & 193.0 & 4.1 & 0.054 & 1.93\\
\quad Source bin 4 & 168 & 176.5 & 8.5 & 0.17 & 1.37 & 163.4 & 6.2 & 0.45 & 0.76\\
\multicolumn{10}{l}{Default, NLA}\\
\quad All data & 602 & 649.4 & 19.7 & 0.028 & 2.20 &  &  &  & \\
\quad Cosmic shear & 282 & 308.0 & 3.2 & 0.11 & 1.60 & 309.9 & 2.7 & 0.10 & 1.64\\
\quad 2$\times$2pt & 320 & 339.5 & 17.2 & 0.072 & 1.80 & 341.5 & 16.6 & 0.065 & 1.84\\
\quad $\gamma_t$ & 264 & 278.8 & 11.1 & 0.13 & 1.53 & 278.8 & 10.3 & 0.13 & 1.50\\
\quad $w$ & 56 & 63.7 & 6.5 & 0.086 & 1.72 & 63.4 & 6.2 & 0.093 & 1.68\\
\quad Lens bin 1 & 48 & 51.5 & 3.6 & 0.22 & 1.24 & 46.5 & 3.3 & 0.40 & 0.84\\
\quad Lens bin 3 & 63 & 54.4 & 3.6 & 0.66 & 0.44 & 54.3 & 3.4 & 0.67 & 0.43\\
\quad Lens bin 4 & 68 & 83.4 & 3.7 & 0.055 & 1.92 & 81.6 & 3.3 & 0.076 & 1.77\\
\quad Lens bin 5 & 68 & 68.4 & 3.6 & 0.34 & 0.94 & 74.1 & 3.1 & 0.20 & 1.27\\
\quad Lens bin 6 & 73 & 74.5 & 3.7 & 0.31 & 1.01 & 86.5 & 3.3 & 0.083 & 1.73\\
\quad Source bin 1 & 194 & 200.3 & 2.3 & 0.32 & 0.99 & 200.4 & 1.7 & 0.33 & 0.97\\
\quad Source bin 2 & 180 & 188.7 & 3.2 & 0.26 & 1.13 & 197.4 & 1.8 & 0.15 & 1.42\\
\quad Source bin 3 & 167 & 203.1 & 5.8 & 0.014 & 2.46 & 193.5 & 3.5 & 0.055 & 1.92\\
\quad Source bin 4 & 168 & 174.7 & 8.3 & 0.20 & 1.29 & 161.3 & 6.0 & 0.50 & 0.67\\
\end{tabular}
\end{ruledtabular}
\vfil}
\end{table*}
\begin{table*}[tp]
\vbox to 0.99\textheight{
\addtocounter{table}{-1}
\renewcommand{\theHtable}{\thetable-continued-1}
\caption{\textit{(Continued.)}}
\begin{ruledtabular}
\begin{tabular}{lrrrrrrrrr}
 & & \multicolumn{4}{c}{$Q_{\rm MAP}^{A}$} & \multicolumn{4}{c}{$Q_{\rm MAP}^{A|B}$}\\
Subset $A$ & $N_A$ & $Q$ & $N_{\rm eff}$ & $p$ & $n_\sigma$ & $Q$ & $N_{\rm eff}$ & $p$ & $n_\sigma$\\
\hline
\multicolumn{10}{l}{Full model, NLA}\\
\quad All data & 602 & 649.9 & 19.7 & 0.027 & 2.21 &  &  &  & \\
\quad Cosmic shear & 282 & 308.1 & 3.2 & 0.11 & 1.60 & 309.1 & 2.6 & 0.11 & 1.61\\
\quad 2$\times$2pt & 320 & 340.9 & 17.3 & 0.065 & 1.85 & 341.8 & 16.6 & 0.064 & 1.86\\
\quad $\gamma_t$ & 264 & 279.0 & 11.2 & 0.12 & 1.54 & 278.4 & 10.4 & 0.14 & 1.49\\
\quad $w$ & 56 & 64.5 & 6.3 & 0.076 & 1.77 & 64.4 & 6.1 & 0.082 & 1.74\\
\quad Lens bin 1 & 48 & 52.4 & 3.7 & 0.19 & 1.32 & 46.6 & 3.3 & 0.40 & 0.85\\
\quad Lens bin 3 & 63 & 54.5 & 3.6 & 0.66 & 0.44 & 54.4 & 3.4 & 0.67 & 0.43\\
\quad Lens bin 4 & 68 & 82.8 & 3.7 & 0.059 & 1.88 & 81.1 & 3.3 & 0.082 & 1.74\\
\quad Lens bin 5 & 68 & 68.5 & 3.6 & 0.34 & 0.96 & 74.4 & 3.1 & 0.20 & 1.29\\
\quad Lens bin 6 & 73 & 75.1 & 3.6 & 0.30 & 1.04 & 87.2 & 3.2 & 0.077 & 1.77\\
\quad Source bin 1 & 194 & 202.0 & 2.2 & 0.29 & 1.05 & 201.5 & 1.7 & 0.31 & 1.01\\
\quad Source bin 2 & 180 & 189.1 & 3.2 & 0.25 & 1.15 & 197.1 & 1.9 & 0.16 & 1.42\\
\quad Source bin 3 & 167 & 203.7 & 5.8 & 0.013 & 2.48 & 192.9 & 3.4 & 0.058 & 1.89\\
\quad Source bin 4 & 168 & 173.6 & 8.3 & 0.21 & 1.24 & 159.7 & 6.0 & 0.54 & 0.62\\
\multicolumn{10}{l}{Default, TATT, all lens bins}\\
\quad All data & 660 & 729.5 & 24.2 & 0.0057 & 2.76 &  &  &  & \\
\quad Cosmic shear & 282 & 308.4 & 4.4 & 0.098 & 1.65 & 323.2 & 3.9 & 0.032 & 2.14\\
\quad 2$\times$2pt & 378 & 406.3 & 21.3 & 0.036 & 2.10 & 421.1 & 20.7 & 0.011 & 2.54\\
\quad $\gamma_t$ & 312 & 332.3 & 14.4 & 0.081 & 1.74 & 348.2 & 13.6 & 0.025 & 2.24\\
\quad $w$ & 66 & 74.2 & 7.5 & 0.081 & 1.75 & 79.4 & 7.2 & 0.038 & 2.08\\
\quad Lens bin 1 & 48 & 52.4 & 3.9 & 0.18 & 1.33 & 46.2 & 3.5 & 0.40 & 0.84\\
\quad Lens bin 2 & 58 & 69.4 & 4.1 & 0.076 & 1.77 & 80.2 & 3.8 & 0.012 & 2.50\\
\quad Lens bin 3 & 63 & 53.5 & 3.7 & 0.69 & 0.40 & 52.9 & 3.5 & 0.71 & 0.37\\
\quad Lens bin 4 & 68 & 83.0 & 4.0 & 0.055 & 1.92 & 83.5 & 3.5 & 0.056 & 1.91\\
\quad Lens bin 5 & 68 & 67.6 & 3.9 & 0.36 & 0.91 & 73.6 & 3.2 & 0.21 & 1.25\\
\quad Lens bin 6 & 73 & 75.2 & 3.8 & 0.29 & 1.05 & 86.5 & 3.3 & 0.084 & 1.73\\
\quad Source bin 1 & 206 & 234.6 & 3.8 & 0.058 & 1.89 & 234.1 & 3.2 & 0.065 & 1.84\\
\quad Source bin 2 & 192 & 191.4 & 4.6 & 0.41 & 0.83 & 201.7 & 2.9 & 0.25 & 1.15\\
\quad Source bin 3 & 179 & 214.7 & 7.7 & 0.014 & 2.47 & 206.6 & 4.9 & 0.046 & 1.99\\
\quad Source bin 4 & 180 & 196.6 & 9.8 & 0.081 & 1.75 & 187.4 & 6.9 & 0.22 & 1.24\\
\multicolumn{10}{l}{Full model, NLA, all lens bins}\\
\quad All data & 660 & 728.4 & 22.6 & 0.0070 & 2.70 &  &  &  & \\
\quad Cosmic shear & 282 & 308.2 & 3.1 & 0.11 & 1.60 & 322.2 & 2.6 & 0.040 & 2.06\\
\quad 2$\times$2pt & 378 & 406.3 & 20.3 & 0.039 & 2.06 & 420.2 & 19.7 & 0.013 & 2.48\\
\quad $\gamma_t$ & 312 & 332.1 & 13.4 & 0.088 & 1.70 & 347.5 & 12.6 & 0.029 & 2.18\\
\quad $w$ & 66 & 74.4 & 7.5 & 0.079 & 1.76 & 79.1 & 7.2 & 0.040 & 2.05\\
\quad Lens bin 1 & 48 & 52.3 & 3.5 & 0.19 & 1.30 & 45.3 & 3.2 & 0.45 & 0.76\\
\quad Lens bin 2 & 58 & 69.2 & 3.7 & 0.083 & 1.73 & 78.9 & 3.5 & 0.017 & 2.39\\
\quad Lens bin 3 & 63 & 53.1 & 3.4 & 0.71 & 0.37 & 52.4 & 3.3 & 0.74 & 0.34\\
\quad Lens bin 4 & 68 & 84.1 & 3.7 & 0.049 & 1.97 & 84.6 & 3.3 & 0.049 & 1.97\\
\quad Lens bin 5 & 68 & 67.3 & 3.5 & 0.38 & 0.87 & 73.3 & 3.0 & 0.22 & 1.22\\
\quad Lens bin 6 & 73 & 75.4 & 3.5 & 0.29 & 1.05 & 87.2 & 3.2 & 0.078 & 1.76\\
\quad Source bin 1 & 206 & 233.9 & 2.5 & 0.070 & 1.81 & 231.9 & 1.9 & 0.088 & 1.70\\
\quad Source bin 2 & 192 & 195.1 & 3.9 & 0.35 & 0.94 & 205.0 & 2.2 & 0.21 & 1.25\\
\quad Source bin 3 & 179 & 215.0 & 6.8 & 0.015 & 2.43 & 206.2 & 4.0 & 0.054 & 1.93\\
\quad Source bin 4 & 180 & 193.8 & 9.4 & 0.11 & 1.61 & 183.5 & 6.7 & 0.28 & 1.07\\
\end{tabular}
\end{ruledtabular}
\vfil}
\end{table*}
\begin{table*}[tp]
\vbox to 0.99\textheight{
\caption{\label{tab:conditional-goodness}
\textbf{Conditional goodness of fit for \LCDM\ on linear scales up to 250$'$.}
Same tests and columns as Table~\ref{tab:conditional-goodness-standard}, for the 3$\times$2pt fits on linear scales up to 250$'$.
The $w$ cross pairs are also tested as a subset.
Bold marks the tests with $p<10^{-3}$.}
\renewcommand{\arraystretch}{0.85}
\begin{ruledtabular}
\begin{tabular}{lrrrrrrrrr}
 & & \multicolumn{4}{c}{$Q_{\rm MAP}^{A}$} & \multicolumn{4}{c}{$Q_{\rm MAP}^{A|B}$}\\
Subset $A$ & $N_A$ & $Q$ & $N_{\rm eff}$ & $p$ & $n_\sigma$ & $Q$ & $N_{\rm eff}$ & $p$ & $n_\sigma$\\
\hline
\multicolumn{10}{l}{Default}\\
\quad All data & 233 & 239.3 & 16.0 & 0.14 & 1.46 &  &  &  & \\
\quad Cosmic shear & 80 & 64.4 & 2.1 & 0.86 & 0.17 & 69.0 & 2.0 & 0.76 & 0.31\\
\quad 2$\times$2pt & 153 & 170.3 & 14.3 & 0.035 & 2.10 & 174.9 & 14.1 & 0.021 & 2.31\\
\quad $\gamma_t$ & 120 & 130.9 & 7.4 & 0.11 & 1.58 & 132.3 & 7.2 & 0.10 & 1.64\\
\quad $w$ & 33 & 42.5 & 6.9 & 0.022 & 2.28 & 41.7 & 6.9 & 0.026 & 2.22\\
\quad Lens bin 1 & 16 & 14.2 & 2.8 & 0.37 & 0.89 & 18.6 & 2.6 & 0.15 & 1.43\\
\quad Lens bin 3 & 30 & 21.5 & 2.8 & 0.77 & 0.29 & 19.4 & 2.8 & 0.86 & 0.18\\
\quad Lens bin 4 & 35 & 43.9 & 2.9 & 0.080 & 1.75 & 38.7 & 2.7 & 0.20 & 1.27\\
\quad Lens bin 5 & 36 & 54.3 & 3.4 & 0.0099 & 2.58 & 60.8 & 2.9 & 0.0023 & 3.04\\
\quad Lens bin 6 & 36 & 30.6 & 3.2 & 0.58 & 0.56 & 42.8 & 2.8 & 0.12 & 1.54\\
\quad Source bin 1 & 62 & 52.8 & 1.6 & 0.75 & 0.32 & 54.5 & 1.3 & 0.70 & 0.39\\
\quad Source bin 2 & 62 & 57.8 & 2.1 & 0.55 & 0.59 & 66.1 & 0.9 & 0.31 & 1.02\\
\quad Source bin 3 & 62 & 62.3 & 4.2 & 0.32 & 1.00 & 61.0 & 1.9 & 0.44 & 0.77\\
\quad Source bin 4 & 62 & 51.7 & 6.5 & 0.62 & 0.50 & 48.0 & 4.3 & 0.81 & 0.24\\
\multicolumn{10}{l}{Full model}\\
\quad All data & 233 & 239.7 & 16.1 & 0.14 & 1.49 &  &  &  & \\
\quad Cosmic shear & 80 & 64.5 & 2.1 & 0.86 & 0.17 & 69.3 & 2.0 & 0.75 & 0.32\\
\quad 2$\times$2pt & 153 & 170.4 & 14.4 & 0.034 & 2.12 & 175.2 & 14.3 & 0.020 & 2.33\\
\quad $\gamma_t$ & 120 & 130.8 & 7.5 & 0.12 & 1.58 & 132.3 & 7.3 & 0.10 & 1.64\\
\quad $w$ & 33 & 42.7 & 7.1 & 0.020 & 2.32 & 42.0 & 7.1 & 0.024 & 2.26\\
\quad Lens bin 1 & 16 & 14.2 & 2.8 & 0.37 & 0.89 & 18.7 & 2.7 & 0.15 & 1.45\\
\quad Lens bin 3 & 30 & 21.6 & 2.8 & 0.77 & 0.30 & 19.5 & 2.8 & 0.86 & 0.18\\
\quad Lens bin 4 & 35 & 43.6 & 2.9 & 0.084 & 1.73 & 38.7 & 2.7 & 0.20 & 1.27\\
\quad Lens bin 5 & 36 & 54.0 & 3.5 & 0.010 & 2.56 & 60.6 & 3.0 & 0.0024 & 3.04\\
\quad Lens bin 6 & 36 & 31.0 & 3.2 & 0.55 & 0.59 & 43.3 & 2.8 & 0.11 & 1.59\\
\quad Source bin 1 & 62 & 53.2 & 1.5 & 0.73 & 0.34 & 54.8 & 1.3 & 0.69 & 0.40\\
\quad Source bin 2 & 62 & 57.9 & 2.1 & 0.55 & 0.60 & 66.0 & 0.9 & 0.31 & 1.02\\
\quad Source bin 3 & 62 & 62.2 & 4.1 & 0.33 & 0.98 & 61.0 & 1.9 & 0.44 & 0.77\\
\quad Source bin 4 & 62 & 51.6 & 6.6 & 0.62 & 0.50 & 48.0 & 4.4 & 0.81 & 0.24\\
\end{tabular}
\end{ruledtabular}
\vfil}
\end{table*}
\begin{table*}[tp]
\vbox to 0.99\textheight{
\addtocounter{table}{-1}
\renewcommand{\theHtable}{\thetable-continued-1}
\caption{\textit{(Continued.)}}
\renewcommand{\arraystretch}{0.85}
\begin{ruledtabular}
\begin{tabular}{lrrrrrrrrr}
 & & \multicolumn{4}{c}{$Q_{\rm MAP}^{A}$} & \multicolumn{4}{c}{$Q_{\rm MAP}^{A|B}$}\\
Subset $A$ & $N_A$ & $Q$ & $N_{\rm eff}$ & $p$ & $n_\sigma$ & $Q$ & $N_{\rm eff}$ & $p$ & $n_\sigma$\\
\hline
\multicolumn{10}{l}{Full model, all lens bins}\\
\quad All data & 252 & 250.9 & 18.3 & 0.21 & 1.25 &  &  &  & \\
\quad Cosmic shear & 80 & 64.4 & 2.0 & 0.87 & 0.17 & 69.6 & 1.9 & 0.74 & 0.33\\
\quad 2$\times$2pt & 172 & 181.3 & 16.5 & 0.077 & 1.77 & 186.5 & 16.5 & 0.046 & 2.00\\
\quad $\gamma_t$ & 136 & 142.5 & 8.9 & 0.17 & 1.39 & 143.9 & 8.8 & 0.15 & 1.45\\
\quad $w$ & 36 & 42.4 & 7.8 & 0.042 & 2.03 & 41.2 & 7.8 & 0.053 & 1.93\\
\quad Lens bin 1 & 15 & 13.1 & 2.6 & 0.39 & 0.85 & 20.0 & 2.6 & 0.079 & 1.76\\
\quad Lens bin 2 & 21 & 11.4 & 2.6 & 0.89 & 0.14 & 18.0 & 2.6 & 0.48 & 0.70\\
\quad Lens bin 3 & 30 & 21.5 & 2.7 & 0.77 & 0.29 & 19.7 & 2.7 & 0.85 & 0.18\\
\quad Lens bin 4 & 35 & 43.0 & 2.9 & 0.096 & 1.67 & 37.9 & 2.7 & 0.23 & 1.20\\
\quad Lens bin 5 & 35 & 49.2 & 3.5 & 0.024 & 2.26 & 56.3 & 3.0 & 0.0050 & 2.80\\
\quad Lens bin 6 & 36 & 31.7 & 3.1 & 0.52 & 0.64 & 44.4 & 2.8 & 0.093 & 1.68\\
\quad Source bin 1 & 66 & 55.8 & 1.7 & 0.77 & 0.30 & 58.9 & 1.4 & 0.68 & 0.42\\
\quad Source bin 2 & 66 & 57.9 & 2.5 & 0.67 & 0.42 & 66.9 & 1.1 & 0.41 & 0.83\\
\quad Source bin 3 & 66 & 64.6 & 5.0 & 0.35 & 0.93 & 65.6 & 2.2 & 0.41 & 0.82\\
\quad Source bin 4 & 66 & 56.5 & 7.4 & 0.55 & 0.59 & 52.2 & 4.8 & 0.79 & 0.27\\
\multicolumn{10}{l}{Full model, $w$ cross pairs}\\
\quad All data & 289 & 304.1 & 17.2 & 0.087 & 1.71 &  &  &  & \\
\quad Cosmic shear & 80 & 64.5 & 2.1 & 0.86 & 0.17 & 70.4 & 1.9 & 0.72 & 0.36\\
\quad 2$\times$2pt & 209 & 233.7 & 15.5 & 0.025 & 2.23 & 239.6 & 15.4 & 0.014 & 2.47\\
\quad $\gamma_t$ & 120 & 131.2 & 7.4 & 0.11 & 1.60 & 141.7 & 7.2 & 0.034 & 2.12\\
\quad $w$ & 89 & 96.2 & 8.2 & 0.12 & 1.57 & 105.9 & 8.4 & 0.031 & 2.15\\
\quad $w$ cross pairs & 56 & 53.0 & 1.9 & 0.51 & 0.65 & 63.9 & 1.6 & 0.18 & 1.35\\
\quad Lens bin 1 & 32 & 30.1 & 2.8 & 0.42 & 0.81 & 41.2 & 2.7 & 0.070 & 1.81\\
\quad Lens bin 3 & 52 & 42.1 & 3.1 & 0.75 & 0.32 & 46.8 & 3.1 & 0.56 & 0.59\\
\quad Lens bin 4 & 59 & 70.9 & 3.6 & 0.079 & 1.76 & 71.8 & 3.3 & 0.072 & 1.80\\
\quad Lens bin 5 & 61 & 74.9 & 4.5 & 0.051 & 1.95 & 87.5 & 4.1 & 0.0057 & 2.76\\
\quad Lens bin 6 & 61 & 59.0 & 4.0 & 0.40 & 0.84 & 70.1 & 3.7 & 0.12 & 1.55\\
\quad Source bin 1 & 62 & 53.7 & 1.5 & 0.72 & 0.36 & 56.8 & 1.3 & 0.62 & 0.50\\
\quad Source bin 2 & 62 & 57.8 & 2.1 & 0.55 & 0.60 & 64.9 & 0.9 & 0.34 & 0.94\\
\quad Source bin 3 & 62 & 62.0 & 4.1 & 0.33 & 0.97 & 60.8 & 1.9 & 0.45 & 0.75\\
\quad Source bin 4 & 62 & 51.9 & 6.5 & 0.61 & 0.51 & 52.3 & 4.4 & 0.67 & 0.42\\
\multicolumn{10}{l}{Full model, all lens bins, $w$ cross pairs}\\
\quad All data & 326 & 324.7 & 19.7 & 0.23 & 1.21 &  &  &  & \\
\quad Cosmic shear & 80 & 64.6 & 1.9 & 0.86 & 0.17 & 68.0 & 1.9 & 0.79 & 0.27\\
\quad 2$\times$2pt & 246 & 256.7 & 18.0 & 0.093 & 1.68 & 260.1 & 18.0 & 0.071 & 1.81\\
\quad $\gamma_t$ & 136 & 143.9 & 8.8 & 0.15 & 1.45 & 145.0 & 8.6 & 0.14 & 1.49\\
\quad $w$ & 110 & 113.7 & 9.4 & 0.18 & 1.35 & 113.6 & 9.5 & 0.18 & 1.35\\
\quad $w$ cross pairs & 74 & 72.1 & 2.1 & 0.47 & 0.72 & 72.4 & 1.9 & 0.47 & 0.73\\
\quad Lens bin 1 & 30 & 20.9 & 3.0 & 0.79 & 0.26 & 30.7 & 2.9 & 0.29 & 1.07\\
\quad Lens bin 2 & 44 & 39.6 & 3.0 & 0.53 & 0.62 & 42.4 & 3.1 & 0.41 & 0.83\\
\quad Lens bin 3 & 56 & 43.4 & 3.0 & 0.82 & 0.22 & 44.8 & 3.1 & 0.78 & 0.28\\
\quad Lens bin 4 & 63 & 76.6 & 3.6 & 0.066 & 1.84 & 77.9 & 3.3 & 0.057 & 1.90\\
\quad Lens bin 5 & 63 & 72.8 & 4.3 & 0.10 & 1.64 & 84.0 & 3.9 & 0.018 & 2.36\\
\quad Lens bin 6 & 64 & 58.6 & 3.8 & 0.53 & 0.62 & 66.9 & 3.5 & 0.27 & 1.11\\
\quad Source bin 1 & 66 & 56.1 & 1.7 & 0.76 & 0.31 & 58.3 & 1.3 & 0.70 & 0.39\\
\quad Source bin 2 & 66 & 58.4 & 2.5 & 0.66 & 0.44 & 67.4 & 1.1 & 0.39 & 0.86\\
\quad Source bin 3 & 66 & 65.0 & 4.8 & 0.34 & 0.95 & 65.5 & 2.1 & 0.42 & 0.81\\
\quad Source bin 4 & 66 & 57.1 & 7.3 & 0.53 & 0.62 & 54.9 & 4.9 & 0.70 & 0.39\\
\end{tabular}
\end{ruledtabular}
\vfil}
\end{table*}
\begin{table*}[tp]
\vbox to 0.99\textheight{
\caption{\label{tab:conditional-goodness-large}
\textbf{Conditional goodness of fit for \LCDM\ on linear scales up to 1000$'$.}
Same tests and columns as Table~\ref{tab:conditional-goodness-standard}, for the 3$\times$2pt fits on linear scales up to 1000$'$.
The $w$ cross pairs, the scales above 250$'$, split by probe in the three rows below them, and the scales up to 250$'$ are also tested as subsets.
Bold marks the tests with $p<10^{-3}$.}
\begin{ruledtabular}
\begin{tabular}{lrrrrrrrrr}
 & & \multicolumn{4}{c}{$Q_{\rm MAP}^{A}$} & \multicolumn{4}{c}{$Q_{\rm MAP}^{A|B}$}\\
Subset $A$ & $N_A$ & $Q$ & $N_{\rm eff}$ & $p$ & $n_\sigma$ & $Q$ & $N_{\rm eff}$ & $p$ & $n_\sigma$\\
\hline
\multicolumn{10}{l}{Full model}\\
\quad All data & 443 & 510.8 & 16.3 & 0.0032 & 2.95 &  &  &  & \\
\quad Cosmic shear & 140 & 160.8 & 2.1 & 0.089 & 1.70 & 182.3 & 1.8 & 0.0070 & 2.69\\
\quad 2$\times$2pt & 303 & 328.5 & 14.7 & 0.052 & 1.95 & 350.0 & 14.4 & 0.0077 & 2.66\\
\quad $\gamma_t$ & 240 & 260.6 & 7.8 & 0.097 & 1.66 & 277.2 & 7.4 & 0.024 & 2.26\\
\quad $w$ & 63 & 70.4 & 7.1 & 0.092 & 1.69 & 69.6 & 7.1 & 0.10 & 1.63\\
\quad Above 250$'$ & 210 & 274.5 & 1.3 & 0.0015 & 3.18 & 270.4 & 0.6 & 0.0028 & 2.98\\
\quad \quad \flagged{cosmic shear} & \flagged{60} & 95.9 & 0.1 & 0.0022 & 3.06 & \flagged{112.5} & \flagged{0.1} & \flagged{0.000047} & \flagged{4.07}\\
\quad \quad $\gamma_t$ & 120 & 131.7 & 1.0 & 0.20 & 1.28 & 145.8 & 0.3 & 0.052 & 1.94\\
\quad \quad $w$ & 30 & 28.1 & 0.2 & 0.56 & 0.59 & 27.3 & 0.3 & 0.59 & 0.53\\
\quad Up to 250$'$ & 233 & 240.4 & 15.8 & 0.13 & 1.50 & 236.3 & 15.2 & 0.19 & 1.32\\
\quad Lens bin 1 & 46 & 35.2 & 2.9 & 0.80 & 0.25 & 52.4 & 2.7 & 0.16 & 1.40\\
\quad Lens bin 3 & 60 & 42.5 & 3.0 & 0.92 & 0.10 & 44.4 & 2.9 & 0.89 & 0.14\\
\quad Lens bin 4 & 65 & 64.7 & 3.0 & 0.38 & 0.87 & 63.8 & 2.7 & 0.42 & 0.81\\
\quad Lens bin 5 & 66 & 100.6 & 3.4 & 0.0016 & 3.15 & 100.3 & 3.0 & 0.0020 & 3.10\\
\quad Lens bin 6 & 66 & 79.7 & 3.2 & 0.073 & 1.79 & 89.6 & 2.8 & 0.016 & 2.41\\
\quad Source bin 1 & 116 & 96.6 & 1.6 & 0.88 & 0.14 & 114.7 & 1.3 & 0.48 & 0.70\\
\quad \flagged{Source bin 2} & \flagged{116} & 118.3 & 2.2 & 0.37 & 0.90 & \flagged{169.8} & \flagged{0.9} & \flagged{0.00069} & \flagged{3.39}\\
\quad Source bin 3 & 116 & 110.4 & 4.2 & 0.52 & 0.65 & 103.4 & 1.9 & 0.75 & 0.31\\
\quad Source bin 4 & 116 & 128.1 & 6.7 & 0.11 & 1.62 & 145.3 & 4.4 & 0.018 & 2.37\\
\multicolumn{10}{l}{Full model, all lens bins}\\
\quad All data & 492 & 563.9 & 18.6 & 0.0026 & 3.01 &  &  &  & \\
\quad Cosmic shear & 140 & 161.2 & 1.9 & 0.088 & 1.71 & 177.0 & 1.8 & 0.014 & 2.45\\
\quad 2$\times$2pt & 352 & 386.8 & 17.0 & 0.027 & 2.22 & 402.7 & 16.9 & 0.0066 & 2.72\\
\quad $\gamma_t$ & 280 & 308.0 & 9.5 & 0.058 & 1.90 & 320.6 & 9.2 & 0.020 & 2.32\\
\quad $w$ & 72 & 83.9 & 7.8 & 0.049 & 1.97 & 82.4 & 7.7 & 0.064 & 1.85\\
\quad \flagged{Above 250$'$} & \flagged{240} & \flagged{314.8} & \flagged{1.7} & \flagged{0.00064} & \flagged{3.41} & 312.1 & 0.8 & 0.0010 & 3.28\\
\quad \quad \flagged{cosmic shear} & \flagged{60} & 96.3 & 0.1 & 0.0020 & 3.09 & \flagged{104.5} & \flagged{0.0} & \flagged{0.00032} & \flagged{3.60}\\
\quad \quad $\gamma_t$ & 144 & 167.8 & 1.4 & 0.073 & 1.79 & 177.5 & 0.4 & 0.028 & 2.19\\
\quad \quad $w$ & 36 & 40.9 & 0.3 & 0.25 & 1.14 & 41.9 & 0.3 & 0.22 & 1.23\\
\quad Up to 250$'$ & 252 & 251.7 & 18.0 & 0.20 & 1.27 & 249.0 & 17.2 & 0.25 & 1.15\\
\quad Lens bin 1 & 45 & 33.0 & 2.8 & 0.85 & 0.19 & 56.0 & 2.7 & 0.077 & 1.77\\
\quad Lens bin 2 & 51 & 43.9 & 2.7 & 0.65 & 0.45 & 57.5 & 2.8 & 0.17 & 1.38\\
\quad Lens bin 3 & 60 & 43.3 & 2.9 & 0.91 & 0.11 & 46.0 & 2.9 & 0.86 & 0.18\\
\quad Lens bin 4 & 65 & 64.7 & 2.9 & 0.38 & 0.87 & 64.5 & 2.7 & 0.40 & 0.84\\
\quad Lens bin 5 & 65 & 96.6 & 3.4 & 0.0029 & 2.97 & 96.9 & 2.9 & 0.0031 & 2.96\\
\quad Lens bin 6 & 66 & 80.6 & 3.1 & 0.065 & 1.84 & 90.6 & 2.8 & 0.013 & 2.47\\
\quad Source bin 1 & 126 & 106.8 & 1.8 & 0.87 & 0.17 & 126.7 & 1.3 & 0.43 & 0.78\\
\quad Source bin 2 & 126 & 121.0 & 2.7 & 0.54 & 0.61 & 176.3 & 1.1 & 0.0017 & 3.14\\
\quad Source bin 3 & 126 & 121.7 & 5.2 & 0.46 & 0.74 & 114.8 & 2.3 & 0.71 & 0.38\\
\quad Source bin 4 & 126 & 142.9 & 7.6 & 0.062 & 1.86 & 160.0 & 4.8 & 0.010 & 2.56\\
\end{tabular}
\end{ruledtabular}
\vfil}
\end{table*}
\begin{table*}[tp]
\vbox to 0.99\textheight{
\addtocounter{table}{-1}
\renewcommand{\theHtable}{\thetable-continued-1}
\caption{\textit{(Continued.)}}
\begin{ruledtabular}
\begin{tabular}{lrrrrrrrrr}
 & & \multicolumn{4}{c}{$Q_{\rm MAP}^{A}$} & \multicolumn{4}{c}{$Q_{\rm MAP}^{A|B}$}\\
Subset $A$ & $N_A$ & $Q$ & $N_{\rm eff}$ & $p$ & $n_\sigma$ & $Q$ & $N_{\rm eff}$ & $p$ & $n_\sigma$\\
\hline
\multicolumn{10}{l}{Full model, $w$ cross pairs}\\
\quad All data & 559 & 640.3 & 17.4 & 0.0022 & 3.07 &  &  &  & \\
\quad Cosmic shear & 140 & 160.8 & 2.1 & 0.089 & 1.70 & 173.9 & 1.8 & 0.022 & 2.30\\
\quad 2$\times$2pt & 419 & 466.4 & 15.9 & 0.016 & 2.41 & 479.5 & 15.6 & 0.0054 & 2.78\\
\quad $\gamma_t$ & 240 & 261.3 & 7.8 & 0.092 & 1.69 & 275.1 & 7.4 & 0.029 & 2.18\\
\quad $w$ & 179 & 194.0 & 8.2 & 0.11 & 1.61 & 198.6 & 8.4 & 0.070 & 1.81\\
\quad $w$ cross pairs & 116 & 125.7 & 1.9 & 0.22 & 1.24 & 129.0 & 1.6 & 0.17 & 1.38\\
\quad Above 250$'$ & 270 & 330.9 & 1.4 & 0.0057 & 2.76 & 336.2 & 0.7 & 0.0035 & 2.92\\
\quad \quad \flagged{cosmic shear} & \flagged{60} & 96.1 & 0.1 & 0.0021 & 3.08 & \flagged{104.7} & \flagged{0.1} & \flagged{0.00031} & \flagged{3.61}\\
\quad \quad $\gamma_t$ & 120 & 131.7 & 1.0 & 0.20 & 1.28 & 134.3 & 0.3 & 0.17 & 1.37\\
\quad \quad $w$ & 90 & 90.7 & 0.3 & 0.45 & 0.75 & 92.1 & 0.3 & 0.41 & 0.82\\
\quad Up to 250$'$ & 289 & 304.1 & 17.0 & 0.088 & 1.71 & 309.4 & 16.4 & 0.062 & 1.87\\
\quad Lens bin 1 & 86 & 83.4 & 3.1 & 0.47 & 0.73 & 97.0 & 2.9 & 0.14 & 1.47\\
\quad Lens bin 3 & 106 & 97.6 & 3.2 & 0.62 & 0.49 & 97.3 & 3.3 & 0.63 & 0.48\\
\quad Lens bin 4 & 113 & 114.5 & 3.7 & 0.35 & 0.94 & 120.9 & 3.4 & 0.22 & 1.24\\
\quad Lens bin 5 & 115 & 156.0 & 4.5 & 0.0028 & 2.98 & 162.0 & 4.1 & 0.0011 & 3.26\\
\quad Lens bin 6 & 115 & 133.9 & 4.0 & 0.069 & 1.82 & 143.3 & 3.6 & 0.022 & 2.29\\
\quad Source bin 1 & 116 & 96.8 & 1.7 & 0.88 & 0.15 & 114.4 & 1.3 & 0.49 & 0.69\\
\quad \flagged{Source bin 2} & \flagged{116} & 117.9 & 2.3 & 0.38 & 0.89 & \flagged{169.7} & \flagged{0.9} & \flagged{0.00070} & \flagged{3.39}\\
\quad Source bin 3 & 116 & 110.0 & 4.2 & 0.53 & 0.63 & 101.8 & 1.9 & 0.79 & 0.27\\
\quad Source bin 4 & 116 & 128.5 & 6.6 & 0.10 & 1.63 & 146.2 & 4.4 & 0.016 & 2.42\\
\multicolumn{10}{l}{Full model, all lens bins, $w$ cross pairs}\\
\quad \flagged{All data} & \flagged{656} & \flagged{766.7} & \flagged{19.9} & \flagged{0.00027} & \flagged{3.64} &  &  &  & \\
\quad Cosmic shear & 140 & 161.3 & 1.9 & 0.086 & 1.71 & 177.5 & 1.7 & 0.014 & 2.47\\
\quad \flagged{2$\times$2pt} & \flagged{516} & 589.2 & 18.4 & 0.0029 & 2.98 & \flagged{605.4} & \flagged{18.3} & \flagged{0.00065} & \flagged{3.41}\\
\quad $\gamma_t$ & 280 & 310.0 & 9.3 & 0.050 & 1.96 & 328.1 & 8.9 & 0.010 & 2.57\\
\quad $w$ & 236 & 273.4 & 9.3 & 0.018 & 2.36 & 283.9 & 9.3 & 0.0059 & 2.76\\
\quad $w$ cross pairs & 164 & 187.8 & 2.1 & 0.080 & 1.75 & 201.9 & 1.9 & 0.018 & 2.36\\
\quad \flagged{Above 250$'$} & \flagged{330} & \flagged{429.7} & \flagged{1.8} & \flagged{0.00014} & \flagged{3.82} & \flagged{443.1} & \flagged{0.9} & \flagged{0.000027} & \flagged{4.20}\\
\quad \quad \flagged{cosmic shear} & \flagged{60} & 96.6 & 0.1 & 0.0019 & 3.11 & \flagged{104.9} & \flagged{0.0} & \flagged{0.00030} & \flagged{3.62}\\
\quad \quad $\gamma_t$ & 144 & 168.7 & 1.4 & 0.068 & 1.83 & 184.2 & 0.4 & 0.013 & 2.49\\
\quad \quad $w$ & 126 & 152.0 & 0.4 & 0.055 & 1.92 & 164.4 & 0.5 & 0.011 & 2.53\\
\quad Up to 250$'$ & 326 & 323.6 & 19.3 & 0.24 & 1.17 & 337.0 & 18.5 & 0.12 & 1.56\\
\quad Lens bin 1 & 90 & 86.3 & 3.2 & 0.50 & 0.68 & 105.6 & 3.1 & 0.084 & 1.73\\
\quad Lens bin 2 & 104 & 103.3 & 3.1 & 0.41 & 0.82 & 141.6 & 3.2 & 0.0046 & 2.84\\
\quad Lens bin 3 & 116 & 104.3 & 3.2 & 0.70 & 0.38 & 106.9 & 3.2 & 0.64 & 0.47\\
\quad Lens bin 4 & 123 & 125.5 & 3.7 & 0.33 & 0.97 & 139.2 & 3.4 & 0.11 & 1.61\\
\quad \flagged{Lens bin 5} & \flagged{123} & \flagged{177.7} & \flagged{4.3} & \flagged{0.00037} & \flagged{3.56} & \flagged{175.6} & \flagged{3.9} & \flagged{0.00058} & \flagged{3.44}\\
\quad Lens bin 6 & 124 & 156.8 & 3.8 & 0.014 & 2.46 & 152.2 & 3.5 & 0.027 & 2.21\\
\quad Source bin 1 & 126 & 106.7 & 1.8 & 0.87 & 0.16 & 120.7 & 1.4 & 0.58 & 0.55\\
\quad Source bin 2 & 126 & 121.5 & 2.7 & 0.53 & 0.63 & 179.1 & 1.1 & 0.0011 & 3.27\\
\quad Source bin 3 & 126 & 121.8 & 5.1 & 0.46 & 0.74 & 117.9 & 2.2 & 0.63 & 0.48\\
\quad Source bin 4 & 126 & 143.7 & 7.4 & 0.058 & 1.90 & 167.6 & 4.9 & 0.0033 & 2.94\\
\end{tabular}
\end{ruledtabular}
\vfil}
\end{table*}
\begin{table*}[tp]
\vbox to 0.99\textheight{
\caption{\label{tab:conditional-goodness-wcs}
\textbf{Conditional goodness of fit for clustering dark energy on linear scales up to 250$'$.}
Same tests and columns as Table~\ref{tab:conditional-goodness}, for the clustering dark energy fits with the fiducial selection on linear scales up to 250$'$ that include 3$\times$2pt, alone and with the supernovae (SN).
Bold marks the tests with $p<10^{-3}$.}
\begin{ruledtabular}
\begin{tabular}{lrrrrrrrrr}
 & & \multicolumn{4}{c}{$Q_{\rm MAP}^{A}$} & \multicolumn{4}{c}{$Q_{\rm MAP}^{A|B}$}\\
Subset $A$ & $N_A$ & $Q$ & $N_{\rm eff}$ & $p$ & $n_\sigma$ & $Q$ & $N_{\rm eff}$ & $p$ & $n_\sigma$\\
\hline
\multicolumn{10}{l}{Default, 3$\times$2pt}\\
\quad All data & 233 & 237.9 & 16.4 & 0.15 & 1.43 &  &  &  & \\
\quad Cosmic shear & 80 & 65.0 & 2.3 & 0.85 & 0.19 & 69.2 & 2.2 & 0.75 & 0.32\\
\quad 2$\times$2pt & 153 & 168.7 & 14.4 & 0.042 & 2.04 & 173.0 & 14.4 & 0.025 & 2.24\\
\quad $\gamma_t$ & 120 & 129.4 & 7.4 & 0.13 & 1.50 & 130.0 & 7.3 & 0.13 & 1.53\\
\quad $w$ & 33 & 42.9 & 7.1 & 0.019 & 2.34 & 41.8 & 7.1 & 0.025 & 2.25\\
\quad Lens bin 1 & 16 & 14.3 & 2.8 & 0.37 & 0.89 & 17.5 & 2.8 & 0.18 & 1.33\\
\quad Lens bin 3 & 30 & 21.3 & 2.8 & 0.78 & 0.28 & 19.4 & 2.8 & 0.86 & 0.17\\
\quad Lens bin 4 & 35 & 42.9 & 2.9 & 0.096 & 1.66 & 38.6 & 2.7 & 0.21 & 1.26\\
\quad Lens bin 5 & 36 & 52.9 & 3.4 & 0.014 & 2.47 & 60.3 & 2.9 & 0.0027 & 3.01\\
\quad Lens bin 6 & 36 & 30.8 & 3.3 & 0.57 & 0.57 & 43.1 & 2.8 & 0.12 & 1.57\\
\quad Source bin 1 & 62 & 52.9 & 1.6 & 0.74 & 0.33 & 54.9 & 1.3 & 0.68 & 0.41\\
\quad Source bin 2 & 62 & 57.5 & 2.2 & 0.56 & 0.58 & 65.0 & 1.0 & 0.34 & 0.95\\
\quad Source bin 3 & 62 & 61.7 & 4.2 & 0.34 & 0.96 & 59.6 & 1.9 & 0.49 & 0.68\\
\quad Source bin 4 & 62 & 51.3 & 6.6 & 0.63 & 0.48 & 48.0 & 4.4 & 0.81 & 0.24\\
\multicolumn{10}{l}{Default, 3$\times$2pt + SN}\\
\quad All data & 233 & 238.5 & 16.0 & 0.15 & 1.44 &  &  &  & \\
\quad Cosmic shear & 80 & 64.6 & 2.1 & 0.86 & 0.18 & 69.0 & 1.9 & 0.76 & 0.31\\
\quad 2$\times$2pt & 153 & 169.5 & 14.3 & 0.038 & 2.07 & 173.9 & 14.1 & 0.023 & 2.27\\
\quad $\gamma_t$ & 120 & 130.4 & 7.3 & 0.12 & 1.55 & 131.2 & 7.2 & 0.11 & 1.58\\
\quad $w$ & 33 & 42.7 & 7.0 & 0.021 & 2.31 & 41.5 & 7.1 & 0.027 & 2.21\\
\quad Lens bin 1 & 16 & 14.1 & 2.8 & 0.38 & 0.87 & 18.0 & 2.6 & 0.17 & 1.36\\
\quad Lens bin 3 & 30 & 21.3 & 2.8 & 0.78 & 0.28 & 19.3 & 2.7 & 0.87 & 0.17\\
\quad Lens bin 4 & 35 & 44.1 & 2.9 & 0.078 & 1.76 & 39.2 & 2.7 & 0.19 & 1.31\\
\quad Lens bin 5 & 36 & 53.6 & 3.4 & 0.012 & 2.52 & 60.1 & 2.9 & 0.0028 & 2.99\\
\quad Lens bin 6 & 36 & 30.7 & 3.2 & 0.57 & 0.57 & 42.8 & 2.9 & 0.12 & 1.55\\
\quad Source bin 1 & 62 & 53.0 & 1.5 & 0.74 & 0.33 & 54.7 & 1.3 & 0.69 & 0.40\\
\quad Source bin 2 & 62 & 57.6 & 2.0 & 0.56 & 0.58 & 65.5 & 0.9 & 0.33 & 0.98\\
\quad Source bin 3 & 62 & 61.9 & 4.0 & 0.34 & 0.96 & 60.4 & 1.9 & 0.47 & 0.73\\
\quad Source bin 4 & 62 & 51.8 & 6.3 & 0.62 & 0.49 & 47.9 & 4.3 & 0.82 & 0.23\\
\end{tabular}
\end{ruledtabular}
\vfil}
\end{table*}
\begin{table*}[tp]
\vbox to 0.99\textheight{
\addtocounter{table}{-1}
\renewcommand{\theHtable}{\thetable-continued}
\caption{\textit{(Continued.)}}
\begin{ruledtabular}
\begin{tabular}{lrrrrrrrrr}
 & & \multicolumn{4}{c}{$Q_{\rm MAP}^{A}$} & \multicolumn{4}{c}{$Q_{\rm MAP}^{A|B}$}\\
Subset $A$ & $N_A$ & $Q$ & $N_{\rm eff}$ & $p$ & $n_\sigma$ & $Q$ & $N_{\rm eff}$ & $p$ & $n_\sigma$\\
\hline
\multicolumn{10}{l}{Full model, 3$\times$2pt}\\
\quad All data & 233 & 238.6 & 16.7 & 0.14 & 1.47 &  &  &  & \\
\quad Cosmic shear & 80 & 65.3 & 2.4 & 0.84 & 0.20 & 69.9 & 2.3 & 0.72 & 0.35\\
\quad 2$\times$2pt & 153 & 168.7 & 14.6 & 0.041 & 2.05 & 173.3 & 14.6 & 0.024 & 2.26\\
\quad $\gamma_t$ & 120 & 129.1 & 7.6 & 0.13 & 1.50 & 130.1 & 7.5 & 0.12 & 1.54\\
\quad $w$ & 33 & 42.8 & 7.1 & 0.020 & 2.33 & 41.9 & 7.2 & 0.023 & 2.27\\
\quad Lens bin 1 & 16 & 14.3 & 2.7 & 0.38 & 0.89 & 17.9 & 2.8 & 0.17 & 1.37\\
\quad Lens bin 3 & 30 & 21.5 & 2.9 & 0.77 & 0.30 & 19.5 & 2.8 & 0.86 & 0.18\\
\quad Lens bin 4 & 35 & 42.4 & 3.0 & 0.10 & 1.62 & 38.4 & 2.7 & 0.21 & 1.25\\
\quad Lens bin 5 & 36 & 52.6 & 3.6 & 0.014 & 2.46 & 60.1 & 3.0 & 0.0027 & 3.00\\
\quad Lens bin 6 & 36 & 31.0 & 3.3 & 0.55 & 0.60 & 43.3 & 2.9 & 0.11 & 1.60\\
\quad Source bin 1 & 62 & 53.5 & 1.7 & 0.72 & 0.36 & 55.1 & 1.4 & 0.67 & 0.42\\
\quad Source bin 2 & 62 & 57.6 & 2.3 & 0.55 & 0.59 & 65.0 & 1.1 & 0.34 & 0.96\\
\quad Source bin 3 & 62 & 61.7 & 4.3 & 0.34 & 0.96 & 60.0 & 2.0 & 0.48 & 0.71\\
\quad Source bin 4 & 62 & 51.4 & 6.8 & 0.62 & 0.49 & 47.9 & 4.6 & 0.81 & 0.24\\
\multicolumn{10}{l}{Full model, 3$\times$2pt + SN}\\
\quad All data & 233 & 238.9 & 16.0 & 0.15 & 1.45 &  &  &  & \\
\quad Cosmic shear & 80 & 64.9 & 2.1 & 0.85 & 0.19 & 69.5 & 1.9 & 0.75 & 0.33\\
\quad 2$\times$2pt & 153 & 169.4 & 14.3 & 0.039 & 2.06 & 174.0 & 14.1 & 0.023 & 2.27\\
\quad $\gamma_t$ & 120 & 130.0 & 7.4 & 0.12 & 1.53 & 131.0 & 7.2 & 0.12 & 1.57\\
\quad $w$ & 33 & 42.8 & 6.9 & 0.021 & 2.30 & 41.7 & 6.9 & 0.027 & 2.22\\
\quad Lens bin 1 & 16 & 14.2 & 2.7 & 0.38 & 0.88 & 18.1 & 2.6 & 0.17 & 1.36\\
\quad Lens bin 3 & 30 & 21.4 & 2.8 & 0.78 & 0.28 & 19.4 & 2.7 & 0.86 & 0.17\\
\quad Lens bin 4 & 35 & 43.4 & 2.9 & 0.088 & 1.70 & 38.9 & 2.7 & 0.20 & 1.29\\
\quad Lens bin 5 & 36 & 53.2 & 3.4 & 0.013 & 2.50 & 60.2 & 3.0 & 0.0026 & 3.01\\
\quad Lens bin 6 & 36 & 30.8 & 3.2 & 0.57 & 0.57 & 43.1 & 2.8 & 0.12 & 1.57\\
\quad Source bin 1 & 62 & 53.3 & 1.6 & 0.73 & 0.34 & 54.9 & 1.3 & 0.68 & 0.41\\
\quad Source bin 2 & 62 & 57.7 & 2.1 & 0.56 & 0.59 & 65.5 & 0.9 & 0.33 & 0.98\\
\quad Source bin 3 & 62 & 61.8 & 4.1 & 0.34 & 0.95 & 60.3 & 1.9 & 0.47 & 0.72\\
\quad Source bin 4 & 62 & 51.7 & 6.5 & 0.62 & 0.49 & 47.9 & 4.4 & 0.81 & 0.23\\
\end{tabular}
\end{ruledtabular}
\vfil}
\end{table*}
\begin{table*}[tp]
\vbox to 0.99\textheight{
\caption{\label{tab:conditional-goodness-wcs-large}
\textbf{Conditional goodness of fit for clustering dark energy on linear scales up to 1000$'$.}
Same tests and columns as Table~\ref{tab:conditional-goodness-large}, for the clustering dark energy 3$\times$2pt fits with all lens bins, the $w$ cross pairs and scales up to 1000$'$.
Bold marks the tests with $p<10^{-3}$.}
\begin{ruledtabular}
\begin{tabular}{lrrrrrrrrr}
 & & \multicolumn{4}{c}{$Q_{\rm MAP}^{A}$} & \multicolumn{4}{c}{$Q_{\rm MAP}^{A|B}$}\\
Subset $A$ & $N_A$ & $Q$ & $N_{\rm eff}$ & $p$ & $n_\sigma$ & $Q$ & $N_{\rm eff}$ & $p$ & $n_\sigma$\\
\hline
\multicolumn{10}{l}{Default, all lens bins, $w$ cross pairs, 3$\times$2pt}\\
\quad \flagged{All data} & \flagged{656} & \flagged{765.1} & \flagged{20.4} & \flagged{0.00030} & \flagged{3.61} &  &  &  & \\
\quad Cosmic shear & 140 & 161.7 & 2.0 & 0.082 & 1.74 & 178.2 & 2.0 & 0.012 & 2.51\\
\quad \flagged{2$\times$2pt} & \flagged{516} & 586.9 & 18.6 & 0.0034 & 2.93 & \flagged{603.3} & \flagged{18.6} & \flagged{0.00077} & \flagged{3.36}\\
\quad $\gamma_t$ & 280 & 308.4 & 9.4 & 0.057 & 1.90 & 327.3 & 9.2 & 0.011 & 2.55\\
\quad $w$ & 236 & 272.0 & 9.5 & 0.021 & 2.31 & 283.2 & 9.5 & 0.0062 & 2.74\\
\quad $w$ cross pairs & 164 & 187.0 & 2.1 & 0.086 & 1.72 & 201.7 & 2.0 & 0.019 & 2.35\\
\quad \flagged{Above 250$'$} & \flagged{330} & \flagged{430.1} & \flagged{1.9} & \flagged{0.00013} & \flagged{3.83} & \flagged{443.5} & \flagged{0.9} & \flagged{0.000025} & \flagged{4.21}\\
\quad \quad \flagged{cosmic shear} & \flagged{60} & 96.8 & 0.1 & 0.0018 & 3.12 & \flagged{105.4} & \flagged{0.1} & \flagged{0.00026} & \flagged{3.65}\\
\quad \quad $\gamma_t$ & 144 & 168.4 & 1.4 & 0.069 & 1.82 & 184.9 & 0.4 & 0.011 & 2.53\\
\quad \quad $w$ & 126 & 151.8 & 0.4 & 0.055 & 1.92 & 164.2 & 0.5 & 0.012 & 2.52\\
\quad Up to 250$'$ & 326 & 321.5 & 19.8 & 0.26 & 1.12 & 335.0 & 18.9 & 0.13 & 1.51\\
\quad Lens bin 1 & 90 & 85.8 & 3.2 & 0.51 & 0.66 & 105.0 & 3.2 & 0.090 & 1.70\\
\quad Lens bin 2 & 104 & 103.0 & 3.1 & 0.42 & 0.80 & 141.4 & 3.3 & 0.0047 & 2.83\\
\quad Lens bin 3 & 116 & 103.6 & 3.3 & 0.72 & 0.36 & 106.7 & 3.3 & 0.64 & 0.46\\
\quad Lens bin 4 & 123 & 125.0 & 3.7 & 0.34 & 0.95 & 138.8 & 3.4 & 0.11 & 1.59\\
\quad \flagged{Lens bin 5} & \flagged{123} & \flagged{177.5} & \flagged{4.3} & \flagged{0.00038} & \flagged{3.55} & \flagged{175.3} & \flagged{3.9} & \flagged{0.00061} & \flagged{3.43}\\
\quad Lens bin 6 & 124 & 156.3 & 3.9 & 0.015 & 2.44 & 151.9 & 3.6 & 0.028 & 2.20\\
\quad Source bin 1 & 126 & 106.2 & 2.0 & 0.88 & 0.16 & 121.0 & 1.4 & 0.57 & 0.56\\
\quad Source bin 2 & 126 & 121.0 & 2.8 & 0.54 & 0.61 & 178.6 & 1.2 & 0.0011 & 3.26\\
\quad Source bin 3 & 126 & 121.8 & 5.2 & 0.46 & 0.74 & 117.6 & 2.2 & 0.64 & 0.47\\
\quad Source bin 4 & 126 & 144.0 & 7.5 & 0.056 & 1.91 & 167.6 & 4.9 & 0.0033 & 2.94\\
\multicolumn{10}{l}{Full model, all lens bins, $w$ cross pairs, 3$\times$2pt}\\
\quad \flagged{All data} & \flagged{656} & \flagged{765.4} & \flagged{20.6} & \flagged{0.00029} & \flagged{3.62} &  &  &  & \\
\quad Cosmic shear & 140 & 161.4 & 2.1 & 0.084 & 1.73 & 177.3 & 2.1 & 0.013 & 2.47\\
\quad \flagged{2$\times$2pt} & \flagged{516} & 588.0 & 18.7 & 0.0031 & 2.96 & \flagged{604.0} & \flagged{18.7} & \flagged{0.00071} & \flagged{3.38}\\
\quad $\gamma_t$ & 280 & 310.7 & 9.5 & 0.047 & 1.99 & 328.6 & 9.2 & 0.0093 & 2.60\\
\quad $w$ & 236 & 271.9 & 9.5 & 0.021 & 2.31 & 282.1 & 9.6 & 0.0070 & 2.70\\
\quad $w$ cross pairs & 164 & 187.5 & 2.1 & 0.082 & 1.74 & 201.0 & 2.0 & 0.020 & 2.32\\
\quad \flagged{Above 250$'$} & \flagged{330} & \flagged{428.8} & \flagged{1.9} & \flagged{0.00015} & \flagged{3.79} & \flagged{442.5} & \flagged{1.0} & \flagged{0.000029} & \flagged{4.18}\\
\quad \quad \flagged{cosmic shear} & \flagged{60} & 96.6 & 0.1 & 0.0019 & 3.11 & \flagged{105.0} & \flagged{0.1} & \flagged{0.00029} & \flagged{3.63}\\
\quad \quad $\gamma_t$ & 144 & 168.9 & 1.4 & 0.066 & 1.84 & 183.8 & 0.4 & 0.013 & 2.48\\
\quad \quad $w$ & 126 & 151.6 & 0.4 & 0.057 & 1.90 & 163.9 & 0.5 & 0.012 & 2.51\\
\quad Up to 250$'$ & 326 & 322.8 & 19.9 & 0.24 & 1.16 & 336.6 & 19.1 & 0.12 & 1.56\\
\quad Lens bin 1 & 90 & 85.8 & 3.2 & 0.51 & 0.66 & 104.7 & 3.2 & 0.092 & 1.68\\
\quad Lens bin 2 & 104 & 102.8 & 3.2 & 0.43 & 0.79 & 141.0 & 3.3 & 0.0050 & 2.81\\
\quad Lens bin 3 & 116 & 104.1 & 3.3 & 0.71 & 0.37 & 106.5 & 3.3 & 0.65 & 0.46\\
\quad Lens bin 4 & 123 & 125.8 & 3.7 & 0.32 & 0.99 & 139.0 & 3.5 & 0.11 & 1.61\\
\quad \flagged{Lens bin 5} & \flagged{123} & \flagged{177.7} & \flagged{4.4} & \flagged{0.00036} & \flagged{3.57} & \flagged{175.6} & \flagged{4.0} & \flagged{0.00058} & \flagged{3.44}\\
\quad Lens bin 6 & 124 & 156.5 & 3.9 & 0.014 & 2.45 & 152.0 & 3.6 & 0.027 & 2.21\\
\quad Source bin 1 & 126 & 106.2 & 2.0 & 0.87 & 0.16 & 120.6 & 1.4 & 0.59 & 0.55\\
\quad \flagged{Source bin 2} & \flagged{126} & 121.0 & 2.9 & 0.54 & 0.62 & \flagged{179.9} & \flagged{1.2} & \flagged{0.00091} & \flagged{3.32}\\
\quad Source bin 3 & 126 & 121.5 & 5.3 & 0.46 & 0.74 & 117.9 & 2.3 & 0.63 & 0.48\\
\quad Source bin 4 & 126 & 144.0 & 7.7 & 0.054 & 1.92 & 168.3 & 5.0 & 0.0029 & 2.98\\
\end{tabular}
\end{ruledtabular}
\vfil}
\end{table*}
\begin{table*}[tp]
\vbox to 0.99\textheight{
\caption{\label{tab:prior-compatibility-standard}
\textbf{Prior compatibility of the calibration parameters with the standard scale cuts.}
Update difference in mean of Eq.~(\ref{eq:qudm}) between the Gaussian prior and the posterior of each block of calibration parameters, for each \LCDM\ run with the standard scale cuts and probe combination.
For each block, $n_\sigma$ is the number of standard deviations of Eq.~(\ref{eq:nsigma}) equivalent to the probability $p$ that a $\chi^2$ variable exceeds $Q_{\rm UDM}$, followed in parentheses by the number of retained modes, which is the number of degrees of freedom (dof) of that $\chi^2$.
Parameters blocks are: the shear calibrations $m_i$ (Shear cal.), the source and lens redshift coefficients $u^{\rm s}$ and $u^{\rm l}$ (Source $z$ and Lens $z$), which are the $u_{iq}$ of Eq.~(\ref{eq:nz-modes}), and the magnification coefficients $\alpha_i$; the source block keeps the joint prior of $m_i$ and $u^{\rm s}$.
Dashes mark blocks without retained modes.
Bold marks the tests with $p<10^{-3}$.}
\footnotesize
\setlength{\tabcolsep}{1.2pt}
\renewcommand{\arraystretch}{0.95}
\begin{ruledtabular}
\begin{tabular}{lrrrrrrr}
Run and probes & \multicolumn{1}{c}{All} & \multicolumn{1}{c}{Shear cal.} & \multicolumn{1}{c}{Source $z$} & \multicolumn{1}{c}{Source} & \multicolumn{1}{c}{Lens $z$} & \multicolumn{1}{c}{Magnification} & \multicolumn{1}{c}{Lens}\\
 & \multicolumn{1}{c}{$m_i$, $u^{\rm s}$, $u^{\rm l}$, $\alpha_i$} & \multicolumn{1}{c}{$m_i$} & \multicolumn{1}{c}{$u^{\rm s}$} & \multicolumn{1}{c}{$m_i$, $u^{\rm s}$} & \multicolumn{1}{c}{$u^{\rm l}$} & \multicolumn{1}{c}{$\alpha_i$} & \multicolumn{1}{c}{$u^{\rm l}$, $\alpha_i$}\\
 & $n_\sigma$\,(dof)& $n_\sigma$\,(dof)& $n_\sigma$\,(dof)& $n_\sigma$\,(dof)& $n_\sigma$\,(dof)& $n_\sigma$\,(dof)& $n_\sigma$\,(dof)\\
\hline
\multicolumn{8}{l}{Default, TATT}\\
\quad Cosmic shear & 2.7\,(4) & 1.8\,(2) & 2.2\,(4) & 2.7\,(4) &  &  & \\
\quad 2$\times$2pt & 1.9\,(12) & 0.3\,(2) & 2.0\,(5) & 1.8\,(6) & 0.2\,(8) & 2.5\,(2) & 0.9\,(9)\\
\quad \flagged{3$\times$2pt} & \flagged{3.4\,(15)} & 1.2\,(2) & 2.1\,(6) & 2.6\,(7) & 1.6\,(9) & 2.8\,(2) & 2.5\,(11)\\
\multicolumn{8}{l}{Default, NLA}\\
\quad Cosmic shear & 1.5\,(3) & 1.5\,(2) & 1.6\,(3) & 1.5\,(3) &  &  & \\
\quad 2$\times$2pt & 2.0\,(13) & 0.2\,(2) & 2.4\,(5) & 2.4\,(6) & 0.2\,(9) & 2.6\,(2) & 1.0\,(10)\\
\quad 3$\times$2pt & 3.1\,(16) & 0.9\,(2) & 2.3\,(6) & 2.7\,(7) & 1.7\,(10) & 3.2\,(2) & 2.3\,(10)\\
\multicolumn{8}{l}{Full model, NLA}\\
\quad Cosmic shear & 1.6\,(4) & 1.3\,(2) & 1.6\,(3) & 1.6\,(4) &  &  & \\
\quad 2$\times$2pt & 2.4\,(13) & 0.5\,(1) & 2.3\,(5) & 2.2\,(6) & 0.4\,(9) & 2.6\,(2) & 1.5\,(9)\\
\quad \flagged{3$\times$2pt} & \flagged{3.6\,(16)} & 1.1\,(2) & 2.2\,(5) & 2.7\,(6) & 1.2\,(10) & \flagged{3.5\,(2)} & 2.9\,(11)\\
\multicolumn{8}{l}{Default, TATT, all lens bins}\\
\quad Cosmic shear & 2.7\,(4) & 2.0\,(2) & 2.2\,(3) & 2.7\,(4) &  &  & \\
\quad 2$\times$2pt & 2.7\,(15) & 0.6\,(2) & 2.0\,(5) & 2.4\,(5) & 1.6\,(9) & 2.2\,(2) & 1.9\,(11)\\
\quad \flagged{3$\times$2pt} & \flagged{5.1\,(18)} & 1.3\,(2) & 1.9\,(7) & 2.8\,(7) & \flagged{3.6\,(11)} & 2.9\,(2) & \flagged{4.4\,(12)}\\
\multicolumn{8}{l}{Full model, NLA, all lens bins}\\
\quad Cosmic shear & 1.6\,(4) & 1.2\,(2) & 1.4\,(3) & 1.6\,(4) &  &  & \\
\quad 2$\times$2pt & 2.8\,(16) & 1.0\,(1) & 2.1\,(5) & 2.3\,(6) & 1.5\,(11) & 2.3\,(2) & 2.2\,(11)\\
\quad \flagged{3$\times$2pt} & \flagged{4.1\,(18)} & 1.6\,(2) & 2.2\,(6) & 2.8\,(7) & 2.5\,(12) & \flagged{3.3\,(3)} & \flagged{3.9\,(13)}\\
\end{tabular}
\end{ruledtabular}
\vfil}
\end{table*}
\begin{table*}[tp]
\vbox to 0.99\textheight{
\caption{\label{tab:prior-compatibility}
\textbf{Prior compatibility of the calibration parameters on linear scales.}
Same test and columns as Table~\ref{tab:prior-compatibility-standard}, for each run on linear scales and probe combination: the \LCDM\ runs with scales up to 250$'$ and up to 1000$'$ and the clustering dark energy runs, with scales up to 250$'$ and up to 1000$'$, with the DES-Dovekie supernovae (SN) where indicated.
Dashes mark blocks without retained modes.
Bold marks the tests with $p<10^{-3}$.}
\footnotesize
\setlength{\tabcolsep}{2pt}
\renewcommand{\arraystretch}{0.95}
\begin{ruledtabular}
\begin{tabular}{lrrrrrrr}
Run and probes & \multicolumn{1}{c}{All} & \multicolumn{1}{c}{Shear cal.} & \multicolumn{1}{c}{Source $z$} & \multicolumn{1}{c}{Source} & \multicolumn{1}{c}{Lens $z$} & \multicolumn{1}{c}{Magnification} & \multicolumn{1}{c}{Lens}\\
 & \multicolumn{1}{c}{$m_i$, $u^{\rm s}$, $u^{\rm l}$, $\alpha_i$} & \multicolumn{1}{c}{$m_i$} & \multicolumn{1}{c}{$u^{\rm s}$} & \multicolumn{1}{c}{$m_i$, $u^{\rm s}$} & \multicolumn{1}{c}{$u^{\rm l}$} & \multicolumn{1}{c}{$\alpha_i$} & \multicolumn{1}{c}{$u^{\rm l}$, $\alpha_i$}\\
 & $n_\sigma$\,(dof)& $n_\sigma$\,(dof)& $n_\sigma$\,(dof)& $n_\sigma$\,(dof)& $n_\sigma$\,(dof)& $n_\sigma$\,(dof)& $n_\sigma$\,(dof)\\
\hline
\multicolumn{8}{l}{\textit{\LCDM, linear scales up to 250$'$}}\\
\multicolumn{8}{l}{\quad Default}\\
\quad\quad Cosmic shear & 0.1\,(2) & 0.2\,(1) & 0.1\,(2) & 0.1\,(2) &  &  & \\
\quad\quad 2$\times$2pt & 0.7\,(4) & 1.1\,(1) & 1.4\,(3) & 1.6\,(3) & 0.2\,(4) & -- & 0.2\,(4)\\
\quad\quad 3$\times$2pt & 0.8\,(8) & 0.6\,(1) & 1.9\,(4) & 1.8\,(4) & 0.4\,(5) & 0.6\,(1) & 0.4\,(5)\\
\multicolumn{8}{l}{\quad Full model}\\
\quad\quad Cosmic shear & 0.2\,(2) & 0.1\,(1) & 0.5\,(1) & 0.2\,(2) &  &  & \\
\quad\quad 2$\times$2pt & 0.5\,(8) & 1.1\,(1) & 2.4\,(4) & 2.1\,(4) & 0.5\,(4) & 0.0\,(1) & 0.3\,(5)\\
\quad\quad 3$\times$2pt & 0.8\,(8) & 0.4\,(1) & 2.0\,(4) & 1.7\,(5) & 0.8\,(4) & 0.5\,(1) & 0.6\,(5)\\
\multicolumn{8}{l}{\quad Full model, all lens bins}\\
\quad\quad Cosmic shear & 0.3\,(1) & 0.2\,(1) & -- & 0.3\,(1) &  &  & \\
\quad\quad 2$\times$2pt & 0.9\,(6) & 0.3\,(1) & 1.9\,(3) & 2.1\,(3) & 0.3\,(5) & -- & 0.3\,(5)\\
\quad\quad 3$\times$2pt & 0.8\,(8) & 0.1\,(1) & 1.7\,(4) & 1.7\,(4) & 0.8\,(5) & 0.6\,(1) & 0.5\,(6)\\
\multicolumn{8}{l}{\quad Full model, $w$ cross pairs}\\
\quad\quad 2$\times$2pt & 1.1\,(12) & 0.6\,(1) & 1.8\,(4) & 1.8\,(4) & 1.1\,(8) & 0.2\,(1) & 1.1\,(8)\\
\quad\quad 3$\times$2pt & 1.4\,(12) & 0.3\,(1) & 2.0\,(4) & 1.7\,(5) & 1.3\,(8) & 0.1\,(2) & 1.1\,(9)\\
\multicolumn{8}{l}{\quad Full model, all lens bins, $w$ cross pairs}\\
\quad\quad 2$\times$2pt & 1.1\,(13) & 0.1\,(1) & 1.8\,(4) & 1.7\,(5) & 1.2\,(9) & 0.3\,(1) & 1.1\,(9)\\
\quad\quad 3$\times$2pt & 1.0\,(13) & 0.2\,(1) & 1.9\,(4) & 1.8\,(5) & 1.1\,(9) & 0.3\,(1) & 0.8\,(10)\\
\multicolumn{8}{l}{\textit{\LCDM, linear scales up to 1000$'$}}\\
\multicolumn{8}{l}{\quad Full model}\\
\quad\quad Cosmic shear & 0.1\,(1) & 0.1\,(1) & 0.2\,(1) & 0.1\,(1) &  &  & \\
\quad\quad 2$\times$2pt & 0.8\,(7) & 1.3\,(1) & 2.4\,(4) & 2.3\,(4) & 0.9\,(4) & 0.4\,(1) & 0.7\,(5)\\
\quad\quad 3$\times$2pt & 0.8\,(7) & 0.7\,(1) & 2.0\,(4) & 1.8\,(4) & 0.5\,(4) & 0.3\,(1) & 0.3\,(5)\\
\multicolumn{8}{l}{\quad Full model, all lens bins}\\
\quad\quad Cosmic shear & 0.2\,(1) & 0.1\,(1) & 0.4\,(1) & 0.2\,(1) &  &  & \\
\quad\quad 2$\times$2pt & 0.9\,(7) & 0.5\,(1) & 1.8\,(4) & 1.6\,(4) & 0.8\,(5) & -- & 0.8\,(5)\\
\quad\quad 3$\times$2pt & 0.6\,(7) & 0.3\,(1) & 2.4\,(4) & 2.1\,(4) & 0.5\,(5) & 0.2\,(2) & 0.4\,(6)\\
\multicolumn{8}{l}{\quad Full model, $w$ cross pairs}\\
\quad\quad 2$\times$2pt & 1.6\,(11) & 0.6\,(1) & 2.2\,(4) & 1.9\,(5) & 1.4\,(9) & 0.1\,(1) & 1.4\,(9)\\
\quad\quad 3$\times$2pt & 1.3\,(12) & 0.6\,(1) & 1.7\,(4) & 1.9\,(4) & 1.1\,(8) & 0.4\,(1) & 1.0\,(9)\\
\multicolumn{8}{l}{\quad Full model, all lens bins, $w$ cross pairs}\\
\quad\quad 2$\times$2pt & 1.1\,(14) & 0.2\,(1) & 2.0\,(4) & 1.8\,(5) & 1.3\,(10) & 0.2\,(1) & 1.0\,(11)\\
\quad\quad 3$\times$2pt & 1.4\,(14) & 0.3\,(1) & 2.1\,(4) & 1.9\,(5) & 0.9\,(11) & 0.1\,(2) & 0.7\,(12)\\
\end{tabular}
\end{ruledtabular}
\vfil}
\end{table*}
\begin{table*}[tp]
\vbox to 0.99\textheight{
\addtocounter{table}{-1}
\renewcommand{\theHtable}{\thetable-continued}
\caption{\textit{(Continued.)}}
\footnotesize
\setlength{\tabcolsep}{2pt}
\renewcommand{\arraystretch}{0.95}
\begin{ruledtabular}
\begin{tabular}{lrrrrrrr}
Run and probes & \multicolumn{1}{c}{All} & \multicolumn{1}{c}{Shear cal.} & \multicolumn{1}{c}{Source $z$} & \multicolumn{1}{c}{Source} & \multicolumn{1}{c}{Lens $z$} & \multicolumn{1}{c}{Magnification} & \multicolumn{1}{c}{Lens}\\
 & \multicolumn{1}{c}{$m_i$, $u^{\rm s}$, $u^{\rm l}$, $\alpha_i$} & \multicolumn{1}{c}{$m_i$} & \multicolumn{1}{c}{$u^{\rm s}$} & \multicolumn{1}{c}{$m_i$, $u^{\rm s}$} & \multicolumn{1}{c}{$u^{\rm l}$} & \multicolumn{1}{c}{$\alpha_i$} & \multicolumn{1}{c}{$u^{\rm l}$, $\alpha_i$}\\
 & $n_\sigma$\,(dof) & $n_\sigma$\,(dof) & $n_\sigma$\,(dof) & $n_\sigma$\,(dof) & $n_\sigma$\,(dof) & $n_\sigma$\,(dof) & $n_\sigma$\,(dof)\\
\hline
\multicolumn{8}{l}{\textit{Clustering dark energy, linear scales up to 250$'$}}\\
\multicolumn{8}{l}{\quad Default}\\
\quad\quad Cosmic shear & 0.1\,(2) & 0.3\,(1) & 0.4\,(1) & 0.1\,(2) &  &  & \\
\quad\quad 2$\times$2pt & 0.8\,(6) & 1.0\,(1) & 2.3\,(4) & 2.2\,(4) & 0.4\,(4) & 0.3\,(1) & 0.1\,(4)\\
\quad\quad 3$\times$2pt & 1.0\,(6) & 0.4\,(1) & 2.0\,(3) & 1.9\,(3) & 0.3\,(5) & 0.5\,(1) & 0.3\,(5)\\
\quad\quad 3$\times$2pt + SN & 0.7\,(8) & 0.6\,(1) & 1.6\,(4) & 1.6\,(4) & 0.6\,(4) & 0.5\,(1) & 0.4\,(5)\\
\multicolumn{8}{l}{\quad Full model}\\
\quad\quad Cosmic shear & 0.2\,(1) & -- & 0.3\,(1) & 0.2\,(1) &  &  & \\
\quad\quad 2$\times$2pt & 0.9\,(6) & 1.0\,(1) & 2.4\,(4) & 1.6\,(4) & 0.7\,(4) & -- & 0.5\,(4)\\
\quad\quad 3$\times$2pt & 0.6\,(8) & 0.4\,(1) & 2.4\,(4) & 1.7\,(5) & 0.5\,(4) & 0.4\,(1) & 0.3\,(5)\\
\quad\quad 3$\times$2pt + SN & 0.6\,(8) & 0.6\,(2) & 2.4\,(4) & 2.2\,(5) & 0.6\,(4) & 0.5\,(1) & 0.4\,(5)\\
\multicolumn{8}{l}{\textit{Clustering dark energy, linear scales up to 1000$'$}}\\
\multicolumn{8}{l}{\quad Default, all lens bins, $w$ cross pairs}\\
\quad\quad Cosmic shear & 0.2\,(1) & 0.1\,(1) & 0.4\,(1) & 0.2\,(1) &  &  & \\
\quad\quad 2$\times$2pt & 1.2\,(13) & 0.3\,(1) & 1.8\,(4) & 1.7\,(4) & 1.1\,(9) & 0.1\,(2) & 0.9\,(10)\\
\quad\quad 3$\times$2pt & 1.2\,(13) & 0.3\,(1) & 1.9\,(4) & 1.7\,(5) & 1.0\,(10) & 0.2\,(2) & 0.9\,(10)\\
\multicolumn{8}{l}{\quad Full model, all lens bins, $w$ cross pairs}\\
\quad\quad Cosmic shear & 0.1\,(1) & 0.0\,(1) & 0.0\,(1) & 0.1\,(1) &  &  & \\
\quad\quad 2$\times$2pt & 1.2\,(13) & 0.3\,(1) & 1.9\,(4) & 1.7\,(5) & 1.2\,(9) & 0.1\,(1) & 0.9\,(10)\\
\quad\quad 3$\times$2pt & 1.4\,(13) & 0.3\,(1) & 2.2\,(4) & 2.0\,(5) & 1.0\,(10) & 0.4\,(1) & 0.7\,(10)\\
\end{tabular}
\end{ruledtabular}
\vfil}
\end{table*}
\begin{table*}[tp]
\vbox to 0.99\textheight{
\caption{\label{tab:best-constrained}
\textbf{Best-constrained parameter combinations.}
Data-dominated modes ($\lambda_i>2$) of Eq.~(\ref{eq:cpca}) for the full model, in \LCDM\ and with clustering dark energy, written as the power laws $p_i$ of Eq.~(\ref{eq:power-law}) in the parameters contributing more than 10\% of their posterior variance, with the posterior mean and standard deviation of $p_i$ and the gain $\sqrt{\lambda_i-1}$ of the full mode, the prior width over the width from the data alone.}
\begin{ruledtabular}
\begin{tabular}{llcr}
Probes & $p_i$ & Posterior & $\sqrt{\lambda_i-1}$\\
\hline
\multicolumn{4}{l}{\LCDM, standard scale cuts}\\
Cosmic shear & $\sigma_8\Omega_{\rm m}^{0.57}$ & $0.4027\pm0.0057$ & 67.8\\
 & $n_{\rm s}h^{0.56}$ & $0.749\pm0.062$ & 3.8\\
 & $\Omega_{\rm m}\sigma_8^{-0.61}$ & $0.418\pm0.088$ & 2.0\\
2$\times$2pt & $\sigma_8\Omega_{\rm m}^{1.13}$ & $0.191\pm0.011$ & 37.2\\
 & $n_{\rm s}\Omega_{\rm m}^{0.58}\sigma_8^{-0.54}h^{0.72}$ & $0.439\pm0.026$ & 7.1\\
 & $h\Omega_{\rm m}^{-0.59}\Omega_{\rm b}^{-0.60}$ & $9.7\pm1.7$ & 3.0\\
3$\times$2pt & $\sigma_8\Omega_{\rm m}^{0.69}$ & $0.3528\pm0.0052$ & 77.6\\
 & $n_{\rm s}\Omega_{\rm m}^{0.61}\sigma_8^{-0.56}h^{0.77}$ & $0.401\pm0.024$ & 8.0\\
 & $\Omega_{\rm m}\sigma_8^{-0.13}h^{-0.91}$ & $0.447\pm0.094$ & 3.7\\
 & $n_{\rm s}\Omega_{\rm b}^{0.39}h^{-0.25}$ & $0.291\pm0.028$ & 1.3\\
\multicolumn{4}{l}{\LCDM, linear scales up to 250$'$}\\
Cosmic shear & $\sigma_8\Omega_{\rm m}^{0.39}$ & $0.485\pm0.053$ & 20.4\\
 & $n_{\rm s}\Omega_{\rm m}^{0.47}h^{0.63}$ & $0.439\pm0.054$ & 2.1\\
2$\times$2pt & $\Omega_{\rm m}\sigma_8^{0.28}h^{0.70}$ & $0.193\pm0.026$ & 10.5\\
 & $\sigma_8\Omega_{\rm m}^{-1.23}n_{\rm s}^{-1.95}$ & $3.98\pm0.75$ & 3.6\\
 & $h\Omega_{\rm m}^{0.09}\Omega_{\rm b}^{-0.58}$ & $4.10\pm0.46$ & 2.9\\
3$\times$2pt & $\sigma_8\Omega_{\rm m}^{0.66}$ & $0.343\pm0.016$ & 23.5\\
 & $n_{\rm s}\Omega_{\rm m}^{0.56}h^{0.72}$ & $0.379\pm0.033$ & 4.7\\
 & $h\Omega_{\rm m}^{-0.69}\Omega_{\rm b}^{-0.78}$ & $21.2\pm4.0$ & 3.0\\
\multicolumn{4}{l}{Clustering dark energy, linear scales up to 250$'$}\\
Cosmic shear & $\sigma_8\Omega_{\rm m}^{0.37}$ & $0.476\pm0.057$ & 16.2\\
 & $n_{\rm s}\Omega_{\rm m}^{0.47}h^{0.62}$ & $0.429\pm0.055$ & 2.0\\
2$\times$2pt & $\Omega_{\rm m}\sigma_8^{0.27}h^{0.71}$ & $0.199\pm0.032$ & 10.3\\
 & $|w_{\rm DE}|\Omega_{\rm m}^{1.35}\sigma_8^{-0.72}h^{-0.13}n_{\rm s}^{1.59}$ & $0.199\pm0.045$ & 3.7\\
 & $\sigma_8h^{-1.40}n_{\rm s}^{-1.68}$ & $1.19\pm0.26$ & 3.3\\
 & $\Omega_{\rm b}\Omega_{\rm m}^{-0.24}h^{0.47}n_{\rm s}^{1.35}$ & $0.052\pm0.014$ & 1.1\\
3$\times$2pt & $\sigma_8\Omega_{\rm m}^{0.90}$ & $0.257\pm0.023$ & 17.6\\
 & $n_{\rm s}\Omega_{\rm m}^{0.55}\sigma_8^{-0.52}h^{0.76}$ & $0.431\pm0.039$ & 4.5\\
 & $|w_{\rm DE}|\Omega_{\rm m}^{1.07}\Omega_{\rm b}^{0.68}h^{-0.50}$ & $0.0341\pm0.0079$ & 3.5\\
 & $\Omega_{\rm b}\Omega_{\rm m}^{-0.40}h^{0.71}|w_{\rm DE}|^{0.60}$ & $0.057\pm0.019$ & 1.1\\
\end{tabular}
\end{ruledtabular}
\vfil}
\end{table*}
\begin{table*}[tp]
\vbox to 0.99\textheight{
\caption{\label{tab:cmb-tension}
\textbf{Tension between DES Y6 and CMB.}
Probability of a parameter shift between each \LCDM\ and clustering dark energy run of Table~\ref{tab:goodness} and SPA CMB measurements in the same model, for each probe combination, from a normalizing flow trained on the posterior of the parameter difference~\cite{Raveri:2021wfz}, as an equivalent number of Gaussian standard deviations, in the $\Omega_{\rm m}$--$\sigma_8$ plane and over all shared cosmological parameters: $\Omega_{\rm m}$, $\sigma_8$, $\Omega_{\rm b}$, $h$ and $n_{\rm s}$ in \LCDM, adding $w_{\rm DE}$ and $\log_{10}c_{\rm s}^2$ for clustering dark energy; mean and scatter of five independent realizations of the sample pairing and flow training.
Bold marks the shifts above 3.3 standard deviations, a probability below $10^{-3}$.}
\begin{ruledtabular}
\begin{tabular}{lcccccc}
 & \multicolumn{3}{c}{$\Omega_{\rm m}$--$\sigma_8$} & \multicolumn{3}{c}{All shared parameters}\\
Run & Cosmic shear & 2$\times$2pt & 3$\times$2pt & Cosmic shear & 2$\times$2pt & 3$\times$2pt\\
\hline
\multicolumn{7}{l}{\textit{\LCDM, standard scale cuts}}\\
\quad \flagged{Default, TATT} & $1.86\pm0.05$ & \flagged{$3.33\pm0.10$} & $1.85\pm0.07$ & $1.56\pm0.09$ & $2.68\pm0.12$ & $1.38\pm0.03$\\
\quad \flagged{CosmoSIS, TATT} & $2.03\pm0.07$ & \flagged{$3.32\pm0.09$} & $1.89\pm0.04$ & $1.55\pm0.15$ & $2.63\pm0.22$ & $1.30\pm0.08$\\
\quad Default, NLA & $1.55\pm0.02$ & $3.20\pm0.11$ & $1.69\pm0.03$ & $1.18\pm0.09$ & $2.61\pm0.11$ & $1.29\pm0.02$\\
\quad Full model, NLA & $1.58\pm0.06$ & $3.18\pm0.08$ & $1.72\pm0.04$ & $1.21\pm0.06$ & $2.64\pm0.06$ & $1.24\pm0.06$\\
\quad \flagged{Default, TATT, all lens bins} & $1.99\pm0.05$ & \flagged{$4.23\pm0.25$} & $1.88\pm0.06$ & $1.60\pm0.10$ & \flagged{$3.95\pm0.17$} & $1.54\pm0.06$\\
\quad \flagged{Full model, NLA, all lens bins} & $1.55\pm0.02$ & \flagged{$4.04\pm0.09$} & $1.82\pm0.04$ & $1.22\pm0.04$ & \flagged{$3.53\pm0.04$} & $1.54\pm0.04$\\
\multicolumn{7}{l}{\textit{\LCDM, linear scales up to 250$'$}}\\
\quad Default & $1.08\pm0.04$ & $2.40\pm0.02$ & $2.21\pm0.04$ & $1.77\pm0.18$ & $1.97\pm0.05$ & $1.89\pm0.05$\\
\quad Full model & $1.09\pm0.04$ & $2.52\pm0.03$ & $2.30\pm0.05$ & $1.85\pm0.15$ & $2.06\pm0.05$ & $1.87\pm0.06$\\
\quad Full model, all lens bins & $1.06\pm0.05$ & $2.45\pm0.06$ & $1.95\pm0.06$ & $1.96\pm0.22$ & $2.21\pm0.04$ & $1.65\pm0.20$\\
\quad Full model, $w$ cross pairs &  & $1.60\pm0.02$ & $2.25\pm0.03$ &  & $1.33\pm0.03$ & $1.87\pm0.06$\\
\quad Full model, all lens bins, $w$ cross pairs &  & $1.05\pm0.01$ & $1.92\pm0.03$ &  & $0.91\pm0.03$ & $1.66\pm0.10$\\
\multicolumn{7}{l}{\textit{\LCDM, linear scales up to 1000$'$}}\\
\quad Full model & $1.29\pm0.03$ & $2.83\pm0.08$ & $2.21\pm0.04$ & $1.76\pm0.14$ & $2.44\pm0.12$ & $1.83\pm0.12$\\
\quad Full model, all lens bins & $1.33\pm0.05$ & $2.92\pm0.06$ & $1.95\pm0.03$ & $1.90\pm0.11$ & $2.61\pm0.12$ & $1.82\pm0.13$\\
\quad Full model, $w$ cross pairs &  & $1.93\pm0.03$ & $2.27\pm0.02$ &  & $1.76\pm0.06$ & $1.96\pm0.07$\\
\quad Full model, all lens bins, $w$ cross pairs &  & $1.37\pm0.01$ & $2.02\pm0.03$ &  & $1.26\pm0.04$ & $1.83\pm0.08$\\
\multicolumn{7}{l}{\textit{Clustering dark energy, linear scales up to 250$'$}}\\
\quad Default & $0.46\pm0.05$ & $1.19\pm0.02$ & $0.37\pm0.01$ & $0.74\pm0.17$ & $1.31\pm0.19$ & $1.28\pm0.15$\\
\quad Default, 3$\times$2pt + SN &  &  & $0.34\pm0.02$ &  &  & $2.04\pm0.08$\\
\quad Full model & $0.55\pm0.06$ & $1.60\pm0.04$ & $0.52\pm0.04$ & $0.44\pm0.09$ & $1.14\pm0.13$ & $0.63\pm0.08$\\
\quad Full model, 3$\times$2pt + SN &  &  & $0.50\pm0.02$ &  &  & $2.07\pm0.16$\\
\multicolumn{7}{l}{\textit{Clustering dark energy, linear scales up to 1000$'$}}\\
\quad Default, all lens bins, $w$ cross pairs & $0.54\pm0.03$ & $0.36\pm0.03$ & $0.43\pm0.03$ & $0.64\pm0.09$ & $0.54\pm0.07$ & $0.89\pm0.07$\\
\quad Full model, all lens bins, $w$ cross pairs & $0.63\pm0.01$ & $0.66\pm0.03$ & $0.52\pm0.03$ & $0.34\pm0.06$ & $0.26\pm0.07$ & $0.40\pm0.11$\\
\end{tabular}
\end{ruledtabular}
\vfil}
\end{table*}
\clearpage

\bibliography{references}

\end{document}